\documentclass[11pt,a4paper]{article}
\usepackage[T1]{fontenc}
\usepackage[utf8]{inputenc}
\usepackage[a4paper,textwidth=158mm,textheight=239mm,headheight=14pt,headsep=13pt,footskip=26pt]{geometry}
\usepackage{amsmath,amsthm,mathtools}
\usepackage{newtxtext,newtxmath}
\usepackage{microtype,enumitem,fancyhdr,titlesec}
\usepackage{tikz}
\usetikzlibrary{arrows.meta}
\usepackage[font=small,labelfont=bf,labelsep=period]{caption}
\usepackage{booktabs}
\usepackage{longtable}
\usepackage{cite}
\ifdefined\pdfglyphtounicode
 \pdfglyphtounicode{parenleftbig}{0028}
 \pdfglyphtounicode{parenrightbig}{0029}
 \pdfglyphtounicode{bracketleftbig}{005B}
 \pdfglyphtounicode{bracketrightbig}{005D}
 \pdfglyphtounicode{parenleftbigg}{0028}
 \pdfglyphtounicode{parenrightbigg}{0029}
 \pdfglyphtounicode{summationtext}{2211}
 \pdfglyphtounicode{summationtext.1}{2211}
 \pdfglyphtounicode{circlemultiplydisplay}{2A02}
 \pdfglyphtounicode{circlemultiplydisplay.1}{2A02}
 \pdfglyphtounicode{hatwide}{02C6}
 \pdfglyphtounicode{parenlefttpA}{239B}
 \pdfglyphtounicode{parenleftexA}{239C}
 \pdfglyphtounicode{parenleftbtA}{239D}
 \pdfglyphtounicode{parenrighttpA}{239E}
 \pdfglyphtounicode{parenrightexA}{239F}
 \pdfglyphtounicode{parenrightbtA}{23A0}
\fi
\usepackage[unicode,breaklinks]{hyperref}
\usepackage{accsupp}
\definecolor{ink}{HTML}{173E53}
\definecolor{axisX}{HTML}{913916}
\definecolor{axisY}{HTML}{125381}
\definecolor{axisZ}{HTML}{165C4C}
\hypersetup{colorlinks=true,linkcolor=ink,citecolor=ink,urlcolor=ink,
 pdftitle={A Single Packing Swap Can Enable Universal Quantum Computation in Compressed QAOA},
 pdfauthor={Emilio Semre and Steven Frankel}}
\titleformat{\section}{\large\bfseries\color{ink}}{\thesection}{0.7em}{}
\titleformat{\subsection}{\normalsize\bfseries}{\thesubsection}{0.65em}{}
\titlespacing*{\section}{0pt}{2.0ex plus .8ex minus .4ex}{.9ex}
\titlespacing*{\subsection}{0pt}{1.6ex plus .6ex minus .4ex}{.5ex}
\setlist{leftmargin=*,topsep=4pt,itemsep=2pt,parsep=0pt}
\newtheorem{theorem}{Theorem}
\newtheorem{lemma}[theorem]{Lemma}
\newtheorem{proposition}[theorem]{Proposition}
\newtheorem{corollary}[theorem]{Corollary}
\newcommand{\ii}{\mathrm{i}}
\newcommand{\ket}[1]{\lvert #1\rangle}
\newcommand{\bra}[1]{\langle #1\rvert}
\newcommand{\norm}[1]{\lVert #1\rVert}
\newcommand{\avg}[1]{\langle #1\rangle}
\newcommand{\abs}[1]{\lvert #1\rvert}
\newcommand{\pa}{\mathsf P}
\newcommand{\gateH}{\mathsf H}
\newcommand{\gateX}{\mathsf X}
\newcommand{\gateT}{\mathsf T}
\newcommand{\cx}{\mathsf{CX}}
\newcommand{\cz}{\mathsf{CZ}}
\newcommand{\ch}{\mathsf{CH}}
\newcommand{\sw}{\mathsf{SWAP}}
\newcommand{\Kred}{\widehat K}
\newcommand{\bulk}{K_{\mathrm{bulk}}}
\newcommand{\hist}{K_{\mathrm{path}}}
\newcommand{\trd}{d_{\mathrm{tr}}}
\newcommand{\pbqp}{\mathsf{PromiseBQP}}
\DeclareMathOperator{\Var}{Var}
\DeclareMathOperator{\diag}{diag}
\DeclareMathOperator{\Cut}{Cut}
\DeclareMathOperator{\Tr}{Tr}
\DeclareMathOperator{\opt}{opt}
\DeclareMathOperator{\Factor}{Factor}
\DeclareMathOperator{\poly}{poly}
\DeclareMathOperator{\dt}{dist}
\newcommand{\EE}{\mathbb E}

\newcommand{\CC}{\mathbb C}

\newcommand{\rails}{\mathcal S}
\newcommand{\Hreg}{\mathcal H_{\mathrm{reg}}}
\newcommand{\Keff}{\mathcal K}
\newcommand{\Ret}{\mathcal G}
\newcommand{\Pen}{\mathcal P}

\newcommand{\Md}{M_{\mathrm d}}
\newcommand{\Enc}{\mathrm{Enc}}
\newcommand{\site}{\mathrm{site}}
\newcommand{\af}{\alpha_{\mathrm f}}
\newcommand{\mw}{m_{\mathrm w}}
\newcommand{\Ghat}{\widehat G}
\newcommand{\bfe}{\mathbf e}
\newcommand{\med}{\chi}
\newcommand{\Hun}{H_{\mathrm{reg}}}
\newcommand{\Rres}{\mathsf R_0}
\newcommand{\hop}{\mathcal E}
\begin{document}
\thispagestyle{plain}
\begin{center}
{\fontsize{19}{22}\selectfont\bfseries A Single Packing Swap Can Enable Universal\\
Quantum Computation in Compressed QAOA\par}
\vspace{8pt}
{\large Emilio Semre\textsuperscript{1}\ \ and\ \ Steven Frankel\textsuperscript{2}}\\[5pt]
{\small \textsuperscript{1}Faculty of Computer Science, Technion--Israel Institute of Technology, Haifa, Israel\\
\textsuperscript{2}Faculty of Mechanical Engineering, Technion--Israel Institute of Technology, Haifa, Israel\\[2pt]
\href{mailto:abed.semre@campus.technion.ac.il}{abed.semre@campus.technion.ac.il}\qquad
\href{mailto:frankel@technion.ac.il}{frankel@technion.ac.il}}
\end{center}

\begin{abstract}
\noindent
Can exchanging two labels on the same Pauli axis enable universal computation from a stationary input?
For each integer \(k\ge1\) and each zero-input circuit over Hadamard, \(\mathsf T\) and controlled NOT, a uniform compiler produces a connected bounded-degree graph with positive integer weights and two packings of three labels per qubit.
In one packing the input is a common eigenvector of cost and mixer.
Exchanging two \(X\) labels preserves the input and mixer.
One simultaneous cost pulse then prepares the circuit output to trace distance at most \(1/k\).
The graph carries the program.
For \(L\) linear in the number of wires plus gates, the pulse takes time \(\Theta(Lk)\) at unit maximum interaction strength.
For linearly bounded integer weights in binary, deciding whether the fixed pulse at \(k=32\) improves the cut decoded from Pauli means is \(\pbqp\)-complete under the promise of a stationary reference and all post-exchange margins at least \(1/8\).
On the reduction instances a classical three-label flip already improves the cut.
An application removes this loophole: on a family compiled from an integer, exchanging two \(X\) labels in a packing produced by a coloring rule decodes an optimal cut over an interval of angles, and every cut above the Goemans--Williamson baseline yields the factorization.
\end{abstract}

\section{What can two labels change?}\label{sec:intro}
The compressed quantum approximate optimization algorithm (QAOA) considered here puts three vertex labels on one qubit, one per Pauli axis.
A permutation of qubits carries whole triples of labels together.
Exchanging only the \(X\) labels of two triples changes which interactions share a qubit.
It can remove a cancellation that kept the initial state stationary.
\smallskip
\noindent\textbf{Informal theorem.}
\emph{For each circuit and accuracy, one can compile a weighted graph on which the answer is yes.
Both packings use the same initial product, the same mixer and the same allowed angles.
One packing fixes that product at all depths.
In the other, a single pulse whose angle depends only on the accuracy executes the computation.}

\smallskip
The transposition is a classical choice of encoding.
It requires no physical swap gate.
It changes 17 edge products in the construction, yet after collecting Pauli strings a single coefficient has moved from one string to another.
Theorem~\ref{th:main} compiles each circuit into its own instance. It gives no way to program a fixed graph by varying the angles.
Section~\ref{sec:resources} accounts for the cost of the pulse.
Proposition~\ref{prop:readout} and Corollary~\ref{cor:bqp} relate a single output bit to a decoded improvement.
Theorem~\ref{th:adv} applies the exchange to a family on which every improvement factors an integer.
A local change of packing need not be a small Hamiltonian perturbation.
Already in the construction of Theorem~\ref{th:main} the norm of the cost difference grows with the circuit size, as shown in~\eqref{eq:difference}.

\subsection{A three-qubit example}\label{sec:example}
Figure~\ref{fig:example} gives the smallest possible number of qubits for a connected example with full triples.
With two triples the exchanged vertices could be adjacent only to each other, since every other vertex shares a qubit with each of them in one of the packings.
Put \(S=X+Y+Z\) and start each qubit at the positive pole of \(S\).
Writing \(K\) for the sum of weighted Pauli products, the two assignments give
\begin{equation}\label{eq:nine}
 K_0=S_u(2X_a+Y_a+Z_a)+S_v(Y_a+Z_a),\qquad
 K_1-K_0=2(X_v-X_u)X_a .
\end{equation}
\begin{figure}[ht]
\centering
\BeginAccSupp{method=escape,Alt={In XYZ order the sites u, v, a hold triples 123, 456, 789 before and 423, 156, 789 after. The same graph has unit edges from 1 through 6 to both 8 and 9, and edges of weight two from 1 through 3 to 7. Only the term for edge 1 to 7 changes after collection.}}%
\begin{tikzpicture}[x=1cm,y=1cm,font=\small,
 lab/.style={font=\small\bfseries},cell/.style={minimum width=.81cm,minimum height=.53cm,inner sep=0pt},
 moved/.style={cell,line width=.85pt,draw=black,rounded corners=1pt}]
 \foreach \base/\captiontext/\one/\four in {0/Before/1/4,4.52/After/4/1}{
  \begin{scope}[xshift=\base cm]
   \node[lab] at (1.8,2.81) {\captiontext};
   \foreach \xx/\letter/\col in {.88/X/axisX,1.82/Y/axisY,2.76/Z/axisZ}{
     \node[\col] at (\xx,2.18) {\(\boldsymbol{\letter}\)};
     \fill[\col!7] (\xx-.408,-.125) rectangle (\xx+.408,1.79);
   }
   \foreach \y/\site/\ex/\ey/\ez in {1.49/u/\one/2/3,.83/v/\four/5/6,.17/a/7/8/9}{
     \node at (.11,\y) {\(\site\)};
     \node[axisX,cell] at (.88,\y) {\ex};
     \node[axisY,cell] at (1.82,\y) {\ey};
     \node[axisZ,cell] at (2.76,\y) {\ez};
   }
   \foreach \y in {1.49,.83}{\node[moved] at (.88,\y) {};}
  \end{scope}
 }
 \draw[->,line width=.55pt,>=Stealth] (3.42,1.17) -- node[above,font=\footnotesize]{\(1\leftrightarrow4\)} (4.34,1.17);
 \draw[black!38,thin] (8.28,-.2)--(8.28,3);
 \begin{scope}[xshift=8.95cm]
   \node[lab] at (2.0,2.81) {Fixed edge weights};
   \foreach \x/\id/\col in {1.08/7/axisX,2.05/8/axisY,3.02/9/axisZ}
     \node[\col] at (\x,2.26) {\bfseries\id};
   \draw[thin] (.59,2.07)--(3.5,2.07);
   \draw[thin] (.59,2.38)--(.59,-.19);
   \foreach \id/\y/\col/\first in {1/1.8/axisX/2,2/1.44/axisY/2,3/1.08/axisZ/2,4/.72/axisX/0,5/.36/axisY/0,6/0/axisZ/0}{
      \node[\col] at (.18,\y) {\bfseries\id};
      \node at (1.08,\y) {\first};
      \foreach \x in {2.05,3.02} \node at (\x,\y) {1};
   }
   \foreach \yy in {1.8,.72} \draw[dashed,thin] (1.59,\yy-.163) rectangle (3.47,\yy+.163);
   \draw[black,line width=.75pt] (1.08,1.8) ellipse (.27 and .16);
 \end{scope}
\end{tikzpicture}%
\EndAccSupp{}
\caption{The same nine vertices in both packings. The boxes mark the two moved labels.
The matrix gives the entire graph. Zeros and unlisted pairs are nonedges.
Five edge products change. The dashed entries cancel in the difference \(K_1-K_0\), in equal pairs down each column.
Only the circled weight changes its Pauli support after collection.}\label{fig:example}
\end{figure}

The first operator acts on the seed as \(\sqrt3(2S_a)\), giving eigenvalue 6.
The difference has zero mean and second moment \(4(2-2/3)=16/3\).
Thus the cost \(W I/2-3K/2\), where \(W\) is the total weight, has variance 12 after the exchange.
For sufficiently small nonzero cost angles the ray moves while every Pauli mean stays positive.
If instead all three signs at \(a\) are reversed, the same variance calculation holds and every edge is already cut.
Even an all-depth upper bound of zero on the improvement would therefore fail to certify stationarity.

\newpage
\section{Model and result}\label{sec:model}
Let \(G=(V,E,w)\) be a simple undirected graph with positive edge weights and \(|V|=3q\).
A full packing \(\lambda\) is a bijection from \(V\) onto the \(X,Y,Z\) slots of \(q\) qubits such that each triple is independent in \(G\).
Write \(\pa_\lambda(x)\) for the physical Pauli assigned to vertex \(x\), and \(W=\sum_{e\in E}w_e\).
Following the three-variable quantum relaxation of MaxCut~\cite{fuller}, set
\begin{equation}\label{eq:cost}
 \Cut(z)=\sum_{xy\in E}w_{xy}[z_x\ne z_y],\qquad
 K_\lambda=\sum_{xy\in E}w_{xy}\pa_\lambda(x)\pa_\lambda(y),\qquad
 H_\lambda=\tfrac W2 I-\tfrac32 K_\lambda .
\end{equation}
The endpoints of each edge lie on distinct sites, but different terms need not commute.
For a seed \(\xi\in\{\pm1\}^V\), put
\begin{equation}\label{eq:input}
 L_j=\frac1{\sqrt3}\sum_{x\text{ on }j}\xi_x\pa_\lambda(x),\qquad
 \ket{\Omega}=\bigotimes_{j=1}^q\ket{L_j=+1},\qquad B=-\sum_{j=1}^q L_j .
\end{equation}
Each \(L_j\) is a unit Pauli direction. The mean at \(x\) is \(\xi_x/\sqrt3\), so
\(\avg{H_\lambda}_\Omega=\Cut(\xi)\) by independence across sites.
The identity holds for any signs with their corresponding product.

We use the alternating convention of QAOA~\cite{farhi}.
The mixer in~\eqref{eq:input} is the product-state mixer of Tate et al.~\cite[Eq.~(5)]{tate} with the overall sign reversed, immaterial for signed angles.
A word is any finite list of real angle pairs. Each layer applies the simultaneous cost exponential, followed by the mixer,
\begin{equation}\label{eq:layer}
 U_\lambda(\gamma,\beta)=e^{-\ii\beta B}e^{-\ii\gamma H_\lambda},\qquad
 J_\lambda=\tfrac32\max_j\sum_{e\ {\rm touching}\ j}w_e,\qquad
 \mathcal A_\lambda=J_\lambda\sum_\ell\abs{\gamma_\ell}.
\end{equation}
Zero angles are allowed. There are no intermediate measurements.
We report the cost action \(\mathcal A_\lambda\) separately from depth.
For a final state \(\rho\) the decoded sign is \(+1\) if
\(\Tr(\rho\pa_\lambda(x))\ge0\) and \(-1\) otherwise.
This is Pauli rounding~\cite{fuller} with the positive tie rule of~\cite[Eq.~(2.6)]{masks} in place of a random tie. The margin at \(x\) is the absolute mean.
The raw gain is \(\Cut(z)-\Cut(\xi)\).
These signs are properties of expectations. They are distinct from single-shot outcomes.

An exchange transposes the sites of two vertices on distinct qubits while retaining their common letter.
It is legal if the resulting triples are independent.
We exchange only equal seed signs.
Hence~\eqref{eq:input}, all physical measurement axes, and the set of words are identical.
The cost is recomputed under the new assignment. At readout the two measured means exchange vertex names.
The output registers specified below never move.

\begin{lemma}[Stationary input]\label{lem:frozen}
The ray of \(\Omega\) is fixed by every word if and only if \(\Var_\Omega H_\lambda=0\).
\end{lemma}
\begin{proof}
We have \(B\ket\Omega=-q\ket\Omega\).
Zero variance gives a second eigenvector equation, so each pulse contributes only a phase.
Conversely differentiate the component of \(e^{-\ii\gamma H_\lambda}\ket{\Omega}\) perpendicular to \(\Omega\) at zero.
\end{proof}

Use the universal basis~\cite{boykin} of Hadamard \(\gateH\), phase \(\gateT=\diag(1,e^{\ii\pi/4})\) and controlled NOT \(\cx\).
Allow \(\gateX=\gateH\gateT^4\gateH\) as a one-step abbreviation.
We use the trace distance \(\trd(\rho,\sigma)=\norm{\rho-\sigma}_1/2\).
On memory sites use the fixed axes
\begin{equation}\label{eq:frame}
 P=\frac{2X-Y-Z}{\sqrt6},\qquad Q=\frac{Y-Z}{\sqrt2},\qquad T=\frac{X+Y+Z}{\sqrt3}.
\end{equation}
Thus \(T\ket0=\ket0\) and \(\ket1=P\ket0\) independently of the circuit and packing.

\pdfbookmark[2]{Theorem 2. One packing exchange}{singleexchange}
\begin{theorem}[One packing exchange]\label{th:main}
There is a deterministic classical compiler with the following guarantee.
Given an explicit list of \(n\ge1\) wires, any circuit \(C\) of \(m\ge0\) gates in the above basis on these wires, and an integer \(k\ge1\), it constructs in time polynomial in \(n+m+k\) a connected graph \(G_{C,k}\), seed \(\xi\), output list and two full packings \(\lambda_0,\lambda_1\).
\begin{enumerate}[label=\textup{(\roman*)}]
\item In \(\lambda_0\), every finite word leaves \(\Omega\) fixed up to phase.
Every decoded sign stays at its seed value with margin \(1/\sqrt3\).
\item In \(\lambda_1\), obtained by one legal exchange of two \(X\) labels, the single layer
\begin{equation}\label{eq:word}
             M=4096k,\qquad \gamma=-\pi/(3M),\qquad \beta=0
\end{equation}
produces on the listed \(n\) memories a state within \(1/(2k)\) in trace distance of \(C\ket{0^n}\) in the basis~\eqref{eq:frame}.
Including finite-precision implementation, the bound is \(1/k\).
\item The graph and weights are identical in the comparison. Exactly 17 edge-indexed Pauli products change and exactly two collected coefficients differ.
The active cost has strictly positive variance on the common input.
\item For \(L=\Theta(n+m+1)\), the numbers of qubits and edges are \(\Theta(L)\).
The graph has bounded degree and positive integer weights with maximum \(\Theta(Lk^2)\).
Its binary description takes \(O(L\log(Lk))\) bits. Both packings have the same \(J_\lambda\), giving action \(\Theta(Lk)\) for~\eqref{eq:word}.
The digital implementation uses \(O(L^4k^3)\) gates up to polylogarithmic factors.
\end{enumerate}
\end{theorem}

The polynomial bound charges \(k\) by value.
Preparing the output includes all its coherences, so any measurement on the memories has the corresponding total variation bound.
No unknown quantum input is assumed.
An input bit string can be loaded by \(\gateX\) gates in \(C\).
Variance is invariant under simultaneous unitary conjugation of state and cost and under scalar shifts of the cost. Part (iii) therefore rules out such a relabeling of the complete experiment.

\subsection{Proof overview}
We first program a weighted path whose endpoint carries the answer.
Its moving excitation must leave the initially occupied site \(a\) through two empty sites \(u,v\).
In the reference packing the coupling out of \(a\) contains the difference of two operators with the same eigenvalue at \(u,v\), so it annihilates the input.
Exchanging their \(X\) labels turns this difference into a hop to the antisymmetric combination of \(u\) and \(v\).
The exit term uses only \(Y,Z\) at these sites. We add identical offset rows at \(X\), so the exchange leaves the exit in place.
These identities are exact at the level of integer graph weights.

The exchange also creates a transition to \emph{two} occupied sites.
We keep that transition in the Hamiltonian.
A large field proportional to total occupation makes its contribution small over the computing pulse.
After passing to the interaction picture, the term to be averaged is supported on just four sites.
This locality is what keeps the required interaction strength linear in the path length at fixed accuracy.

\newpage
\section{A circuit as a path of one excitation}\label{sec:clock}
We first specify the desired evolution. Sections~\ref{sec:graph} and~\ref{sec:error} realize it on the graph and bound the error.

\subsection{The program and its endpoint}
Besides the memory qubits, use one temporary bit called the bus.
It starts at zero. An ordinary step acts on the bus by \(I,\gateH,\gateT\) or \(\gateX\).
A special step is \(\ch\) or \(\cz\), applying \(\gateH\) or \(Z\) in the computational basis of one memory if the bus is one.
A controlled NOT from bus to memory consists of \(\ch,\cz,\ch\) since \(\gateH Z\gateH=X\).
A controlled NOT in the other direction consists of \(\gateH\) on the bus, \(\cz\), then \(\gateH\) on the bus.
The three controlled NOTs in alternating directions starting from bus to memory give a logical \(\sw\).
These are gates of the simulated program.

Move data into fresh memory to bound the number of interactions per site, as in Nagaj~\cite[Fig.~5]{nagaj}. Maintain a list of sites holding the live wires.
To perform a one-wire gate, swap its wire into the bus, apply the gate, then swap out to a fresh zero memory.
For \(\cx\), load the control, act on the target, and store the control as above.
Then move the target through the now empty bus into a fresh memory as well.
Route each untouched input wire through the bus once.
The live data undergo the desired operation, leaving the vacated sites and bus at zero. This holds on computational basis states and hence on arbitrary entangled data by linearity.
A physical memory is written at most once and loaded at most once. It participates in at most two swaps of seven special steps each and at most three further special steps as a target.
Every memory participates at least once.

Insert one ordinary identity between consecutive special steps and two ordinary identities at each end of the program.
With two extra steps for entry, let \(L\) be the total number of steps.
Thus \(L=\Theta(n+m+1)\) and \(L\ge6\).
For \(1\le t\le L\) define
\begin{equation}\label{eq:pathweights}
            g_t=M\sqrt{t(L+1-t)}, \qquad \tau=\frac{\pi}{2M}.
\end{equation}
Rows 0 and 1 each have one clock state and the full memory, initially zero.
Rows 2 through \(L\) also have the bus.
Let \(U_1=I\), let \(U_2\) append a bus in state zero, and let \(U_3,\ldots,U_L\) be the program steps.
Use the self-adjoint path operator with forward block \(g_t U_t\) from row \(t-1\) to row \(t\), and backward block \(g_t U_t^\dagger\).
All other blocks vanish.

\begin{lemma}[Endpoint transfer]\label{lem:transfer}
Evolution for time \(\tau\) takes the row-zero input to the row-\(L\) output multiplied by \((-\ii)^L\).
\end{lemma}
\begin{proof}
For a fixed unit input consider just its successive prefixes, one vector per row.
Each forward map takes a prefix to the next, and its adjoint reverses this action since \(U_t^\dagger U_t=I\).
This also covers the injection at row 2.
On the span of these orthonormal vectors the path has scalar weights \(g_t\).
It is the restriction of \(M\sum_{j=1}^L X_j\) to the symmetric subspace of \(L\) auxiliary bits, in order of Hamming weight.
Indeed each weight-\((t-1)\) string has \(L+1-t\) neighbors at weight \(t\), each with \(t\) predecessors, giving~\eqref{eq:pathweights} after normalization.
At \(\tau\) each bit flips with phase \(-\ii\).
The auxiliary bits are used only in this calculation.
\end{proof}

Ciani, Terhal and DiVincenzo~\cite[Appendix B.1]{ciani} trace this choice of couplings for Feynman's clock~\cite{feynman} to Peres~\cite{peres}.
The same weights give perfect transfer in a spin chain~\cite{pst}.
Here the path must coexist with an exactly stationary packing of the same positive graph.

\subsection{Encoding successive rows in physical qubits}\label{sec:rails}
A \emph{rail} is a clock qubit \(i\) with polarity \(e_i\in\{1,-1\}\) and frame
\[
  P_i,\quad Q'_i=e_i Q_i,\quad Z'_i=e_i T_i,\qquad
  n_i=(I-Z'_i)/2,\qquad N=\sum_{i\ {\rm rail}}n_i .
\]
This is a proper frame since \(P_i Q'_i=\ii Z'_i\).
Choose basis phases so that \(P_i\) is a bit flip.
Write \(\ket i\) for a single occupation at \(i\) and let \(\Pi_1\) project onto \(N=1\), with arbitrary memory.
The seed has just rail \(a\) occupied.
All rails have polarity \(+1\) except as specified below.
Use clock vectors
\begin{equation}\label{eq:rows}
 \ket{0}_{\rm clk}=\ket a,\qquad
 \ket{1}_{\rm clk}=\ket d=\frac{\ket u-\ket v}{\sqrt2},\qquad
 \ket{2,0}=\ket b,\qquad \ket{2,1}=\ket c .
\end{equation}
Only \(\ket b\) connects row 2 to the past.

Assign each remaining row and bus value its own rail, with one exception.
For every special step at \(t\), use two fresh rails \(p,q'\) with \(e_p=-1\), \(e_{q'}=+1\).
The two bus-one positions of that step are
\begin{equation}\label{eq:split}
 \ket{t-1,1}=\frac{\ket p+\ket{q'}}{\sqrt2},\qquad
 \ket{t,1}=\frac{\ket p-\ket{q'}}{\sqrt2}.
\end{equation}
The inserted identities make these pairs disjoint.
On memory \(j\) addressed at this step use the reflection
\[
 U^{\rm mem}_j=T_j\quad(\cz),\qquad U^{\rm mem}_j=(T_j+P_j)/\sqrt2\quad(\ch).
\]
These two laboratory directions have strictly positive coordinates.
The two-rail construction of Nagaj~\cite[arXiv version, Eqs.~(12)--(14)]{nagaj} gives the transition through an occupation difference.
In our frame it reads
\begin{equation}\label{eq:memory}
       g_t(n_p-n_{q'})U^{\rm mem}_j=\tfrac{g_t}{2}(T_p+T_{q'})U^{\rm mem}_j .
\end{equation}
Indeed the occupation difference interchanges the vectors in~\eqref{eq:split} and vanishes on all other encoded positions.
The opposite polarities give the equality on the right.
The bus-zero branch uses an ordinary scalar hop of weight \(g_t\).

For an ordinary step expand the forward block in these rail vectors, using only nonzero entries.
In detail, if \(\alpha_i\) and \(\beta_j\) are the real source and destination coordinates of a bus matrix entry \(U_{z'z}\), put
\begin{equation}\label{eq:ordinary}
                     h_{ji}=g_t\beta_j U_{z'z}\alpha_i
\end{equation}
in the matrix from \(i\) to \(j\), with its conjugate in the reverse direction.
Use the same rule for the scalar bus-zero branch just described.
Each singleton or split pair of positions constitutes a group on its own rail support. A rail belongs to one or two consecutive rows and to only one bus value there.
Between two disjoint row intervals there is at most one consecutive boundary.
Thus no ordinary pair is used twice and no scalar hop is required within a split pair.

Call the ideal operator on the entire one-occupation space \(\hist\).
It consists of these scalar hops, the memory transitions~\eqref{eq:memory}, and
\[
                 g_1\ket d\bra a+g_2\ket b\bra d
                      +\text{adjoints}
\]
with identity on memory.
It vanishes on unused clock directions, including the symmetric combination of \(u,v\).
Equations~\eqref{eq:rows}--\eqref{eq:ordinary} realize the path of Lemma~\ref{lem:transfer} exactly.
In particular the bus is zero at the endpoint of the unmodified program.

\section{The positive graph and the exchange}\label{sec:graph}
We specify graph weights by blocks of laboratory Pauli coefficients of \(K_0\).
Each site gets three consecutive labels in \(X,Y,Z\) order in \(\lambda_0\).
For distinct sites \(i,j\), an entry \(w\) at \((X,Y)\), for instance, means an edge of weight \(w\) from the \(X\) label of \(i\) to the \(Y\) label of \(j\).
Zero entries mean absent edges. Unspecified blocks are zero.
This correspondence is the full-packing positive cone of Hadfield~\cite[Prop.~2.1]{hadfield}.
The problem is to choose the blocks so that both packings have the required dynamics.

\subsection{Offsets and pins}\label{sec:pins}
Use one extra qubit \(h(i)\), called a pin, per rail, except that \(u,v\) share one pin \(h\).
On every site give all three labels the same seed sign.
On the rails use \(e_i\) except at \(a\), where the sign is \(-1\).
Memories have sign \(+1\) and \(h(i)\) has sign \(-e_i\).
Connect the distinct pins in a chain with a unit all-ones block between neighbors.
Every coupling to a pin is proportional to \(S\) on that pin.
We may therefore restrict exactly to \(S_{h(i)}=-\sqrt3\,e_i\).
This restriction is also preserved by the mixer.

We will add an offset \(c_{ij}S_iS_j\) to each specified rail pair to make its block nonnegative.
Take
\begin{equation}\label{eq:fields}
 A=65536\,MLk,\qquad
 \mu_i= A+\sum_{j} c_{ij}e_i e_j,\qquad
 \sum_i \mu_i S_iS_{h(i)}
\end{equation}
as the pin coefficients and their contribution to \(K_0\).
One adjustment on the shared pin is included below.
In the pinned space \(S_i=\sqrt3\,e_i(I-2n_i)\) on a rail.
Consequently all the offsets and~\eqref{eq:fields} together give, up to a scalar,
\begin{equation}\label{eq:offsets}
                    6AN+12\sum_{ij} c_{ij} e_i e_j n_i n_j ,
\end{equation}
each pair counted once.
The second term vanishes on \(N=1\).
The signs in~\eqref{eq:fields} are essential when the two rails have opposite polarities.

\subsection{Ordinary and memory blocks}\label{sec:blocks}
Use the unnormalized operators
\[
             D=2X-Y-Z,\qquad F=Y-Z,\qquad R=Y+Z .
\]
A zero entry of~\eqref{eq:ordinary} receives neither a block nor an offset.
For a nonzero entry choose \(x\in12\mathbb Z\) and \(y\in4\mathbb Z\) nearest to \(\Re h_{ji}\) and \(\Im h_{ji}/\sqrt3\), respectively, rounding ties away from zero.
On rails \(i,j\) use
\begin{align}
 &\frac{x}{12}(D_i D_j+3e_i e_j F_i F_j)
   +\frac y4(e_jD_i F_j-e_iF_i D_j)+c_{ij}S_i S_j ,
     \label{eq:cart}\\
 &\hspace{35mm}c_{ij}=1+\abs x+2\abs y .\notag
\end{align}
The two parentheses in~\eqref{eq:cart} have entry magnitudes at most 7 and 4, respectively, so all nine coefficients are positive integers.
Before the offset, the block equals
\[
 \tfrac{x}{2}(P_iP_j+Q'_iQ'_j)+
 \tfrac{\sqrt3\,y}{2}(P_iQ'_j-Q'_iP_j).
\]
It conserves \(N\) and has forward amplitude \(x+\ii\sqrt3\,y\) since \(Q'\ket0=\ii\ket1\).
The entry error is at most \(\sqrt{6^2+3\cdot2^2}<7\).

For a memory transition let \(u_t=\lfloor g_t\rfloor\), \(v_t=\lfloor\sqrt2\, g_t\rfloor\) and \((d_X,d_Y,d_Z)=(2,-1,-1)\).
For \emph{each} of the two rails in~\eqref{eq:split}, use the same row on all three letters.
Its entry at memory column \(\sigma\) is
\begin{equation}\label{eq:grid}
 m_\sigma=
 \begin{cases}
   \lfloor(u_t+3)/6\rfloor &\text{for }\cz,\\
   \lfloor(v_t+d_\sigma u_t+6)/12\rfloor &\text{for }\ch .
 \end{cases}
\end{equation}
In~\eqref{eq:memory} the ideal entries are \(g_t/6\) and \(g_t(\sqrt2+d_\sigma)/12\), respectively.
Each error is less than 1 and the entries are positive since \(g_t\ge M\).
The actual interaction is \((S_p+S_{q'})\sum_\sigma m_\sigma \sigma_j\).
Thus the cancellation on two empty rails is exact even after rounding.
The norm error on an occupied pair is at most \(2\sqrt3\sqrt3=6\).

\subsection{The four-rail entrance}\label{sec:entrance}
For a one-site operator \(O\) write \(O^-=O_u-O_v\).
Let \(r,s\) be the nearest integers to
\[
                \frac{g_1}{16\sqrt2},\qquad \frac{g_2}{4\sqrt2}
\]
with the same tie rule.
In particular \(1\le r\le M\sqrt L/16\) and \(1\le s\le M\sqrt L/3\).
The only remaining terms besides the offsets and pin blocks are
\begin{equation}\label{eq:switch}
 V_0=-12r S^- X_a+r R^-(S_a-S_h)+s(F^- F_b-R^- D_b).
\end{equation}
Use offsets \(12r\) on \(ua,va\) and \(3s\) on \(ub,vb\).
The term \(-rR^-S_h\) adjusts the shared pin block.
The first term in~\eqref{eq:switch} opens the entrance when the \(X\) labels move.
The middle term cancels the resulting diagonal on \(N=1\).
The last term touches no \(X\) label at \(u,v\).

\begin{lemma}[A legal graph with one transferred coefficient]\label{lem:legal}
The construction gives a connected simple graph with positive integer weights.
Both the reference assignment and the exchange of \(uX,vX\) are legal.
Exactly 17 terms change their edge-indexed Pauli products, and
\begin{equation}\label{eq:difference}
 K_1-K_0=24r(X_u-X_v)X_a,\qquad \norm{H_1-H_0}=72r .
\end{equation}
\end{lemma}
\begin{proof}
The two blocks towards \(a\), in \(X,Y,Z\) order, are
\[
  W_{ua}=r\begin{pmatrix}0&12&12\\1&13&13\\1&13&13\end{pmatrix},
  \qquad W_{va}=r\begin{pmatrix}24&12&12\\23&11&11\\23&11&11\end{pmatrix}.
\]
In the \(b\) blocks the correction has magnitude at most \(2s\) per entry.
The pin blocks remain positive as shown below.

A rail is in at most two rows.
For ordinary hops it sees at most two directions, two bus values and four rails per value at each such row, hence at most 32 neighbors.
We allow four rails here for the readout of Section~\ref{sec:readout}.
Each ordinary offset is at most \(4ML\) by~\eqref{eq:pathweights} and the grid bounds.
Including the entrance gives \(\sum_j c_{ij}<200 ML\).
Thus every pin coefficient exceeds \(r\), even before the shared adjustment.
Each rail has in addition at most two entrance neighbors, a memory and a pin.
A memory meets at most \(2\cdot17=34\) rails and a pin at most four sites.
So there are at most 36 neighbors per site and 108 per vertex.
These bounds still hold after the exchange since the two rows have the same neighboring sites.
The pin chain connects all rail triples by full positive blocks, and every memory has a full block to a rail.

No edge lies within a site and there is no \(uv\) block.
This also gives independence after the exchange.
The moved rows touch five edges towards \(a\), six towards \(b\), and six towards \(h\).
Their weights match in every column except \(X_a\), since the offsets on \(u,v\) agree and so do their unadjusted pin coefficients.
Eight equal pairs therefore cancel on collection.
The one remaining entry gives~\eqref{eq:difference}, using \(\norm{X_u-X_v}=2\).
\end{proof}

\subsection{What the two costs do to the seed}
Let \(\mathcal R\) be the rail set and \(\xi_h\) the common sign on pin \(h\).
On restricting \(K_\ell\) to the chosen pin sector subtract the scalar
\[
 c_0=-3A|\mathcal R|-3\sum_{ij}c_{ij}e_i e_j+
                 3\sum_{h\sim h'}\xi_h\xi_{h'} ,
\]
where the last sum runs over the pin chain. This gives
\begin{equation}\label{eq:decomp}
 \Kred_\ell=K_\ell|_{\rm pins}-c_0I=6AN+\bulk+V_\ell,\qquad \ell=0,1.
\end{equation}
Here \(\bulk\) contains the two-occupation terms in~\eqref{eq:offsets}, the ordinary hops without offsets, and the rounded memory transitions.
It commutes with \(N\).
The exchange replaces \(S^-\) in the first term of~\eqref{eq:switch} by \(S^--2X^-\), giving \(V_1\).

\begin{lemma}[Stationarity and the active compression]\label{lem:entrance}
The reference cost fixes the seed ray, whereas
\(\Var_\Omega K_1=768r^2\).
On a single occupation the active entrance has precisely the hops
\begin{equation}\label{eq:hops}
 \Pi_1 V_1\Pi_1=16\sqrt2 r\,\ket d\bra a+
                4\sqrt2 s\,\ket b\bra d+\text{adjoints}.
\end{equation}
\end{lemma}
\begin{proof}
The ordinary hops join empty rails at the seed, the memory terms cancel in empty pairs, and \(n_i n_j\) vanishes.
In~\eqref{eq:switch}, \(S^-\) kills equal poles, and \(S_a=S_h=-\sqrt3\) on the seed.
For the exit, in the positive frames of \(u,v,b\) one has
\begin{equation}\label{eq:exit}
 F^- F_b-R^-D_b=2\big(P^-P_b+Q^-Q_b-\sqrt2\,T^-P_b\big).
\end{equation}
The first two products together hop between empty rails and \(T^-\) kills the seed.
This proves the eigenvector equation before the exchange.

To see both the desired hop and the error, expand the active first two terms of~\eqref{eq:switch} using \(X=(T+\sqrt2 P)/\sqrt3\) and \(S_h=-\sqrt3\).
Dividing by \(r\) gives
\begin{equation}\label{eq:expand}
  2T^-(I-T_a)+\sqrt2\,P^-(7T_a-I)-4\sqrt2\,T^-P_a+16P^-P_a .
\end{equation}
On the seed the two nonzero amplitudes are \(16\sqrt2 r\) at \(d\) and \(-16r\) at the state with \(a\) occupied as well as \(d\).
These states are orthogonal to each other and the seed.
The sum of squared amplitudes is \(768r^2\).

Under compression by \(\Pi_1\) the first term of~\eqref{eq:expand} vanishes because an occupation at \(a\) requires \(u,v\) empty.
The next two terms change number.
The last term gives the first hop of~\eqref{eq:hops}.
In~\eqref{eq:exit} the last product changes number, and \(P_iP_b+Q_iQ_b\) has hopping amplitude 2 for \(i=u,v\).
This gives the second hop, including the normalization of \(d\).
\end{proof}

Lemma~\ref{lem:frozen} proves Theorem~\ref{th:main}(i).
The amplitude \(-16r\) in Lemma~\ref{lem:entrance} is also why the projected calculation alone does not prove part (ii).

\section{Error over the simultaneous pulse}\label{sec:error}
The prescribed angle in~\eqref{eq:word} gives \(e^{-\ii\tau\Kred_1}\) up to a scalar phase.
We separate the integer rounding error within the desired sector from the error of discarding transitions to other sectors.
All norms of operators below are spectral norms.

\subsection{The rounded one-occupation path}
On the range of \(\Pi_1\),
\begin{equation}\label{eq:gridnorm}
 \norm{\Pi_1(\bulk+V_1)\Pi_1-\hist}<512 .
\end{equation}
Indeed, view a clock matrix as blocks acting on memory.
Every physical rail row has at most 32 ordinary entries with error less than 7 each, and at most one diagonal memory error of norm at most 6.
For the two entrance hops the errors in the normalized amplitudes are at most \(8\sqrt2\) and \(2\sqrt2\).
Expansion of \(d\) contributes at most \(2(8+2)\) to any absolute row sum.
This counts the whole space, including unused clock directions.
For a Hermitian block matrix the maximal row sum of block norms bounds its norm, by applying the scalar bound to the vector of component norms.
The error in evolution for time \(\tau\) is thus at most \(512\tau=\pi/(16k)\), by integrating the difference of the two propagators.

\subsection{A local bound for excursions from the path}
Only \(V=V_1\) changes number. In the interaction picture of \(6AN\), put
\[
 V(t)=e^{\ii6ANt}Ve^{-\ii6ANt},\qquad
 \overline V=\sum_j\Pi_j V\Pi_j,\qquad
 \Gamma=\bulk+\overline V ,
\]
where \(\Pi_j\) is the projector onto \(N=j\).
The period \(T_* =2\pi/(6A)\) averages \(V(t)\) to \(\overline V\) because \(N\) has integer spectrum.
In fact \(\tau/T_*=3A/(2M)=98304Lk\) is an integer, so the rotating frame returns to the identity at the readout time.
All \(V(t)\), and hence \(\overline V\), act on just \(a,u,v,b\), since the conjugating rotation factors over rails.
Let \(K_{\rm near}\) be the sum of terms of \(\bulk\) meeting those four rails.

\begin{lemma}[Local averaging]\label{lem:averaging}
On the pinned space,
\begin{equation}\label{eq:averaging}
 \norm{e^{-\ii\tau\Kred_1}-e^{-\ii\tau\Gamma}}
 \le 4\tau T_*\norm V(\norm{K_{\rm near}}+2\norm V)<\frac1{8k}.
\end{equation}
\end{lemma}
\begin{proof}
We integrate the oscillating part once, as in the evolution bounds of Burgarth et al.~\cite[Lemma~1]{burgarth}, keeping the commutator local.
Put \(D(t)=V(t)-\overline V\), \(F(t)=\int_0^t D(s)\,ds\).
Full periods integrate to zero, so \(\norm{F(t)}\le2T_*\norm V\).
Write \(U(t,s)\) for propagation under \(\Gamma+D(t)\).
The difference in~\eqref{eq:averaging} has the norm of
\(-\ii\int_0^\tau U(\tau,t)D(t)e^{-\ii t\Gamma}\,dt\).
Differentiate the product with \(F\) in place of \(D\),
\[
 \frac{d}{dt}\big[U(\tau,t)F(t)e^{-\ii t\Gamma}\big]
 = U(\tau,t)\big(D(t)+\ii[\Gamma,F(t)]+\ii D(t)F(t)\big)e^{-\ii t\Gamma}.
\]
Only \(K_{\rm near}+\overline V\) enters the commutator.
Using \(F(0)=F(\tau)=0\), \(\norm{\overline V}\le\norm V\) and \(\norm{D(t)}\le2\norm V\) proves the first bound.

For the constants, \(S-2X\) has norm \(\sqrt3\).
Equation~\eqref{eq:switch} gives
\[
 \norm V\le (24\sqrt3+4\sqrt6)r+(4+4\sqrt3)s <8M\sqrt L .
\]
The two initial identities ensure that the only ordinary hop touching the four rails runs from \(b\) to a single bus-zero rail.
It is real, with rounded amplitude and offset both at most \(2M\sqrt L\) since \(g_3\le M\sqrt{3L}\).
No memory pair meets the entrance.
Including the residual offset terms gives
\[
 \norm{K_{\rm near}}\le 12(24r+6s+2M\sqrt L)+2M\sqrt L\le96M\sqrt L.
\]
Substitution gives at most \(7\pi^2/(768k)<1/(8k)\).
No estimate on the spectrum of the distant part of \(\bulk\) is needed.
\end{proof}

The generator \(\Gamma\) preserves \(N\) and on \(N=1\) is exactly the compression in~\eqref{eq:gridnorm}.
Lemma~\ref{lem:transfer}, the two error estimates and the triangle inequality give a vector error, up to phase, at most
\begin{equation}\label{eq:total}
                     \frac{1}{8k}+\frac{\pi}{16k}<\frac{1}{2k}
\end{equation}
from the full ideal endpoint, with pins, clock and memories included.
The trace distance of the corresponding pure states is bounded by this error, and tracing out the other sites cannot increase it.
This proves the ideal output claim.

\section{Resources and finite precision}\label{sec:resources}

\subsection{Uniformity and strength}
All row supports and live memory locations are obtained by a pass over the circuit.
The integer square roots for~\eqref{eq:grid}, and nearest-grid comparisons in the other blocks, have \(O(\log(Lk))\)-bit arguments.
For example, each nonzero real or imaginary coordinate in~\eqref{eq:ordinary} is a signed square root of a rational with numerator \(M^2t(L+1-t)\) and a bounded denominator.
To round \(\sqrt{a/b}\), take \(j=\lfloor\sqrt{\lfloor a/b\rfloor}\rfloor\) and compare \(4a\) with \(b(2j+1)^2\).
No precision choice depends on how close two real numbers happen to be.
With indexed memory the construction takes \(O(L\,\mathrm{polylog}(Lk))\) bit operations.
Only wire locations need to be tracked.

There are linearly many row positions, rails and pins, and \(O(L)\) memories.
By Lemma~\ref{lem:legal} this gives \(\Theta(L)\) edges, sites and labels.
Every rail-to-pin entry is within \(201ML\) of \(A\).
Other entries are at most \(8ML\), using~\eqref{eq:cart}--\eqref{eq:switch} and the offsets.
The shared pin touches 18 rail-to-pin edges, so its load exceeds \(17A\).
Every other site touches at most nine such edges and at most \(36\cdot9\) other edges, for a load below \(10A\).
The shared pin sees the same sum in both packings.
This proves equality of their \(J_\lambda\) and gives
\begin{equation}\label{eq:costs}
 w_{\max},\,J_\lambda=\Theta(A)=\Theta(Lk^2),\qquad
 W=\Theta(LA),\qquad
 \mathcal A_\lambda=\Theta(Lk),\qquad
 \tfrac32 W\abs\gamma=\Theta(L^2 k).
\end{equation}
Edge endpoints, weights, the two maps, signs and output indices use \(O(L\log(Lk))\) bits in all.
With the integer weights as written the physical cost time is \(\abs\gamma=\Theta(1/k)\) at the corresponding strengths.
At unit maximum Pauli-term strength the time is \(\tfrac32w_{\max}\abs\gamma=\Theta(Lk)\).
The last quantity in~\eqref{eq:costs} integrates the sum of all term norms, excluding the scalar.
The pulse uses negative cost time, so a forward-only implementation needs the opposite generator.
The constants are large. Even one idle wire takes two logical swaps of 13 steps each, one separator and six padding and entry steps, so \(L=33\).
For \(k=32\), \(w_{\max}\ge A\) gives normalized time at least \(\pi A/(2M)=33\cdot 2^{20}\pi>10^8\) in this construction.

The circuit is specified through graph incidence and weights, together with the compiled layout of initialized and output sites.
The signs prepare the stated poles without using any computed amplitudes.
The angle is independent of the gate list.
For one pulse a timing error \(\Delta\gamma\) costs at most \(3W\abs{\Delta\gamma}/2\) in operator norm up to phase.
Accuracy \(1/(12kW)\) suffices for error \(1/(8k)\) and needs \(O(\log(Lk))\) fractional bits.
Similarly, total absolute error \(E\) in the edge weights costs at most \(3\abs\gamma E/2\).
Exact stationarity is a statement about the prescribed coefficients.

\subsection{A digital implementation}
For completeness, consider a circuit model with gates between arbitrary pairs.
Drop the scalar part of \(H_1\), leaving \(O(L)\) Pauli terms \(H_e\) of norm \(O(A)\).
With \(R_*\) equal time slices, use the ordered first-order product of their exponentials in each slice.
The error is at most
\begin{equation}\label{eq:product}
 \frac{\gamma^2}{2R_*}\sum_{e<f}\norm{[H_e,H_f]}
 =O\!\left(\frac{L^3 k^2}{R_*}\right).
\end{equation}
Indeed for two terms \(U,V\) in a slice of length \(h\), peeling off \(e^{-\ii hU}\) rotates \(V\) to \(e^{\ii t U}Ve^{-\ii t U}\) at time \(t\).
Its difference from \(V\) is at most \(t\norm{[U,V]}\) for \(t\ge0\).
Integrate, induct over terms, and telescope the slices.
Disjoint terms commute and bounded incidence leaves \(O(L)\) overlapping pairs.
The same bound holds at reversed time.

Take \(R_*=O(L^3 k^3)\) sufficiently large for another \(1/(8k)\) error, using the rounded angle with the same asymptotic bound.
Each two-Pauli rotation requires a constant number of one-qubit gates and controlled NOTs by local basis changes and a parity computation.
Counting preparation and local output basis changes as well gives \(N_g=O(L^4k^3)\) elementary operations before synthesis.
Approximate each one-qubit gate to \(1/(4kN_g)\) in operator norm up to phase.
The resulting phases are global since these are unconditional gates.
The set \(\{\gateH,\gateT,\gateT^\dagger\}\) is finite, adjoint closed and projectively dense on one qubit~\cite{boykin}, with \(\gateT^\dagger=\gateT^7\).
The finite-precision Solovay--Kitaev theorem~\cite[Thm.~4.3]{mw} applies in dimension two.
The required polynomial accuracy in the gate tolerance uses only \(O(\log(Lk))\) bits.
The fixed frame changes are algebraic, and the pulse angles and their trigonometric functions can be evaluated to that precision in polylogarithmic time by range reduction and series evaluation.
This gives polylogarithmic compilation and length overhead per gate.
Telescoping leaves total implementation error at most \(1/(2k)\), completing Theorem~\ref{th:main}.

\section{When does a decoded cut improve?}\label{sec:readout}
State preparation by itself places no lower bound on the margins of the output memories.
Even a Bell pair has vanishing one-site means.
We read a decision from one clock qubit and compute the resulting cut. All signs use the physical Pauli axes before any optional output basis change.

\subsection{A sign that records the output}
Let \(p\) be the probability that the first output wire of \(C\) is one.
Modify the compiler \emph{before} forming either packing.
After the bus has been emptied for the last time, copy this wire into it by a memory-to-bus controlled NOT, retaining the two final identity steps.
Use one fresh positive rail \(f\) for \(\ket{L,0}\) and the equal positive superposition of four other fresh positive rails for \(\ket{L,1}\).
This replaces one destination vector in~\eqref{eq:ordinary}.
All bounds above already allow this support.
The final copy adds one special step on a live memory that has only been written, so the incidence bound is unchanged.

\begin{proposition}[Decoded gain at the prescribed word]\label{prop:readout}
In this version, after the active word~\eqref{eq:word},
\[
                 \abs{\avg{X_f}-(2p-1)/\sqrt3}\le 2/k .
\]
For \(k\ge32\) and \(p\in[0,1/3]\cup[2/3,1]\), every nonmemory margin exceeds \(1/8\).
The respective gains are \(0\) and \(9A\), for \emph{every} assignment of the memory signs.
The reference packing still fixes the input at all depths.
\end{proposition}
\begin{proof}
The ideal endpoint has one excitation, with probability \(1-p\) at \(f\) and \(p/4\) at each of the four other terminal rails.
Tracing out the other rails makes each individual rail diagonal in its own frame, since the complementary occupations in the two cases differ.
Hence its three physical means equal \(e_i(1-2\avg{n_i})/\sqrt3\).
In particular \(X_f\) has the stated ideal mean.
What is preserved here is the joint state with a coherent copy of the bit.
Discarding the clock can dephase the output memories.

Trace error at most \(1/k\) changes each mean by at most \(2/k\).
The smallest ideal nonmemory magnitude in the promised cases is at least \(1/(3\sqrt3)\), and \(1/(3\sqrt3)-2/32>1/8\).
The signs therefore encode just \(f\) occupied in the low case and all rails empty in the high case.
Pins retain their signs.

The cost expectation is conserved during its own pulse. To score the \emph{decoded} cut, evaluate~\eqref{eq:cost} instead on the product of cube poles for the final signs.
The pin sector is unchanged.
Each split pair is empty, so its two memory blocks cancel for arbitrary signs on that memory.
The scalar hops have zero expectation, as do the residual pair offsets because there is at most one occupation.
The entrance has \(u,v\) in equal empty states, giving zero mean in~\eqref{eq:switch} and~\eqref{eq:difference}.
The same statements hold for the seed, whose one occupation is at \(a\).
Only the \(6AN\) term in~\eqref{eq:decomp} can change its mean.
It drops by \(0\) or \(6A\), yielding gain \(0\) or \(9A\) under~\eqref{eq:cost}, including any simultaneous ties on memory.
The reference proof is unchanged.
\end{proof}

In particular, flipping just the three seed signs at \(a\) already gives \(9A\) classically for either packing.
The relative gain \(9A/W\) is \(\Theta(1/L)\).
The question here is whether the specified dynamics reach a better decoded cut, independently of how easy it is to exhibit one.
Section~\ref{sec:application} removes this ease on a purpose-built family.

\subsection{A fixed-pulse decision problem}
The input consists of a connected graph of maximum degree at most 108 with positive integer weights \(w_e\le 2^{39}|V|\) written in binary, a seed and two legal full packings related by a specified exchange of equal-sign \(X\) labels.
Promise that the reference ray is stationary for all words and that all active margins are at least \(1/8\) after~\eqref{eq:word} with \(k=32\).
Decide whether the raw gain at this single word is positive.
There is no optimization over angles or packings.

\begin{corollary}\label{cor:bqp}
This promise problem is \(\pbqp\)-complete under deterministic polynomial-time many-one reductions.
\end{corollary}
\begin{proof}
For membership the degree and weight bounds give \(W=O(|V|^2)\).
The argument of~\eqref{eq:product}, even bounding the commutator sum by \(O(W^2)\), permits polynomial-time simulation to trace error \(1/64\).
Each mean then changes by at most \(1/32\).
Use separate copies for the three settings measuring \(X\), \(Y\) or \(Z\) on every site.
Hoeffding's inequality for outcomes in \([-1,1]\) and a union bound give simultaneous error at most \(1/16\) with failure probability at most \(\delta\) using \(\lceil512\log(2|V|/\delta)\rceil\) preparations per setting, with natural logarithms.
The margins suffice for every sign, so an exact integer comparison of cuts finishes the decision with bounded error.
For the single promised bit in Proposition~\ref{prop:readout} the same argument needs only \(O(\log(1/\delta))\) copies.

For hardness, fix any problem in \(\pbqp\) and a uniform family of circuits over our gate basis deciding it with error at most \(1/3\). Compile the input into gates.
We must also ensure margins on the memories.
Run 151 independent copies coherently and reversibly compute a majority.
The wrong-answer probability is at most \(\eta=e^{-151/18}<1/2048\) by Hoeffding's inequality for error at most \(1/3\).
Reversible majority uses classical gates with work bits.
For instance, Toffoli is obtained by conjugating a controlled-controlled sign by Hadamards on its target.
The latter follows by applying \(\gateT\) or its inverse to computed parities and uncomputing them, using
\[
 4abc=a+b+c-(a\mathbin\oplus b)-(b\mathbin\oplus c)-(a\mathbin\oplus c)
                      +(a\mathbin\oplus b\mathbin\oplus c)
\]
for bits \(a,b,c\).
Copy the majority to a fresh answer wire and reverse the amplified circuit on the old wires.
The resulting pure state is within vector distance \(\sqrt{2\eta}<1/32\) of all old wires zero and the answer wire correct.
Indeed, before reversal, replacing the copied answer by the constant correct bit changes only the wrong branch and the two bit states there are orthogonal.

Use the answer wire as the designated output in Proposition~\ref{prop:readout}.
The final bus copy and rail encoding are isometries, so the state remains within \(1/32\) of the corresponding clean endpoint before simulation error.
At this clean endpoint all memory bits are definite in their frames. Every physical mean has magnitude at least \(1/(2\sqrt3)\), including those on the four terminal rails.
Including a further trace error \(1/32\) leaves margins at least \(1/(2\sqrt3)-1/8>1/8\).
The copied answer has the amplified acceptance probability, so the proposition separates the two cases.
Finally \(k=32\) gives \(A=2^{38}L\) and \(w_{\max}\le A+201ML<2^{39}L\).
There are at least \(L+1\) orthogonal clock vectors on the rails, hence \(L<|V|\).
Lemma~\ref{lem:legal} gives the degree bound, so the reduction meets the input restrictions in polynomial time.
\end{proof}

\section{An application: improvements that factor an integer}\label{sec:application}
On the instances of Corollary~\ref{cor:bqp} the decision is hard, but an improvement is easy to exhibit: the three labels at \(a\) gain \(9A\) for either packing.
This section removes the loophole on a purpose-built family, as an application of the exchange.
The input is an integer \(u\).
The compiled graph carries a verifier for the factorization of \(u\), a history of Shor's algorithm~\cite{shor} and a gadget that forces the Goemans--Williamson relaxation~\cite{gw} to a known solution.
The reference packing is now the output of a coloring rule rather than a supplied list, and the exchange again turns a stationary input into a computation.
The computation succeeds over an entire interval of cost angles, and any cut above the classical baseline, however obtained, yields the factorization.
We state the theorem in the notation of Section~\ref{sec:model} and describe how the proof is organized.

\subsection{The statement}
The relaxation of~\cite{gw} maximizes \(\sum_{xy\in E}w_{xy}(1-v_x\cdot v_y)/2\) over unit vectors \(v_x\), with no further constraints.
A hyperplane round is nondegenerate if no vector lies on the separating hyperplane.
The one-vertex polish scans the labels in a specified order and accepts single flips of positive gain until none remains.
A cut is \(d\)-stable if every flip of one through \(d\) labels strictly lowers its value.
For a binary integer \(u\ge2\), \(\Factor(u)\) is its prime factorization with primes in increasing order and multiplicities recorded.
The factors are not part of the input.

\pdfbookmark[2]{Theorem 9. One exchange and a factorization}{factoring}
\begin{theorem}[One exchange and a factorization]\label{th:adv}
Fix \(0<\varepsilon<1/2\) and a constant \(b_*>0\).
There is a deterministic polynomial-time construction, on input \(u\) alone, of a connected weighted graph \(G_u\) with the following properties.
The family is recognizable in polynomial time from its labeled graphs.
The number of vertices is polynomial in the input length and at least that length, and the weights are positive integers of polynomial magnitude.
All statements hold for sufficiently large input length, with constants independent of \(u\).
\begin{enumerate}[label=\textup{(\roman*)}]
\item The relaxation has an explicit unique optimal Gram matrix, of rank two.
Every nondegenerate round followed by the polish gives a cut \(\xi\) of the same value \(C_0\), strictly \(\lfloor c|V|\rfloor\)-stable for some \(c>0\), and no nondegenerate raw round exceeds \(C_0\).
Moreover \(\opt(G_u)-C_0\ge c'W\) for a constant \(c'>0\).
\item Let \(\lambda_0\) be the full packing produced by the following rule.
Take the first proper coloring with the fewest colors, trying color counts in increasing order and labels and candidate colors in ascending order.
List each color class in ascending order, cut the lists into consecutive triples, and give position \(j\) of triple \(i\) the letter \((X,Y,Z)_{(i+j)\bmod3}\).
For every \(\xi\) in (i), \(\Omega\) is a common eigenvector of \(H_{\lambda_0}\) and \(B\). Every word decodes to \(\xi\).
\item Let \(\lambda_1\) be obtained from \(\lambda_0\) by one legal exchange of two specified \(X\) labels of equal seed sign, so that \(\Omega\) and \(B\) are unchanged.
There is a computable \(\gamma_*>0\) such that for every \(\varepsilon\gamma_*\le\abs\gamma\le\gamma_*\) and every \(\beta\in\mathbb R\) the single layer \(U_{\lambda_1}(\gamma,\beta)\) decodes to an optimal cut of \(G_u\) with every margin at least \(0.48\).
The action \(J_{\lambda_1}\gamma_*\) is polynomially bounded, and construction, angle specification, simulation, measurement and decoding have polynomial total cost.
In particular \(O(\log(|V|/\af))\) independent preparations per Pauli setting suffice for success probability at least \(1-\af\), at a suitable simulation precision.
\item From any cut of \(G_u\) of value strictly above \(C_0\) one computes \(\Factor(u)\) by a deterministic polynomial-time algorithm.
This includes cuts obtained from other packings, from continuous relaxations or by arbitrary classical procedures.
\item Among all exchanges of two labels that preserve the letters and legality, exactly one can improve the reference.
Among all legal full packings that preserve the letters, the fraction admitting an improvement is exactly
\begin{equation}\label{eq:mass}
 \frac1{r^2(r-1)^2}=\Theta(|V|^{-4})
\end{equation}
for an explicit \(r=\Theta(|V|)\). With all assignments of letters allowed the fraction is \(\exp(-\Theta(|V|))\).
Here a packing admits an improvement if some word with at most \(|V|^{b_*}\) layers and \(\sum_\ell\abs{\gamma_\ell}\le\gamma_*\) has profitable decoded signs.
Every packing counted in the numerator of~\eqref{eq:mass} has the guarantee of (iii).
\end{enumerate}
\end{theorem}

In~\eqref{eq:mass} each labeled partition into triples with its letters is counted once; ordering the physical sites multiplies both counts by the same factorial.
Part (v) compares with an unconditioned uniform draw of a minimum-qubit packing.
It asserts no lower bound against a policy that reads the graph, and the policy in (iii) succeeds at once.
The graph is complete multipartite, with the \(3r\) mediator labels of Appendix~\ref{app:proof} as one part, so it has \(\Theta(|V|^2)\) edges rather than the bounded degree of Theorem~\ref{th:main}.
The constants are extremely unfavorable.
The graph contains a proof verifier, a quantum circuit for a public problem and a simulation of that circuit inside the cost, and direct quantum factoring is far more economical.
The purpose of the family is to determine what this representation and readout can do.
The proof occupies Appendix~\ref{app:proof}, and Section~\ref{sec:organization} is its map.

\begin{corollary}[Computational meaning]\label{cor:adv}
If prime factorization has no bounded-error randomized polynomial-time algorithm, then no classical randomized polynomial-time algorithm improves these incumbents with inverse-polynomial probability uniformly on this family.
In particular no such algorithm has a uniform approximation guarantee of \(1-c'/2\) on the family with that success probability.
Conversely, given a factorization, a maximizing assignment is constructed classically in polynomial time.
\end{corollary}
\begin{proof}
Generate the graph and an allowed incumbent classically.
Run a proposed improver independently several times and compare each returned cut with \(C_0\).
Any success factors \(u\) by part (iv).
The finitely many excluded input lengths are handled by trial division.
The approximation claim follows from \(\opt(G_u)\le W\) and (i).
The construction from a factorization is part of the proof of (iv).
\end{proof}

The corollary concerns a recognizable subfamily.
It does not separate worst-case approximation ratios on the class of all weighted graphs, gives no lower bound on the time for a particular integer, and derives no average-case bound from a worst-case assumption.
The two transformations preserve distributions: the probability of a useful cut on any distribution of constructed inputs transfers to at least that probability of a correct factorization on the corresponding integers.

\subsection{Organization of the proof}\label{sec:organization}
\paragraph{A score whose positive values are proofs (Appendix~\ref{app:logic}).}
The witness is the padded sorted factorization of \(u\), checkable in polynomial time with a primality test~\cite{aks}.
Encode it by a Reed--Solomon code over a binary field of size at least \(4\mw+4\) for \(\mw\) witness bits, with every symbol written as its Hadamard codeword; a fraction \(1/32\) of errors is then corrected by interpolation with an error locator.
For each code position \(i\) and bit value \(\mathsf b\), apply the PCP theorem to the assertion that the encoded witness has bit \(\mathsf b\) at \(i\), reduced to three-coloring.
The PCP theorem in its standard constant-query form~\cite{almss,dinur} supplies the two properties used: a perfect proof computable in deterministic polynomial time from a coloring, and rejection of a fraction at least \(\delta_*\) of the tests otherwise; the algebraic proof of Amireddy et al.~\cite{aspcp} states the first explicitly.
Against a proposed codeword \(z\) the average rejection is therefore at least \(\delta_*\) times the relative distance from \(z\) to the true codeword.
Writing the accept table of each test with AND and NOT gates, charging each gate by a squared penalty and averaging over the test list gives a quadratic \(f(y)=\rho b-\Pen(y)\) on bits with \(\Pen\ge0\), \(\Pen(0)=0\), bounded total coefficient and a constant \(\rho<\min(1/32,\delta_*/64)\).
An activation bit \(b\) is copied into polynomially many bits \(b_j\) and into a center bit of small weight.
The maximum \(\rho\) is attained from the witness, and any positive value decodes the witness in deterministic polynomial time.
An unamplified verifier would also give (iv); the PCP amplification makes the available improvement a constant fraction of \(W\).

\paragraph{A history of Shor's algorithm (Appendix~\ref{app:history}).}
Amplify the factoring algorithm~\cite{shor} in the real gate set of Hadamard, Toffoli, NOT and controlled NOT~\cite{shi,aharonov} by repetition and reversible majority, compute the witness and the proof bits from it, copy them and uncompute the rest, as in the proof of Corollary~\ref{cor:bqp}.
Each logical bit of \(f\) gets a main register and a copy, and a central register holds a clock with two scratch bits so that every step meets at most one other register.
The copies of \(b\) are set by NOT gates, at least as many identity steps as copies follow, the main \(b\) is flipped at step \(h\), and an idle suffix runs to step \(L=C_\varepsilon h\), with the integer \(C_\varepsilon\) chosen so that
\begin{equation}\label{eq:window}
 \theta=h/L<\tfrac12\sin^2(\varepsilon\pi/2).
\end{equation}
The history path has the weights~\eqref{eq:pathweights} with \(M=1\) and the real gates \(\mathsf G_t\) in place of \(U_t\).
By the symmetric-subspace calculation in Lemma~\ref{lem:transfer}, its state at time \(\tau\) is
\(\sum_{j=0}^L\binom Lj^{1/2}\cos^{L-j}\tau\,(-\ii\sin\tau)^j\ket j\otimes\mathsf G_j\cdots\mathsf G_1\psi_0\).
Hence \(b\) has flipped with probability \(p_h(\tau)=\Pr(\mathrm{Bin}(L,\sin^2\tau)\ge h)\), which by~\eqref{eq:window} and Hoeffding's inequality is \(1-e^{-\Omega(L)}\) throughout \(\varepsilon\pi/2\le\abs\tau\le\pi/2\).
Theorem~\ref{th:main} reads its output at the transfer time \(\pi/(2M)\) alone.
Here the answer is set early on the path and the whole late band reads it.

\paragraph{Registers of rails and a score on counts (Appendices~\ref{app:registers} and~\ref{app:diagonal}).}
Each basis state of a register becomes a rail, in the frame~\eqref{eq:frame} with one polarity per register.
The initial state is one distinguished rail; every other basis state is the uniform vector on its own group of sixteen rails.
An occupied noninitial position then gives no rail an occupation above \(1/16\), so sign decoding reads the register as empty, whereas the initial rail decodes as occupied.
The decoded count \(k_g\) of occupied rails and \(x_g=1-k_g\) are the bits the score will see.
A gate acts on the central register and one satellite as a sum of products of two single-register matrices, which in rails would be products of two hops.
Enlarging each register by a small isometry, every needed matrix becomes the compression of a diagonal one, so the program consists of single-register matrices and diagonal pair interactions, enforced by a large penalty with inverse-polynomial error.
A quadratic \(D_0(k)\) in the counts is built from \(f\) with copy, clamping and marker penalties.
It vanishes at unit counts, is separated from zero by an inverse polynomial at every other integer count vector, is bounded by \(f\) at the clamped bits \(\max\{0,x_{i,+}\}\) with equality on consistent assignments, and is at most \(\rho\).
Any positive value needs the main \(b\) register and all but a fraction \(\rho\) of its copies empty, and yields a polynomially extractable witness.

\paragraph{Mediators and the exchange (Appendices~\ref{app:frame}--\ref{app:relay}).}
Add \(r=L\) empty mediator qubits, their \(3r\) labels arranged in \(r\) rows with columns \(X,Y,Z\), and put
\(\Hun=D_0(k)-(\Lambda+\sum_g d_g x_g)\sum_a n_{\med_a}\) with \(\Lambda=10/r\) and small signed \(d_g\).
Its kernel is exactly the sector of unit counts and empty mediators, with an inverse-polynomial gap.
The mediators carry the program as a second-order effect.
For \(H(t)=\Hun+tV_1+t^2W_1\) with \(\Pi V_1\Pi=0\) and an inverse-polynomial \(t\), the evolution \(e^{-\ii\tau H(t)/t^2}\) on the kernel is within \(t\) times a polynomial of \(e^{-\ii\tau\Keff}\), where \(\Keff=\Pi W_1\Pi+\Pi V_1\Rres V_1\Pi\) and \(R_0\) is the reduced resolvent, as in perturbative simulation~\cite{cmp}.
In \(V_1\) each data rail couples to the mediator labels through a column \(\mathsf z\in\CC^{3r}\) with zero sum, by terms \(\pa_\lambda(\alpha)(\mathsf z_\alpha a+\overline{\mathsf z}_\alpha a^\dagger)\) over labels \(\alpha\), where \(a\) lowers the rail.
On empty mediators the longitudinal part \(1/\sqrt3\) of every label cancels by centering, so \(\Pi V_1\Pi=0\) in every packing, and the return through a mediator depends on the packing only through the grouping of the \(3r\) labels into sites.
For the hop out of the initial rail of an ordinary register the reference coefficients on \(T_{\med_a}P_{g0}\) form a centered row vector proportional to \(\bfe_0-r^{-1}\mathbf 1\).
Their sum annihilates \(\Omega\), as \(S^-\) does in~\eqref{eq:switch}.
Exchanging the \(X\) labels of rows 0 and 1 changes the coefficient vector on \(X_{\med_a}P_{g0}\) by a multiple of \(\bfe_1-\bfe_0\).
Since \(X=(T+\sqrt2P)/\sqrt3\) on a mediator, the difference of two longitudinal terms becomes the hop \((P_{\med_1}-P_{\med_0})P_{g0}\) up to a longitudinal remainder that still cancels, the mechanism of~\eqref{eq:difference} and~\eqref{eq:expand}, and the second-order return reproduces every initial hop of the program exactly.
The remaining hops and the diagonal are written into \(W_1\), together with a penalty \(\Md\sum_{i<j}(a_i-a_j)^\dagger(a_i-a_j)\) over each group of sixteen, whose kernel in the group is the vacuum and the uniform one-excitation vector.
Then \(e^{-\ii(\tau/t^2)H(t)}\Omega\) is the history state in the rail encoding, with empty mediators, up to a phase and an inverse-polynomial error, uniformly for \(\abs\tau\le\pi/2\).
Section~\ref{sec:error} controlled the extra transitions of the exchange by a large field and averaging, at action \(\Theta(Lk)\).
Here the entrance is perturbative and the action \(J_{\lambda_1}\gamma_*=\Theta(t^{-2})\) is a large polynomial.

\paragraph{Markers test the packing (Appendices~\ref{app:markers}, \ref{app:markerrelay} and~\ref{app:scarcity}).}
Two mandatory pairs of marker registers and \(r\) repeated pairs are added, each an independent path of fixed length that must leave its initial rail.
A marker's initial hop couples to two mediator columns and ignores the third letter.
By the return formula its amplitude is proportional to \(C_*+2\mathsf c(I_*-1)\), where \(C_*\in\{0,1,2\}\) counts how the retained letters of rows 0 and 1 are paired by the packing and \(\mathsf c\in\{0,1/2\}\) is a parameter of the marker.
The mandatory pairs, one ignoring \(Y\) and one ignoring \(Z\), each contain a \(\mathsf c=0\) and a \(\mathsf c=1/2\) member.
A marker stuck at its initial rail decodes to count one, and the score then excludes every positive value.
Only a grouping that pairs row 0 with row 1 in both column pairs passes, and among letter-preserving exchanges this is the exchange of the two \(X\) labels alone.
Among letter-preserving packings the two relative permutations are independent and uniform, which gives the exact fraction \(((r-2)!/r!)^2\) in~\eqref{eq:mass}.
With arbitrary letters, a group of sixteen rails whose triples have mixed permutation parity loses its position under the penalty in \(W_1\), which blocks at least half of the repeated pairs except with probability \(e^{-\Omega(|V|)}\); a count of letter-preserving packings gives the matching lower bound \(3^{-|V|}/(r^2(r-1)^2)\).
This is (v).

\paragraph{Every classical cut is a product-state test (Appendix~\ref{app:score}).}
Write \(H_{\rm a}=\Hun+tV_1+t^2W_1\) in the laboratory Pauli coordinates and take \(t\) so small that every pair of core triples, other than two mediators, has all nine coefficients negative.
A coefficient \(-\mathsf w\) with \(\mathsf w>0\) is an edge of weight \(2\mathsf w/3\).
A field on a core qubit is realized by two anchor triples held at the poles \(T=\pm1\), with a small positive padding to both anchors from every core qubit.
For arbitrary signs \(z\) the identity \(\Cut(z)=\avg{H_{\lambda_0}}_{\psi_z}\) on the product \(\psi_z\) of cube poles, noted after~\eqref{eq:input}, turns every classical cut into an expectation of \(H_{\rm a}\) in a product state whose rail occupations are independent with probabilities in \(\{0,1/3,2/3,1\}\).
In such a state the penalties in \(W_1\) cost strictly on any changed noninitial rail, a changed mediator label loses through the field \(\Lambda\), and the diagonal part is the expectation of \(D_0\) over independent counts.
Fixing the occupations one at a time without decreasing the conditional mean turns any positive gain into an integer count vector of positive score, hence into the witness.
This is (iv).
Every nonempty change of at most a constant fraction of the core labels gives strictly negative gain, which together with the auxiliary labels below is the stability in (i).

\paragraph{Forcing the start (Appendix~\ref{app:gw}).}
Two anchor triples \(A_\pm\) and four groups \(c_\pm,d_\pm\) of \(m\) labels each, with \(m\) the number of core labels, are joined to the core and to each other by complete bipartite blocks.
Writing group means for the products, the added terms are
\begin{equation}\label{eq:gadget}
 -K_AA_+A_--K_\times(c_+c_-+d_+d_-)-\sum_{s=\pm}\big[J_0c_sd_s+h_0\Ghat_s(c_s+d_s)\big]-B_0\sum_{i<j}\mathsf g_i\mathsf g_j ,
\end{equation}
with \(\mathsf g_1,\dots,\mathsf g_4\) the four groups, \(\Ghat_s\) a fixed positive combination of the anchors and core labels dominated by \(A_s\) and the labels of seed sign \(s\), \(B_0\) a constant bounding the core weight and \((K_A,K_\times,J_0,h_0)=(128,1,32768,1024)B_0\).
On signs, every term is maximized exactly when the anchors are pure and opposite and \(c_s=-d_s\in\{\pm1\}\) with \(c_-=-c_+\), independently of the core.
The planted cuts, with the core at its seed and the auxiliaries so set, share the value \(C_0\), and an improving cut must improve the core.
On unit vectors a weighted variance expansion bounds the objective by its planted value minus \(B_0(8\varpi+85\ell+60\zeta)\), where \(\varpi\) is the weighted core deviation from the anchors, \(\ell\) the anchors' length deficit and \(\zeta\) their failure to be antipodal.
Equality forces a unique rank-two Gram matrix: antipodal anchors, the core aligned with them and the four groups at a prescribed angle in a perpendicular direction.
Every nondegenerate hyperplane therefore returns the planted core and anchors up to complement, with the two \(c\) groups opposite to each other and likewise the two \(d\) groups.
When \(c_+\) and \(d_+\) agree, one polish pass over the \(c\) groups flips them, since \(J_0\) dominates every other coefficient, and no further flip improves, which is (i).

\paragraph{The coloring rule, freezing and the band (Appendices~\ref{app:order}--\ref{app:cost}).}
The graph is complete multipartite with parts the \(3r\) mediator labels, the triple of each data rail, the two anchor triples and the four groups, so its minimum coloring is unique up to naming.
The rule in (ii) cuts the mediator part into its rows and every other part into consecutive triples.
The labels are numbered so that the first two mediator rows receive \((0,1,2)\) and \((5,3,4)\) in \(X,Y,Z\) order; the exchange in (iii) swaps labels 0 and 5.
The anchors and the four groups couple to everything through their longitudinal sums alone, so they stay at their poles under every word, and with \(c_s=-d_s\) the added fields cancel on the core term by term.
In \(\lambda_0\) the operators \(\Hun\), \(V_1\) and \(W_1\) annihilate \(\Omega\) exactly.
Thus \(\Omega\) is an eigenvector of \(H_{\lambda_0}\) and of \(B\), which is (ii) by Lemma~\ref{lem:frozen}.
The anchor triples set \(J_\lambda\), the same for every full packing.
In \(\lambda_1\), at scaled time \(\tau=D_{\rm w}t^2\gamma\) with \(D_{\rm w}\) the integer clearing the denominators, the state is the history state.
Every rail in it is diagonal in its frame, so its three Pauli means equal \(e_g(1-2\pi_i)/\sqrt3\) for its occupation \(\pi_i\), unchanged by the final mixer.
Noninitial rails have \(\pi_i\le1/16\) and margins at least \(7/(8\sqrt3)>0.50\).
The initial rail of the main \(b\) has mean \((2p_h(\tau)-1)/\sqrt3\) and decides the last three signs.
With \(\gamma_*=\pi/(2D_{\rm w}t^2)\) the band \(\varepsilon\gamma_*\le\abs\gamma\le\gamma_*\) is where \(p_h=1-e^{-\Omega(L)}\), and the decoded signs are the full-score assignment with margin at least \(0.48\) after the simulation error: this is (iii).
The complementary orientation follows from the antiunitary spin reversal, which negates every Pauli and preserves all two-site products.
For the resources, a first-order product formula with \(\lceil1+(3W\gamma/2)^2/\epsilon_{\rm sim}\rceil\) steps per preparation and \(\lceil(2/0.46^2)\log(|V|/\af)\rceil\) preparations per letter suffice, by the one-sided Hoeffding inequality at the margin \(0.48\) of (iii), with the smaller value \(0.46\) in the constant and simulation error \(\epsilon_{\rm sim}=0.01\).

The argument uses nothing specific to factoring beyond a unique polynomial-length witness, a deterministic polynomial-time check and a uniform polynomial-time quantum finder.
For any such relation the same transformations give the hardness conclusion conditional on the classical difficulty of that search (Appendix~\ref{app:cost}).

\section{Scope and related work}\label{sec:related}
\paragraph{Where universality resides.}
Lloyd~\cite{lloyd} proposed universal computation by alternating Hamiltonians.
Morales, Biamonte and Zimbor\'as~\cite[Thms.~1--2]{morales} give Lie-algebraic results for an odd chain and for graphs with a zero-forcing set under their respective coefficient hypotheses.
Herrman~\cite[Sec.~III]{herrman} constructs gates with multi-angle control and modified generators.
Theorem~\ref{th:main} has different quantifiers from controllability of fixed generators.
It compiles the graph after seeing the circuit.
Werner~\cite[App.~C, Thm.~5]{werner} also starts with a target circuit and gives a constructive simulation, using a time-dependent schedule of global transverse-field pulses and waits.
Here the graph carries the program and one cost pulse of circuit-independent angle suffices at fixed accuracy.

\paragraph{Compression and initialization.}
The cost~\eqref{eq:cost} uses the relaxation of Fuller et al.~\cite{fuller}.
He et al.~\cite{he} study QAOA for this type of relaxation, including the choice of mixer and initial state.
Hadfield~\cite[Props.~2.1, 2.3 and Thms.~3.1, 4.2]{hadfield} characterizes the positive coefficient cone for a fixed packing, transfers energy problems by axis lifting and studies realization by a coloring compiler.
We supply both legal packings directly.
In Section~\ref{sec:application} the reference packing is instead the output of a coloring rule.
The exchange moves vertices \emph{between} triples while retaining their axes, a different operation from cyclic frame changes within triples~\cite[App.~B]{hadfield}.

Semre and Frankel~\cite[Prop.~2.3]{rand} give a gauge identity for product labels.
In their mask comparison~\cite[Sec.~2 and Thm.~3.1]{masks} the encoding and cost are fixed.
The mask changes the product of \(X\)-eigenstates and the matched mixer.
For the family on \(r\) qubits with \(r\ge4\) even, the all-plus mask has all-depth decoded optimum \(2r\).
When \(r/2\) is odd, the alternating mask cuts all \(9r/2\) edges at depth one.
Their Appendix~B notes that repacking can destroy the symmetry behind the bound.
Here the common input uses cube poles, both the input and mixer are physically unchanged, and the cost changes.
The invariant is the input ray itself.

\paragraph{Autonomous computation.}
We use a Feynman clock with the transfer weights of Peres~\cite{peres,ciani} and split clock positions as in Nagaj~\cite{nagaj}.
Peng et al.~\cite[Thm.~D.3, Cor.~D.4 and Lemma~D.13]{peng} give a bounded-error hardness result for local dynamics with a time-independent three-local Hamiltonian and a product input.
Lyu~\cite[Thm.~1]{lyu} proves completeness for a remote response to a bond phase, with the instance specified through a product-state preparation.
The positive coefficient cone for \(K_\lambda\) already contains nonnegatively weighted antiferromagnetic Heisenberg interactions \(XX+YY+ZZ\).
Their universality for encoded Hamiltonian simulation is discussed by Cubitt, Montanaro and Piddock~\cite[full version, Sec.~9.2]{cmp}, building on Piddock and Montanaro~\cite[Sec.~3]{pm}.

Deleting the first edge of an abstract history path would isolate its initial position immediately.
The challenge is to obtain this effect through a legal transposition with unchanged graph edges, positive weights, a prescribed product input and direct output on physical memories.
Equation~\eqref{eq:switch} makes the entry vanish on the reference state, and Lemma~\ref{lem:averaging} controls the extra transitions in the exchanged packing.
The decoded consequence concerns a specified experiment and leaves the choice of good packings or schedules outside the problem.

\paragraph{Conditional separations.}
Hadfield~\cite{hadfieldapx} defines bounded-error quantum counterparts of the approximation classes and obtains conditional quantum--classical separations from problems built on factoring and discrete logarithms.
For certified maximum order, a randomized polynomial-time algorithm with any inverse-polynomial approximation guarantee on every input would factor efficiently.
Corollary~\ref{cor:adv} is a statement of this kind on a recognizable family of explicit MaxCut instances, with the baseline given by Goemans--Williamson rounding~\cite{gw} and local search, a fixed packing rule, one exchange and one layer.
It does not separate worst-case approximation classes on all weighted graphs.

\section*{Author Contributions}
Emilio Semre mostly directed the work. ChatGPT (OpenAI, version 6.3), referred to as Astra, assisted in developing the proofs and mathematics, primarily by strengthening the proofs. Semre and Astra evaluated the mathematics together.

\appendix
\setcounter{theorem}{0}
\renewcommand{\thetheorem}{\Alph{section}.\arabic{theorem}}
\setcounter{equation}{0}
\renewcommand{\theequation}{\Alph{section}.\arabic{equation}}
\section{Proof of Theorem~\ref{th:adv}}\label{app:proof}
\paragraph{Notation for this appendix.}
The proof introduces the symbols listed here; they are used with these meanings in Theorem~\ref{th:adv}, in Section~\ref{sec:organization} and throughout this appendix.
Letters of Sections~\ref{sec:model}--\ref{sec:readout} that reappear with another meaning are noted in the right-hand column.
\begin{small}
\setlength{\LTpre}{6pt}\setlength{\LTpost}{6pt}
\begin{longtable}[l]{@{}p{0.30\linewidth}p{0.66\linewidth}@{}}
\toprule
Symbols & Meaning\\
\midrule
\endfirsthead
\toprule
Symbols (continued) & Meaning\\
\midrule
\endhead
\bottomrule
\endlastfoot
\(\mw\), \(\Enc(w)\), \(\mathsf q\), \(\mathsf e\), \(\hat w\), \(\Pen(y)\), \(f(y)\), \(\rho_{\rm rej}\), \(\mathsf b\) & witness length, its encoding, field size and error budget of the code, a proposed codeword, verification penalty and score, average rejection, a claimed bit value (Appendix~\ref{app:logic}); \(m\) alone counts the core labels, \(z\) is a sign vector, and \(P,Q,T\) remain the axes~\eqref{eq:frame}\\
\(\mathsf G_j\), \(n_{\rm in}\), \(\af\) & real gates of the history computation, input length, failure probability of the shot count; \(\alpha\) alone indexes mediator labels\\
\(V_g\), \(V_\otimes\), \(I_\otimes\), \(\Upsilon\), \(\Delta_{\rm iso}\), \(\mathsf D_*\), \(\eta_0\), \(\mathsf D_g\), \(\mathsf D_{\rm p}\) & isometries of the sixteen-rail encoding, their product, the near-intertwiner, gap and parameters of Lemma~\ref{lem:a-register}; \(V\) alone is the vertex set and \(V_1\) the perturbation\\
\(\iota\), \(\iota_\pm\), \(\mathsf c\), \(\mathsf r_0,\mathsf r_1\), \(C_*\), \(I_*\), \(\mathsf M\) & marker parameters, pairing count, indicator and permutation matrix of Appendices~\ref{app:markers} and~\ref{app:markerrelay}; \(c,c'\) in Theorem~\ref{th:adv} are the stability constants\\
\(k=(k_g)\), \(D_0(k)\), \(x_g\), \(d_g\), \(\Lambda\), \(\mathsf f_g\), \(D_{b,g}\), \(D_g\) & register counts, count score, marker variables and mediator coefficients of~\eqref{eq:a-h0}, marker curvature, return denominators; the accuracy \(k\) of Theorem~\ref{th:main} does not occur in Theorem~\ref{th:adv} or its proof\\
\(\med_a\), \(a_i\), \(\hop_{ij}\), \(n_i\) & mediators (indexed by the row \(a\)), lowering operator and hop on rails, occupations; \(a\) without a rail index is a mediator row\\
\(\Hun\), \(\Delta_0\), \(\Pi\), \(\Rres\), \(\Keff\), \(\Hreg\), \(H(t)\) & unperturbed operator, its gap, the projection onto its kernel, the reduced resolvent, the effective operator of Lemma~\ref{lem:a-second}, the register subspace and the full operator; \(H_0,H_1\) and \(K_0,K_1\) keep their meaning as the Hamiltonians and Pauli sums of the two packings\\
\(\mathsf z_j\), \(v_j\), \(w_j\), \(r_\alpha\), \(\mathsf E_q\), \(\Ret=\sum_g\Ret_g\) & coupling columns, their mediator images and the grouping formula of Lemma~\ref{lem:a-return}; \(w\) alone is the witness and \(w_e\) an edge weight\\
\(\bfe_a\), \(\widetilde{\bfe}_a\), \(\mathbf h\), \(\boldsymbol\delta\), \(b_{\cdot j}\), \(u_{\cdot j}\) & coordinate vectors on the mediator rows and the column data of Appendices~\ref{app:relay} and~\ref{app:markerrelay}; \(e_g\) is a polarity\\
\(\Phi\), \(\Phi_{\rm in}\), \(\Md\), \(\mathcal D\), \(\Pi_*\), \(\Pi^0_g\), \(B_{\mathcal K}\), \(\mathsf h_g\) & data operator, its initial-position part, difference penalty and its operator, split-group and initial-position projections, norm bound and initial-hop norm of Lemma~\ref{lem:a-orient} and Appendix~\ref{app:scarcity}; \(M\) alone is the pulse parameter of Theorem~\ref{th:main}\\
\(\mathsf w\), \(\mathsf a_{ij}\), \(w_i\), \(d_i\), \(\mu_s\), \(G_s\), \(\Ghat_s\), \(c_\pm,d_\pm\), \(\mathsf g_i\), \(A_\pm\), \(K_A,K_\times,J_0,h_0,B_0,\varsigma\) & gadget quantities of Appendices~\ref{app:score}--\ref{app:order}; \(A\) alone is the field constant of~\eqref{eq:fields}\\
\(N_{\rm try}\), \(N_{\rm sh}\), \(R_*\), \(L_H\), \(\epsilon_{\rm sim}\) & numbers of trials, shots and product-formula steps, the coefficient sum and the simulation error (Appendices~\ref{app:scarcity} and~\ref{app:cost})\\
\end{longtable}
\end{small}
Throughout this appendix \(n=|V|\), the graph is \(G_u\), and the notation of Section~\ref{sec:model} is in force: \(\Cut(z)\) is the cut of a sign vector \(z\), \(\xi\) is the seed, \(\pa_\lambda(v)\) is the Pauli of label \(v\) in the packing under discussion, and \(\psi_z\) is the product of cube poles with signs \(z\), so \(\psi_\xi=\Omega\).
For every \(z\) and every full packing, \(\Cut(z)=\avg{H_\lambda}_{\psi_z}\) by the remark after~\eqref{eq:input}; this identity is used repeatedly.
Rails carry the frame of Section~\ref{sec:rails}, with one polarity \(e_g\in\{\pm1\}\) per register \(g\) of rails: \(P_i\), \(Q'_i=e_gQ_i\), \(Z'_i=e_gT_i\), \(n_i=(I-Z'_i)/2\), and the lowering operator \(a_i=(P_i+\ii Q'_i)/2\), so that \(a_i\) takes the occupied state \(\ket1\) to the empty state \(\ket0\) and
\begin{equation}\label{eq:a-hop}
 \hop_{ij}=a_i^\dagger a_j+a_j^\dagger a_i=\tfrac12(P_iP_j+Q'_iQ'_j)
\end{equation}
is the symmetric hop between rails \(i\) and \(j\).
The proof is organized as in Section~\ref{sec:organization}: a classical score (\ref{app:logic}), a quantum program (\ref{app:history}--\ref{app:diagonal}), its realization as a cost Hamiltonian switched on by one exchange (\ref{app:frame}--\ref{app:markerrelay}), the classical analysis of the graph (\ref{app:score}--\ref{app:order}), and the dynamical conclusions (\ref{app:threshold}--\ref{app:cost}).
Part (iv) is proved in Appendix~\ref{app:score}, (i) in Appendix~\ref{app:gw}, (ii) in Appendix~\ref{app:order}, (iii) in Appendices~\ref{app:threshold} and~\ref{app:cost}, and (v) in Appendix~\ref{app:scarcity}.

\subsection{A quadratic score with a recoverable witness}\label{app:logic}
This part uses only classical computation.
We need a gap construction, because a claim about \emph{any} improvement requires an extraction procedure for very imperfect proofs.

\paragraph{A bit test with constant loss.}
Let an instance \(u\) have a unique binary witness \(w\) of a prescribed polynomial length \(\mw\), verifiable in deterministic polynomial time; padding can be part of the relation.
For Theorem~\ref{th:adv} the witness is the sorted complete prime factorization, and the check verifies the product, the ordering, the padding and primality by a polynomial-time primality test~\cite{aks}.
We assume that the witness exists for every input of the family.

Encode \(w\) by a polynomial-length binary word \(\Enc(w)\) such that a fraction at most \(1/32\) of errors can be corrected in deterministic polynomial time.
One choice is the following.
Let \(\mathsf q\) be the first power of two at least \(4\mw+4\), and view the \(\mw\) bits as the coefficients of a polynomial \(p\) of degree less than \(\mw\) over the field with \(\mathsf q\) elements.
Evaluate \(p\) at all \(\mathsf q\) points and replace each field symbol by its binary Hadamard word of length \(\mathsf q\) with respect to a fixed vector-space basis.
The field can be built by exhaustive search for an irreducible polynomial of degree \(\log_2\mathsf q\), even testing divisibility by enumeration.
Two different symbols disagree in half of their Hadamard positions.
Decode each inner word to its nearest symbol, breaking ties by a fixed rule; at most \(\mathsf q/8\) symbols can then be wrong.
For the resulting table \((\alpha,y_\alpha)\) solve the linear system
\[
 \Xi(\alpha)\,y_\alpha=\Xi_0(\alpha),\qquad \deg\Xi\le\mathsf e,\quad \deg\Xi_0<\mw+\mathsf e,\qquad \mathsf e=\lfloor\mathsf q/8\rfloor
\]
for a nonzero pair \((\Xi,\Xi_0)\).
Such a pair exists: take \(\Xi\) vanishing on the erroneous positions and \(\Xi_0=p\Xi\).
Any solution has \(\Xi_0-p\Xi\) zero on at least \(\mathsf q-\mathsf e\ge\mw+\mathsf e\) points, hence identically zero.
Thus \(\Xi\ne0\) and polynomial division recovers \(p\), hence \(w\).
This is the usual interpolation decoder with an error locator.

We use the PCP theorem in its standard form~\cite{almss,dinur}: for three-colorability there is a verifier that reads a binary proof of polynomial length at a constant number of positions chosen with \(O(\log N_{\rm v})\) random bits, where \(N_{\rm v}\) is the number of vertices of the graph; a three-colorable graph has a proof accepted with probability one, and for a graph that is not three-colorable every proof is rejected with probability at least \(\delta_*>0\).
We also use that a perfect proof is constructible in deterministic polynomial time from a coloring.
This holds for the standard constructions, whose completeness arguments encode a given assignment by explicit polynomial-time maps (low-degree extensions, consistency tables and the proofs of the composed inner verifiers); the algebraic proof of Amireddy et al.~\cite[Thm.~2.2, Sec.~7 and App.~E]{aspcp} states the construction of the proof from the coloring explicitly.
Only these three properties are used below.
Enumerating the \(2^{O(\log N_{\rm v})}\) random strings gives the test list, with repetitions.
For adaptive queries take the union of the bounded binary decision tree of one test, still a constant number of coordinates.

For each position \(i\) of \(\Enc(w)\) and each bit value \(\mathsf b\in\{0,1\}\), construct a separate instance of this theorem for the assertion that the encoding of a valid witness has bit \(\mathsf b\) at position \(i\).
The preliminary reduction to three-coloring may be any efficient witness-preserving one; for definiteness, unroll the polynomial-time check into a Boolean circuit with free witness wires and one variable per gate value.
The local truth tables give clauses of width at most three, and one clause fixes the output.
An assignment of the witness wires extends to the gate variables by evaluation.
Pad short clauses by repetition, and convert each disjunction \(x\vee y\vee z\) into
\[
 \mathrm{NAE}(x,y,d),\qquad \mathrm{NAE}(\neg d,z,\mathrm{false})
\]
with a fresh bit \(d\), where \(\mathrm{NAE}\) requires at least one value of each kind: if \(x=y\) the first condition forces \(d=\neg x\), and otherwise a suitable \(d\) exists.
Use a base triangle for true, false and a third color; join each variable and its negation to each other and to the third color; for each \(\mathrm{NAE}\) add a new triangle whose three vertices are joined one each to the literal or constant vertices.
The triangle is colorable exactly when its three neighbors are not all of one color, by a suitable permutation of the colors.
Every forward extension is efficient.

A candidate solution contains a proposed codeword \(\hat w\) and both proof tables for each position.
For a uniformly random position \(i\), use only the tests of the instance for the claimed value \(\hat w_i\); pad the random strings of all instances to a common length.
A test is now an explicit truth table on \(\hat w_i\) and the two constant query sets.
Let \(\rho_{\rm rej}\) be the average rejection over positions and tests.
Then
\begin{equation}\label{eq:a-pcp}
 \rho_{\rm rej}\ \ge\ \delta_*\,\frac{\dt(\hat w,\Enc(w))}{|\Enc(w)|},
\end{equation}
where \(\dt\) is the Hamming distance.
Indeed, for a wrong bit \(\hat w_i\ne\Enc(w)_i\) the checked graph is not three-colorable, by uniqueness of the witness, so a fraction \(\delta_*\) of its tests reject; for the correct word perfect acceptance is attained, with tables computable from \(w\), and unused tables may be zeroed.
The tests use the PCP theorem separately on each bit; no satisfying assignment is ever decoded from a generic PCP proof.

\paragraph{Turning a proof into an improvement.}
Fix small positive rational constants \(\rho_-<\rho_+<\min(1/32,\delta_*/64)\); the reward \(\rho\in(\rho_-,\rho_+)\) is chosen in Appendix~\ref{app:diagonal} after the other coefficients.
Let \(b\) be a new bit, the activation bit.
The configuration \(b=0\) with all other bits zero is the reference.

\begin{lemma}[A verification score]\label{lem:a-score}
There is a quadratic polynomial on bits
\begin{equation}\label{eq:a-logical}
 f(y)=\rho\,b-\Pen(y)
\end{equation}
with the following properties.
\begin{enumerate}
\item \(\Pen\) is nonnegative on bits, \(\Pen(0)=0\), and \(\Pen(y)>0\) whenever \(b=0\) and \(y\ne0\). For \(b=1\), \(\Pen(y)\ge\rho_{\rm rej}\), the average rejection of the proof tables in \(y\).
\item The sum of the absolute coefficients of \(\Pen\) is bounded by a constant, and all coefficients lie on a common rational grid of inverse-polynomial spacing. A maximizing assignment with \(f=\rho\) is computable from \(w\) in polynomial time, and any assignment with \(f>0\) yields \(w\) in deterministic polynomial time.
\item Any polynomial number \(N_{\rm c}\ge1\) of additional bits \(b_1,\dots,b_{N_{\rm c}}\) can be included, required to copy \(b\) at full score; a positive score requires at least \((1-\rho)N_{\rm c}\) of them to be one. A designated bit \(b_{\rm c}\) carries the constraint \(b_{\rm c}=b\) with an inverse-polynomial weight \(\nu>0\) and participates only through coefficients \(O(\nu)\). Other prescribed zero bits are allowed.
\end{enumerate}
\end{lemma}
Inverse-polynomial grids refer to the polynomial-size parameters, such as \(N_{\rm c}\), fixed in Appendix~\ref{app:history}.
\begin{proof}
Represent the accept table of each test by a bounded fan-in circuit of AND and NOT gates with private gate variables.
For an AND gate \(z'=xy\) charge \(xy-2(x+y)z'+3z'\), which is zero for a correct output and at least one otherwise.
For a NOT gate charge \((z'-(b-x))^2\), replacing the constant one by \(b\).
Require the test output to equal \(b\) by a squared penalty.
Average the entire gate and output loss over the test list.
It vanishes when all bits are zero, and when \(b=1\) each rejecting test costs at least one before averaging, which gives property 1 with \(\Pen\ge\rho_{\rm rej}\).
Add \(N_{\rm c}^{-1}\sum_j(b_j-b)^2\) and \(\nu(b_{\rm c}-b)^2\).
For all remaining bits that must vanish when \(b=0\), add \(x(1-b)\) with equal positive weights of total at most one; bits prescribed zero even at full score may instead be charged linearly.
These last clauses exclude \(b_{\rm c}\).
Replace the square of a single bit by the bit.
The coefficients lie on the required grid because only a constant number of global normalizations with polynomial denominators occur, and the triangle inequality gives the coefficient bound because each test has constant size.

For a positive score \(b=1\); the copy count follows from the copy penalty; and~\eqref{eq:a-pcp} with \(\rho_{\rm rej}<\rho<\delta_*/64\) gives \(\dt(\hat w,\Enc(w))/|\Enc(w)|<1/64<1/32\), within the decoding radius, so the decoder above returns \(w\).
Conversely the assignment built from \(w\) sets \(b=1\), all copies accordingly, and computes the proof and gate bits honestly, attaining \(f=\rho\).
\end{proof}

\paragraph{Why amplify the verification.}
With an ordinary verification circuit, an unnormalized sum of the same gate penalties and a reward below one already makes any positive score reveal a valid witness, and that version is much smaller.
Its total coefficient weight, however, grows with the computation.
Inequality~\eqref{eq:a-pcp} is what makes the available improvement a constant fraction of the total edge weight.

\subsection{Computing one of the maximizing assignments}\label{app:history}
We use a uniform polynomial-time quantum algorithm that returns the specified witness with probability at least \(2/3\).
For prime factorization this is Shor's algorithm~\cite[Secs.~3--5]{shor}, iterated and checked.
We use the uniform real-gate model with Hadamard, Toffoli, NOT and controlled NOT~\cite{shi,aharonov}.
Only real symmetric elementary gates are needed: in the Clifford and \(\gateT\) description a real extra bit holds the real and imaginary parts, a phase on a wire becomes a rotation of this bit controlled by the wire, the rotation in its real plane is a product of two reflections, and each controlled reflection is real symmetric with real symmetric single-bit factors in a two-term expansion.
Measurements and classical control are replaced by a unitary record and reversible control, deferring the final measurement.
The bounded-error algorithm is fixed before it is amplified.

\paragraph{A clean computation and the sizes in the construction.}
Let \(n_{\rm in}\) be the public input length.
Amplify the algorithm by independent repetitions and reversible majority, as in the proof of Corollary~\ref{cor:bqp}, using the fact that the preferred answer is fixed on this input.
Classical computations, including those of the proof bits of Lemma~\ref{lem:a-score}, are performed reversibly by writing intermediate gate values into fresh bits and reversing after copying.
Obtain all required output bits, copy them to fresh zero wires and invert the whole computation except for the copy.
If the desired output before copying has probability at least \(1-\eta\), the resulting vector differs in norm by at most \(2\sqrt\eta\) from the desired output with all computation wires clean: compare the copying step with writing the desired constant string, which agree on the good component, and note that uncomputation is an isometry.
Take \(\eta\le2^{-n_{\rm in}}\).
The algorithm writing the proof needs to be correct only when supplied with the correct witness; give it a fixed time bound and an arbitrary default on invalid inputs.

The registers are specified so that no step requires knowing the final size of the construction.
\begin{enumerate}
\item For every logical bit of the proof calculation allow two registers, a main bit and a copy to be checked for equality. This includes the code bits, the proof tables and the gate bits of the tests; both output values are copied at the same time. There are also two registers each for \(b\), for every \(b_j\) and for \(b_{\rm c}\). The activation values at a successful computation are public constants equal to one. The main \(b\) register is never touched until one specified late step. The other copies of these constants are set by NOT gates. An unused zero companion may be added for every work wire, with both output values prescribed zero.
\item Use one central register containing a clock and two scratch bits; it represents the main \(b_{\rm c}\). All other registers, including its companion, are satellites, each a single bit. The scratch starts and finishes at zero. Every elementary gate is implemented by steps each of which meets at most one satellite, by moving controls to the scratch with swaps, acting, and moving them back; a swap is three controlled NOTs. Thus each elementary step \(\mathsf G_j\) is a real symmetric unitary on the nonclock wires and a sum of a bounded number of products of real symmetric matrices across the scratch and a single satellite. A Toffoli with controls in the scratch, for instance, uses their joint projector, its complement, the identity and the bit flip.
\item Compile the proof and work computation before adding the \(N_{\rm c}\) copy bits \(b_j\). Choose \(N_{\rm c}\) at least the compiled step count, the input length and the number of registers so far, say their sum plus ten. Add \(N_{\rm c}\) pairs of satellites with the prescribed two NOTs per pair, and the other constant assignments except for the main \(b\). The step count so far is \(O(N_{\rm c})\). Insert at least \(N_{\rm c}\) identity steps. At step \(h\) flip the main \(b\) by one NOT. Append an idle suffix ending at step \(L\). Choose \(L=C_\varepsilon h\) with a fixed integer \(C_\varepsilon\) so large that~\eqref{eq:window} holds, that is \(0<\theta=h/L=1/C_\varepsilon<\tfrac12\sin^2(\varepsilon\pi/2)\). All registers and gates can now be counted: \(L=\Theta(N_{\rm c})\), and the sum of the register dimensions, including \(4(L+1)\) for the center, is \(\Theta(L)\). In particular the activation copies have linear multiplicity.
\end{enumerate}
No quantum program needs the coefficients of \(\Pen\) to write its output: it knows that the copy bits are to be one and the unused work bits zero, and the proof calculation uses the test list before its objective weights are chosen.
We take \(\nu=L^{-4}\) for the small coefficient in Lemma~\ref{lem:a-score}.
The construction does not expand the circuit recursively when adding the constraints on its work bits.

\paragraph{A weighted path of histories.}
Consider the operator
\begin{equation}\label{eq:a-hist}
 H_{\rm p}=\sum_{j=1}^{L}\sqrt{j(L-j+1)}\,\big(\ket j\bra{j-1}+\ket{j-1}\bra j\big)\otimes\mathsf G_j ,
\end{equation}
the history construction of Feynman~\cite{feynman} with the transfer weights~\eqref{eq:pathweights} at \(M=1\), as in Lemma~\ref{lem:transfer}~\cite{peres,pst}.
The center-versus-satellite product property holds with the clock inside the central register; the matrices have entries only between neighboring clock slices, each of dimension four.
Starting with clock zero and nonclock input \(\psi_0\), the vector at time \(\tau\) is
\begin{equation}\label{eq:a-binom}
 \Psi(\tau)=\sum_{j=0}^{L}\binom Lj^{1/2}(\cos\tau)^{L-j}(-\ii\sin\tau)^j\,\ket j\otimes\mathsf G_j\cdots\mathsf G_1\psi_0 .
\end{equation}
Indeed, applying the corresponding gate prefix at each clock position conjugates the scalar weighted path to~\eqref{eq:a-hist}, since the gates are self-adjoint; the scalar path is the sum of Pauli \(X\) matrices on \(L\) spins restricted to their symmetric subspace, ordered by Hamming weight, and the product of the \(L\) rotations from the all-zero string gives~\eqref{eq:a-binom}.
These \(L\) spins are a device for computing amplitudes, not a register of the algorithm.

Write
\begin{equation}\label{eq:a-ph}
 p_h(\tau)=\Pr\big(\mathrm{Bin}(L,\sin^2\tau)\ge h\big).
\end{equation}
The probability that the main \(b\) has flipped is exactly \(p_h(\tau)\).
For \(\varepsilon\pi/2\le\abs\tau\le\pi/2\), inequality~\eqref{eq:window} and Hoeffding's inequality give \(p_h=1-e^{-\Omega(L)}\); here and below this notation allows zero failure.
In the whole region \(\abs{\sin^2\tau-\theta}\le N_{\rm c}/(3L)\) the probability of a clock position earlier than \(h-N_{\rm c}\) is exponentially small in \(L\), so every other satellite there already holds its desired output up to a small error in measurement probability.
Conditional on the clock position the uncomputation error is at most \(2\sqrt\eta\) in vector norm.
A diagonal test of the central register sees a noninitial basis position with the same high probability, since every nonzero clock position is noninitial.

For the accuracy statements fix an arbitrary constant \(B_*>0\) and put
\begin{equation}\label{eq:a-kappa}
 \kappa=L^{-B_*}.
\end{equation}
The uncomputation error can be made smaller than any fixed fraction of \(\kappa\) for all large \(n_{\rm in}\), because \(L\) is polynomial in \(n_{\rm in}\).
The physical construction below allows further vector errors of order \(\kappa\), up to a common phase, uniformly for \(\abs\tau\le\pi/2\).
The choice of precision changes coupling strengths and the action bound; it leaves the sizes of the registers unchanged.

\subsection{Registers with diagonal interactions}\label{app:registers}
The path operator~\eqref{eq:a-hist} contains products of noncommuting matrices.
A much more restrictive form is needed before it can become part of a cut Hamiltonian.
The carriers of the register positions will be single qubits, called rails as in Section~\ref{sec:rails}.
A legal register state at this stage has exactly one occupied rail, so the single-register space is spanned by the names of its rails.

\begin{lemma}[Restricting the interactions]\label{lem:a-register}
For any fixed \(B_*>0\) and \(\kappa=L^{-B_*}\) there is a real program \(\mathcal F\) on registers with a total of \(O(L)\) rails such that:
\begin{enumerate}
\item \(\mathcal F\) is a sum of real symmetric single-register matrices and of diagonal interactions between pairs of registers. All entries and the sum of their absolute values are polynomially bounded; there is a polynomial-time description, and the entries can be taken rational on a common inverse-polynomial grid.
\item Each register \(g\) has one distinguished initial rail, indexed by zero. The other rails come in disjoint groups of sixteen. The subspace spanned by the uniform vector of each group and by the initial rail is invariant.
\item From the product of the distinguished rails, the evolution under \(\mathcal F\) approximates~\eqref{eq:a-binom} in an isometric encoding to vector-norm error \(O(\kappa)\), uniformly for \(\abs\tau\le\pi/2\). The encoding sends the initial basis state of each register to its distinguished rail and every other basis state to the uniform vector on its own group of sixteen rails. Some groups may be unused in the ideal evolution.
\end{enumerate}
The satellite sizes are bounded by a constant. Write \(m_g\) for the number of rails of register \(g\) and \(\rails=\sum_gm_g=\Theta(L)\).
\end{lemma}
\begin{proof}
First enlarge each register \(g\) by a real isometry \(V_g\).
Let \(i\) run over its original basis and mark the unordered pairs \(\{i,j\}\) at which a required symmetric factor of~\eqref{eq:a-hist} can have an off-diagonal entry.
Each basis index lies in boundedly many pairs: in the center only two adjacent clock slices of four states each contribute, and a satellite has one possible partner.
Let \(\mathsf D_*\) be a fixed integer at least twice the largest incidence.
Take as rows of \(V_g\)
\[
 a_*\,e_i^{\top}\ \text{for each }i,\qquad
 \eta_*(e_i+e_j)^{\top},\ \eta_*(e_i-e_j)^{\top}\ \text{for each marked pair},
\]
and add rows \(\eta_*e_i^{\top}\) as needed so that each column has exactly \(\mathsf D_*\) nonzero entries in the extra rows.
Set
\[
 a_*=\frac{1-\mathsf D_*\eta_0^2}{1+\mathsf D_*\eta_0^2},\qquad \eta_*=\frac{2\eta_0}{1+\mathsf D_*\eta_0^2}
\]
for a small positive inverse power of two \(\eta_0\).
The columns are orthonormal.
If \(I_g\) denotes the embedding into the first block of rows, then \(\norm{V_g-I_g}=\sqrt{2-2a_*}=O(\eta_0)\).
Take \(\eta_0\) of order \(\kappa/L\) or smaller, still inverse polynomial.
For the tensor products \(V_\otimes\) and \(I_\otimes\) of these maps, \(\norm{V_\otimes-I_\otimes}=O(\kappa)\) by telescoping isometries.

Every needed symmetric matrix is the compression \(V_g^{\top}\mathsf D_gV_g\) of a diagonal matrix \(\mathsf D_g\): a diagonal unit uses the primary position with coefficient \(1/a_*^2\), and a symmetric off-diagonal unit uses the difference of the two extra projections of its pair divided by \(2\eta_*^2\).
Apply this to both factors of each product in~\eqref{eq:a-hist}, leaving identities exact.
The resulting diagonal sum \(\mathsf D_{\rm p}\) satisfies
\[
 V_\otimes^\dagger\mathsf D_{\rm p}V_\otimes=H_{\rm p},\qquad \norm{\mathsf D_{\rm p}}\le K_{\rm p}
\]
for a computable polynomial bound \(K_{\rm p}\ge1\), by the explicit coefficient sum.

Use a large positive penalty in the program,
\[
 \mathcal F_1=\Delta_{\rm iso}\sum_g(I-V_gV_g^{\top})+\mathsf D_{\rm p},\qquad \Delta_{\rm iso}>2K_{\rm p},
\]
each local matrix extended by the identity on the other registers.
To see the accuracy of this restriction directly, put \(\Pi_\otimes=V_\otimes V_\otimes^\dagger\) and \(\Pi_\otimes^\perp=I-\Pi_\otimes\).
On the range of \(\Pi_\otimes^\perp\), \(\Pi_\otimes^\perp\mathcal F_1\Pi_\otimes^\perp\ge\Delta_{\rm iso}-K_{\rm p}\) by the commuting projection terms.
Let
\[
 \Upsilon=V_\otimes-(\Pi_\otimes^\perp\mathcal F_1\Pi_\otimes^\perp)^{-1}\Pi_\otimes^\perp\mathsf D_{\rm p}V_\otimes,
\]
where the inverse acts on that range only.
Then \(\norm{\Upsilon-V_\otimes}\le K_{\rm p}/(\Delta_{\rm iso}-K_{\rm p})\) and
\[
 \norm{\mathcal F_1\Upsilon-\Upsilon H_{\rm p}}\le2K_{\rm p}^2/(\Delta_{\rm iso}-K_{\rm p}).
\]
Indeed the \(\Pi_\otimes^\perp\) component of \(\mathcal F_1\Upsilon\) vanishes, and the extra \(\Pi_\otimes\) component relative to \(V_\otimes H_{\rm p}\) carries one more factor of \(\mathsf D_{\rm p}\).
Integrate the derivative of \(e^{-\ii(\tau-s)\mathcal F_1}\Upsilon e^{-\ii sH_{\rm p}}\) over \(s\).
Choosing \(\Delta_{\rm iso}\) a power of two of order \(K_{\rm p}^2/\kappa\) with a sufficiently large multiplier gives the evolution estimate on \(V_\otimes\); replacing \(V_\otimes\) on both sides by \(I_\otimes\) costs only \(O(\kappa)\).
In particular the starting state needs no coherent preparation of redundant rows.

All gates and path coefficients above can be evaluated to polynomial-bit accuracy in polynomial time.
Now approximate the local and diagonal matrices of \(\mathcal F_1\) by symmetric matrices on a common dyadic grid.
With polynomially many entries of polynomial size, a denominator polynomial in \(L\) makes the total entry error \(O(\kappa)\), and Duhamel's formula gives the same order of evolution error.
This rounding precedes the next encoding.

Finally keep the primary position of the initial basis state of each register as one rail, also in the center, and replace every other position by sixteen rails, representing that basis vector by the uniform normalized vector with amplitude \(1/4\) on each.
For a diagonal term copy the value to all new positions; for an off-diagonal entry use the same coefficient times the outer product of the two normalized vectors plus its transpose.
These matrices preserve the specified subspace and act there as before.
They have a polynomial common denominator and change the number of positions by at most a constant factor.
This is \(\mathcal F\).
\end{proof}

Redundant rows are used because diagonal matrices commute on the larger space while their compressions need not.
The final repetition in groups of sixteen serves a different purpose: when such a position carries probability one, no individual rail has probability above \(1/16\), whereas a register in its initial basis state has a single rail carrying the whole probability.
This difference is visible in the signs of the local means.

\subsection{Registers that test the packing}\label{app:markers}
A small set of required signs detects whether the packing permits the right transitions.
These signs are public; knowing all of them still leaves the verification problem of Appendix~\ref{app:logic}.

Take \(r=L\) extra qubits called mediators.
Their \(3r\) labels are initially arranged in \(r\) triples; write the three columns of this list as \(X,Y,Z\) and the row indices as \(0,\dots,r-1\).
Only the \(X\) entries of rows \(0\) and \(1\) will be moved.
The number of rows grows with \(L\) in order to measure how much is lost by choosing groups at random.
This part gives the test specification; Appendices~\ref{app:relay} and~\ref{app:markerrelay} prove that one Hamiltonian realizes it.

\paragraph{Tests and their sizes.}
Beyond the ordinary registers of Lemma~\ref{lem:a-register}, add \emph{marker} registers, grouped in pairs.
Each is to display logical one in the desired optimum.
The two members of a pair have polarities \(+1,-1\) in that order.
Their couplings use two parameters, an ignored mediator letter \(\iota\in\{X,Y,Z\}\) and a constant \(\mathsf c\in\{0,1/2\}\).
There are two types.
\begin{enumerate}
\item Two mandatory pairs. One ignores \(Y\), the other \(Z\). Within each pair \(\mathsf c=0\) at the positive member and \(\mathsf c=1/2\) at the negative member.
\item \(L\) repeated pairs. Both members have \(\mathsf c=0\) and ignore \(Z\). Each pair is checked at weight \(1/L\). These pairs quantify the fraction of favorable packings with arbitrary letters and the cost of changing many letters.
\end{enumerate}
Each marker starts on one distinguished rail.
Its desired program is an independent weighted path as in~\eqref{eq:a-hist}, with no other wires, identity gates and a fixed length \(s_*\); each noninitial position uses sixteen rails as in Lemma~\ref{lem:a-register}.
Choose \(s_*\) so large that
\[
 (1-\theta/2)^{s_*}\le1/100 .
\]
Thus whenever \(\sin^2\tau\ge\theta/2\) the initial rail has occupancy \(\cos^{2s_*}\tau\le1/100\), and at no time does any single noninitial rail have occupancy above \(1/16\).
The path couplings are rounded before the sixteen-fold encoding with total error \(O(\kappa)\) over all markers.
The only required hops out of each distinguished rail go to the first sixteen other rails and have bounded magnitude depending only on \(\varepsilon\).

Write \(\mathcal F\) also for the enlarged program including these independent paths, and let the rail count \(\rails\) include the markers; it remains \(\Theta(L)\).

\paragraph{Which outcomes the tests require.}
Suppose first that the columns are preserved, each triple of the packing containing one label of each letter.
For an ignored letter \(\iota\) consider the relative permutation between the two other columns, and let \(C_*\in\{0,1,2\}\) be the number of pairings of a row-\(0\) label in one of these columns with a row-\(1\) label in the other.
The mandatory pair with this \(\iota\) enforces \(C_*=2\): if \(C_*=0\) its positive member has no transition out of the distinguished rail in the effective program, and if \(C_*=1\) its negative member has none (Appendix~\ref{app:markerrelay}).
If both required counts equal two, then \emph{all} markers and all ordinary registers realize their desired programs.

Without preservation of the columns a marker can still be blocked.
It suffices that the sixteen triples carrying its first noninitial position are split between even and odd permutations of their letters relative to the reference.
The difference penalty introduced in Appendix~\ref{app:relay} then excludes that entire position up to an arbitrarily small inverse-polynomial error, uniformly in the choice of mediator packing (Lemma~\ref{lem:a-orient}).

\subsection{A score depending only on occupation counts}\label{app:diagonal}
So far the proof bits are classical variables and the program states have one occupied rail per register.
We now put both descriptions on the same binary variables.
Let \(n_{gj}\) indicate occupation of rail \(j\) of register \(g\), and define
\[
 k_g=\sum_jn_{gj},\qquad x_g=1-k_g .
\]
As operators, all \(x_g\) vanish on the one-excitation-per-register subspace.
Under sign decoding, however, the sixteen-rail representation of an occupied noninitial position has \(k_g=0\).
We need a score that rewards a correct assignment of these decoded bits while handling every integer count \(0\le k_g\le m_g\).

Use two ordinary registers for each logical bit \(i\) of \(y\), indexed \((i,+)\) and \((i,-)\), with polarities \(e_g=+1,-1\) respectively; these polarities determine which signs of pair coefficients can be implemented with positive edges.
The main register is the positive one.
Thus the center is \((b_{\rm c},+)\) and its negative companion has constant size.
The marker pairs also carry the two polarities, but they are not part of \(y\); a fully consistent assignment sets both members of every marker pair equal to the main activation bit.

Put
\begin{equation}\label{eq:a-dg}
 d_g=-\frac{e_g}{16\,r\,\rails}
\end{equation}
for every register \(g\).
For a marker pair \(p\) write \(u_p=x_{p,+}\), \(v_p=x_{p,-}\), and define
\begin{align}
 P_{\rm m}(x)&=\sum_p\Big\{\omega_p\big[(u_p-v_p)^2+(v_p-x_{b,+})^2\big]-d_{p,+}u_p-d_{p,-}v_p\Big\},\label{eq:a-markpen}\\
 \omega_p&=\begin{cases}1&\text{mandatory},\\1/L&\text{repeated}.\end{cases}\notag
\end{align}
For integer counts each summand dominates one half of its weighted sum of squares, since \(d_{p,+}=-d_{p,-}\) and \(\abs{d_{p,+}}\le\omega_p/2\) for large \(L\).
Thus a mandatory disagreement costs at least one half, and a fraction \(\alpha\) of disagreeing repeated pairs costs at least \(\alpha/2\).
The small linear terms in~\eqref{eq:a-markpen} serve an exact identity between two intermediate energies in Appendix~\ref{app:return}.

\begin{lemma}[A diagonal score]\label{lem:a-diagonal}
There is a quadratic polynomial \(D_0(k)\) in the counts with the following properties.
\begin{enumerate}
\item After replacing squares of indicators by the indicators, its absolute coefficient sum in the individual \(n_{gj}\) is bounded by a constant, and the coefficients have a common polynomial denominator. For two different rails, in registers \(g,g'\) possibly equal, the coefficient of their product multiplied by \(e_ge_{g'}\) is strictly negative, of magnitude at least \(2/\rails^2\).
\item At the vector \(\mathbf1\) of unit counts \(D_0=0\). At every other integer count vector it is separated from zero by an inverse polynomial. For every integer count vector
\begin{equation}\label{eq:a-repair}
 D_0(k)\le f(y),\qquad y_i=\max\{0,x_{i,+}\},
\end{equation}
with strict inequality if some \(x_g\) is negative, or two copies disagree, or a marker disagrees with \(x_{b,+}\). For a fully consistent assignment of bits there is equality.
\item Hence \(D_0\le\rho\), with equality on the logical maximizing assignments with both copies correct. Any positive value requires \(k_{b,+}=0\), more than \((1-\rho)N_{\rm c}\) of the main copy indicators \(x_{b_j,+}\) equal to one, and a polynomially extractable witness. It also requires all mandatory markers and all but a fraction \(2\rho\) of the repeated pairs to be set to one.
\end{enumerate}
\end{lemma}
\begin{proof}
Collect coefficients in the square-free version of \(f\).
Use main registers for linear terms and for negative products.
For a positive coefficient on distinct bits, use the main register of one bit and the negative companion of the other; the assignment of roles is arbitrary and fixed.
Let \(w_i\) bound the sum of absolute coefficients incident on bit \(i\) plus \(\rails^{-4}\), taking the actual sum with the reward coefficient bounded by one, and choose these numbers before \(\rho\).
Subtract the copy losses \(2\sum_iw_i(x_{i,+}-x_{i,-})^2\) from the resulting polynomial, and call the result \(g(x)\).
On bits, replacing copied values in the products by the main values changes the product sum by at most the sum of \(w_i\) over mismatched bits; thus \(g\) is bounded by the main score, with strict loss for any mismatch.
All coefficients of \(g\) on products of distinct registers have the allowed sign when nonzero, since the cross coefficient in a copy loss is positive.

For ordinary registers let \(l_g\) bound the absolute incident coefficient sum of this polynomial at register \(g\), plus \(\rails^{-4}\), using the expanded squares and again budgeting one for the reward.
We may take
\[
 \sum_gl_g=O(1),\qquad l_{(b_{\rm c},\pm)}=O(L^{-4}),\qquad \sum_gl_gm_g^2=O(1),
\]
since the only bit whose register is large has the small participation \(\nu=L^{-4}\).
Define
\begin{equation}\label{eq:a-diagonal}
 D_0(k)=g(x)-2\sum_{g\ {\rm ordinary}}l_gx_g(x_g-1)-P_{\rm m}(x)-\frac1{\rails^2}\Big(\sum_ge_gx_g\Big)^2 .
\end{equation}
To check~\eqref{eq:a-repair}, clamp all negative \(x_g\) to zero.
The absolute change in \(g\) is at most \(\sum_{x_g<0}l_gx_g^2\): for two negative factors use \(2\abs{x_gx_{g'}}\le x_g^2+x_{g'}^2\), with one negative factor the other has magnitude at most one, and a negative integer has magnitude at most its square.
This loss is more than paid for by the middle term of~\eqref{eq:a-diagonal}.
The last square is always subtracted and vanishes for matching pairs.
The marker penalty is nonnegative and gives the required strict losses, including for a negative marker count when \(x_{b,+}\ge0\); if \(x_{b,+}<0\) there is already a strict loss at an ordinary register.
All these penalties vanish on a fully consistent assignment of bits.

Expanding the last square gives the strict floor \(2/\rails^2\) for every pair with the allowed sign.
The term with the \(l_g\) equals \(-2\sum_{g\ {\rm ordinary}}l_gk_g(k_g-1)\) and has this sign within a register.
The marker squares have negative diagonal coefficients in the score and connect only opposite polarities, with positive cross coefficients.
The diagonal squares already present in \(g\) from the copy penalties contribute nonpositively to the within-register pairs, and the other terms have the required sign by construction.
The coefficient sum after substitution is bounded using \(\sum_gl_gm_g^2=O(1)\) and \((\sum_gm_g)^2=\rails^2\); all sums refer to the original rail indicators, including the sixteen-fold expansions.
The markers have bounded size, their weights \(\omega_p\) sum to three, and the absolute sums of their linear coefficients are bounded.

Finally all coefficients except \(\rho\) lie on a common grid \(1/N_0\) with \(N_0\) polynomially bounded: the weights above are sums on the grid of Lemma~\ref{lem:a-score} enlarged by the stated powers of \(\rails\) and \(L\) and fixed constants, and we include the denominators of \(10/r\) and of every \(d_g\) in this grid, refining it by a fixed factor if needed.
Choose \(\rho\) an odd multiple of \(1/(2N_0)\) in the prescribed interval \((\rho_-,\rho_+)\).
When \(x_{b,+}=1\) the value is then nonzero on the integer grid.
When \(x_{b,+}\le0\), inequality~\eqref{eq:a-repair} and the strict cases give negativity except at the reference vector.
This proves the separation and, with Lemma~\ref{lem:a-score}, the remaining conclusions.
\end{proof}

The signed square in~\eqref{eq:a-diagonal} allows every subsequent small interaction to be written on a pre-existing positive edge.
The very small coefficient at the center prevents a large complete bipartite interaction there from exhausting the weight budget.

\subsection{From registers to physical spins}\label{app:frame}
On every rail use the laboratory axes~\eqref{eq:frame}.
For a rail \(i\) in register \(g\) the frame \((P_i,Q'_i,Z'_i)=(P_i,e_gQ_i,e_gT_i)\) is proper for both polarities, and \(n_i=(I-Z'_i)/2\).
In Appendices~\ref{app:frame}--\ref{app:score} the symbol \(P_i\) with a \emph{rail} index denotes this transverse operator; the physical Pauli of a label is one of \(X,Y,Z\) as before.
Use the computational basis of the frame, with occupation one at eigenvalue \(-1\) of \(Z'_i\).
Initially just the distinguished rail \(0\) of each register is occupied.
This is exactly a product of signed cube poles with identical signs within each physical triple: the labels of an occupied rail carry the sign \(-e_g\), those of an empty rail the sign \(e_g\), and the mediators, of polarity \(+1\), are empty.
In particular the reference input requires no coherent encoding beyond these local poles.

The lowering operator \(a_i=(P_i+\ii Q'_i)/2\) and the hop \(\hop_{ij}\) of~\eqref{eq:a-hop} are the tools: inside a one-excitation register \(\hop_{ij}\) is the symmetric hop between positions \(i,j\), a diagonal matrix on positions is a linear combination of occupations, and a diagonal interaction between two registers is a sum of products of two occupations.
Hence the matrices of \(\mathcal F\) have a two-site realization in the one-excitation subspace.
We alter this realization so that it can be switched on by one exchange of labels.

\paragraph{The unperturbed operator.}
The \(r\) mediators \(\med_a\), \(0\le a<r\), have positive polarity, are initially empty and have no mutual coupling.
Use
\begin{equation}\label{eq:a-h0}
 \Hun=D_0(k)-\Big(\Lambda+\sum_gd_gx_g\Big)\sum_an_{\med_a},\qquad \Lambda=\frac{10}r .
\end{equation}
Since \(\abs{x_g}\le m_g\) and \(\sum_g\abs{d_g}m_g=1/(16r)\), the coefficient in parentheses lies between \((10-1/16)/r\) and \((10+1/16)/r\).
The kernel of \(\Hun\) is exactly
\[
 \Hreg=\{k_g=1\text{ for all }g,\ \ n_{\med_a}=0\text{ for all }a\},
\]
as a simultaneous eigenspace.
Indeed when \(x_{b,+}\le0\), \(D_0\) is nonpositive with equality only at unit counts, and when \(x_{b,+}=1\) the half-grid choice of the reward still excludes zero after the mediator contribution.
Thus every other eigenvalue is at distance at least \(\Delta_0\ge1/\poly(L)\) from zero; the kernel may lie in the interior of the spectrum.
Write \(\Pi\) for the projection onto \(\Hreg\).

In Pauli terms, the coefficient of \(T_{\med_a}T_i\) for a rail \(i\in g\) is \(d_ge_g/4=-1/(64r\rails)\), and the coefficient of \(T_iT_j\) on two distinct data rails is at most \(-1/(2\rails^2)\), by Lemma~\ref{lem:a-diagonal}.
Each such term distributes its coefficient with the factor \(1/3\) over the nine products of physical Paulis.
The absolute longitudinal coefficient sum, including fields, is bounded independently of the input length; reduce squares of indicators first and then substitute \(n_i=(I-e_gT_i)/2\).
All fields will be implemented with extra spins held fixed (Appendix~\ref{app:score}); until then we work up to scalar shifts on those spins.

There is an invariance useful for comparisons.
Regrouping the \(3r\) mediator labels into arbitrary full triples with arbitrary letters leaves \(\sum_aT_{\med_a}\) unchanged as an operator: it is \(3^{-1/2}\) times the sum of all \(3r\) physical Paulis, one \(X\), \(Y\) and \(Z\) per new site.
Likewise the sum of the three letters representing \(T_i\) on a data triple is independent of their order.
Hence~\eqref{eq:a-h0} describes the same operator, in local coordinates, for every such reassignment.

\paragraph{Projection at a prescribed evolution time.}
We record the elementary error bound used to pass from a return through the mediators to a gate.
Second-order effective Hamiltonians are standard in perturbative gadgets and Hamiltonian simulation~\cite{kkr,cmp}; we need a time-domain estimate with the actual initial condition.

\begin{lemma}[Second-order evolution]\label{lem:a-second}
Let \(\Hun,\Pi,\Delta_0\) be as above, let \(V_1,W_1\) be Hermitian with \(\Pi V_1\Pi=0\), and let \(\Rres{}\) be \((-\Hun)^{-1}\) on the complement of the kernel and zero on the kernel. Put
\[
 H(t)=\Hun+tV_1+t^2W_1,\qquad \Keff=\Pi W_1\Pi+\Pi V_1\Rres{}V_1\Pi .
\]
For \(0<t\le1\) and \(\abs\tau\le2\),
\[
 \norm{\big(e^{-\ii\tau H(t)/t^2}-e^{-\ii\tau\Keff}\big)\Pi}\le t\,\poly\big(1+\norm{V_1}+\norm{W_1}+\Delta_0^{-1}\big),
\]
with an absolute, computable polynomial.
\end{lemma}
\begin{proof}
Define
\[
 \Upsilon_1=\Rres{}V_1\Pi,\qquad \Upsilon_2=\Rres{}(V_1\Upsilon_1+W_1\Pi),\qquad \Upsilon=\Pi+t\Upsilon_1+t^2\Upsilon_2 .
\]
The constant, linear and quadratic coefficients in \(t\) of \(H(t)\Upsilon-t^2\Upsilon\Keff\) vanish.
The remaining norm is at most \(t^3C_2\), where
\[
 C_2=\norm{V_1}\norm{\Upsilon_2}+\norm{W_1}(\norm{\Upsilon_1}+\norm{\Upsilon_2})+(\norm{\Upsilon_1}+\norm{\Upsilon_2})\norm\Keff .
\]
Integrate the derivative of \(e^{-\ii(\tau-s)H(t)/t^2}\Upsilon e^{-\ii s\Keff}\) over \(s\in[0,\tau]\), then replace \(\Upsilon\) by \(\Pi\) at the endpoints.
The cost is at most \(t(2C_2+2\norm{\Upsilon_1}+2\norm{\Upsilon_2})\), which is bounded as stated using \(\norm{\Rres{}}\le\Delta_0^{-1}\).
\end{proof}

\subsection{A formula for the effect of grouping labels}\label{app:return}
We now work with a perturbation \(tV_1\), \(t>0\) small, that connects mediators to data.
Besides ordinary transverse interactions it may include a longitudinal mediator operator times a transverse data operator; the sum of these contributions vanishes whenever all mediators are empty.
We derive a common formula for the effective transition amplitudes before specifying the coefficients.

\paragraph{Couplings on labels.}
Index the \(3r\) mediator labels by \(\alpha\) and let \(\sigma_\alpha\) be their physical Paulis in the packing under discussion.
For each rail \(j\) of a data register \(g\) choose a complex column \(\mathsf z_j\in\CC^{3r}\) with \(\sum_\alpha \mathsf z_{\alpha j}=0\); the register index is suppressed.
Include in \(V_1\) the terms
\begin{equation}\label{eq:a-V}
 \sum_\alpha\sigma_\alpha\big(\mathsf z_{\alpha j}a_{gj}+\overline{z_{\alpha j}}\,a_{gj}^\dagger\big)
 =\sum_\alpha\sigma_\alpha\big(\Re \mathsf z_{\alpha j}\,P_{gj}-\Im \mathsf z_{\alpha j}\,Q'_{gj}\big).
\end{equation}
A different proper transverse frame may be used at each data site.
The two constructions below ensure rational physical coefficients.
The columns label edges before any regrouping.

On empty mediators each \(\sigma_\alpha\) has the longitudinal contribution \(1/\sqrt3\), which cancels in~\eqref{eq:a-V} by centering.
The remaining contribution creates one mediator excitation.
Hence \(\Pi V_1\Pi=0\) for every assignment of the mediator labels.
This remains true if the letters at an individual data rail are permuted: a permutation induces an orthogonal action on the transverse plane preserving the longitudinal direction, which multiplies the column by a phase, with complex conjugation for odd permutations, as one sees by choosing orthonormal coordinates in the transverse plane and writing \(\mathsf z=\Re \mathsf z+\ii\Im \mathsf z\) in~\eqref{eq:a-V}; the column still sums to zero.
In formulas for an arbitrary packing use its resulting columns.

Write \(q(\alpha)\) for the mediator site containing label \(\alpha\), and let \(r_\alpha=\bra1\sigma_\alpha\ket0\) on that site in a proper frame with longitudinal direction \(T\).
On each triple the three values have common magnitude \(\sqrt{2/3}\), sum zero, and
\begin{equation}\label{eq:a-proj}
 \Re(\overline{r_\alpha}\,r_{\alpha'})=\mathbf1_{\alpha=\alpha'}-\tfrac13\qquad(q(\alpha)=q(\alpha')),
\end{equation}
the Gram matrix of the projections of the three coordinate axes onto the plane perpendicular to \(T\).
From the sector with empty mediators, the columns giving the amplitudes to excite a mediator while removing, respectively adding, the excitation on rail \(j\) are
\[
 (v_j)_a=\sum_{q(\alpha)=a}r_\alpha \mathsf z_{\alpha j},\qquad (w_j)_a=\sum_{q(\alpha)=a}r_\alpha\overline{z_{\alpha j}} .
\]
All sums use physical labels; the column \(w_j\) is unrelated to edge weights.

\paragraph{The return through a mediator.}
For \(b\in\{0,2\}\) let \(k^{(b,g)}\) be the count vector with unit counts except at \(g\), where the count is \(b\), and put
\begin{equation}\label{eq:a-Delta}
 D_{b,g}=\Lambda+d_g(1-b)-D_0\big(k^{(b,g)}\big).
\end{equation}
These quantities are at least \((10-1/16)/r\) and bounded above by a constant, since the count vectors \(k^{(b,g)}\) cannot have positive score by the compulsory copies in Lemma~\ref{lem:a-diagonal}.
For a marker,
\begin{equation}\label{eq:a-equal}
 D_{0,g}=D_{2,g}=:D_g .
\end{equation}
Indeed with all other \(x\) zero the score of a marker is \(-\mathsf f_gx_g^2+d_gx_g\) for some \(\mathsf f_g>0\), by~\eqref{eq:a-markpen} and~\eqref{eq:a-diagonal}, and \(x_g=1-b\) takes the values \(\pm1\); this is the purpose of the linear term in~\eqref{eq:a-markpen}.

\begin{lemma}[Grouping formula]\label{lem:a-return}
Write \(\Ret=\Pi V_1\Rres{}V_1\Pi\) on \(\Hreg\) as in Lemma~\ref{lem:a-second}. Then \(\Ret=\sum_g\Ret_g\) is a sum of single-register matrices, and in the register position basis
\begin{align}
 (\Ret_g)_{jk}&=\frac{\langle v_j,v_k\rangle}{D_{0,g}}+\frac{\langle w_k,w_j\rangle}{D_{2,g}},\qquad j\ne k,\label{eq:a-R}\\
 (\Ret_g)_{jj}&=\frac{\norm{v_j}^2}{D_{0,g}}+\frac{\sum_{l\ne j}\norm{w_l}^2}{D_{2,g}},\notag
\end{align}
with the inner product antilinear in its first argument. For a marker and \(j\ne k\) this reduces to
\begin{equation}\label{eq:a-centering}
 (\Ret_g)_{jk}=\frac2{D_g}\,\mathsf z_j^\dagger\big(I-\mathsf E_q\big)\mathsf z_k,\qquad (\mathsf E_q)_{\alpha\alpha'}=\tfrac13\mathbf1_{q(\alpha)=q(\alpha')} .
\end{equation}
\end{lemma}
\begin{proof}
One application of \(V_1\) must be followed by a return on the same mediator and the same register, to restore the counts.
Starting with a single excitation at \(k\), one possibility is to remove it, reaching a vacant register, and then to restore it at any \(j\); the other is to add a second excitation at \(j\ne k\) and then remove the one at \(k\).
These give the two terms of~\eqref{eq:a-R}, in the indicated orders, with the intermediate energies~\eqref{eq:a-Delta}.
For a return to \(k\) itself a newly added position must be the one removed.
In either case the denominator depends only on the changed count and the register, which proves the formula on a full tensor product basis.
When the denominators agree, the two numerators for different positions add the product \(\overline{r_\alpha}r_{\alpha'}\) and its conjugate inside each triple; applying~\eqref{eq:a-proj} gives~\eqref{eq:a-centering}.
\end{proof}

Equation~\eqref{eq:a-centering} makes the role of the packing explicit: it subtracts a block average over the selected triples, and the result determines a quantum matrix element.
On the classical side, knowing that an element is present still leaves the task of computing a verified string.

\subsection{Opening a path out of the initial position}\label{app:relay}
\paragraph{Ordinary registers.}
Write \(\bfe_0,\bfe_1\) for the first two coordinate vectors on the \(r\) mediator rows and put \(\widetilde \bfe_a=\bfe_a-r^{-1}\mathbf1\).
In the reference packing use, for each ordinary register \(g\), the following contribution to \(V_1\):
\begin{align}
 &\sum_a\sqrt2\,\mathbf h_a\,T_{\med_a}P_{g0}+\sum_{a,\,j\ne0}b_{aj}\big(\hop_{\med_a,gj}-T_{\med_a}P_{gj}/\sqrt2\big),\label{eq:a-ordinary}\\
 &\mathbf h=\tfrac32\widetilde \bfe_0,\qquad b_{\cdot j}=D_{0,g}\,\mathcal F^{(g)}_{0j}\,\widetilde \bfe_1 .\label{eq:a-choose}
\end{align}
Here \(\mathcal F^{(g)}_{0j}\) is the desired real hopping entry of the single-register matrix of \(\mathcal F\), and the sums over \(a\) include row zero.
Use the frame~\eqref{eq:frame}, whose transverse axis \(P\) points towards the \(X\) coordinate.
The couplings are of the form~\eqref{eq:a-V} because the row coefficients are centered.
The terms with a single \(T_{\med_a}\) have zero action in their sum on empty mediators, and the hops \(\hop_{\med_a,gj}\) link two empty rails.
The ordinary part of \(V_1\) therefore annihilates the initial state before any regrouping.

Under an exchange of mediator \(X\) labels the second sum in~\eqref{eq:a-ordinary} is unchanged: its coefficient at \(X_{\med_a}P_{gj}\) is zero, because the \(X\) component of \(P_{\med_a}/2\) equals that of \(T_{\med_a}/\sqrt2\), both \(1/\sqrt6\), and \(Q_{\med_a}\) has no \(X\) component.
The first sum acquires the change
\[
 \sqrt{2/3}\sum_a(\Delta\mathbf h)_aX_{\med_a}P_{g0}=\sum_a\boldsymbol\delta_a\big(P_{\med_a}+T_{\med_a}/\sqrt2\big)P_{g0},\qquad \boldsymbol\delta=\tfrac23\Delta\mathbf h,
\]
where \(\Delta\mathbf h\) is the permuted vector minus the original and \(X=(T+\sqrt2P)/\sqrt3\) was used on the mediator; this is the mechanism of~\eqref{eq:difference} and~\eqref{eq:expand}.
At the prescribed exchange of rows zero and one, \(\boldsymbol\delta=\bfe_1-\bfe_0\).
The extra longitudinal terms still cancel on empty mediators.
Hence, in the notation of Appendix~\ref{app:return},
\[
 v_0=w_0=\boldsymbol\delta,\qquad v_j=b_{\cdot j},\quad w_j=0\qquad(j\ne0),
\]
using \(P\ket0=\ket1\) and \(P\ket1=\ket0\) in the local frames.
Lemma~\ref{lem:a-return} gives a real matrix \(\Ret_g\) with initial hops
\[
 (\Ret_g)_{0j}=\frac{\langle\boldsymbol\delta,b_{\cdot j}\rangle}{D_{0,g}}=\mathcal F^{(g)}_{0j}\,\langle \bfe_1-\bfe_0,\widetilde \bfe_1\rangle=\mathcal F^{(g)}_{0j}
\]
exactly.
The pre-rounded coefficients can be evaluated directly from the program.
The same conclusion holds for the marker registers by Appendix~\ref{app:markerrelay}.
In the next construction \(\Ret\) is computed at this one prescribed exchange; there is a single graph, and its coefficients remain fixed when other packings are tried.

\paragraph{Cancelling the other terms without a classical gain.}
On \(\Hreg\) form \(\mathcal F-\Ret\).
It has no off-diagonal entries between an initial position and another position of the same register.
Realize its remaining single-register hops by \(\hop_{gj,gk}\) with \(j,k\ne0\), and its diagonal part by linear occupation terms and products between registers as in Appendix~\ref{app:frame}.
Call the resulting operator on all data qubits \(\Phi\), extended by the identity on the mediators.
Two modifications are made, both for the sake of the classical score.
\begin{enumerate}
\item In the diagonal part of \(\Phi\) replace the occupation of each initial position by \(k_g\) and every other occupation by zero; call this polynomial \(\Phi_{\rm in}(k)\) and subtract it from \(\Phi\). On \(\Hreg\) the subtracted part is only the scalar \(\Phi_{\rm in}(\mathbf1)\). In the polynomial used for this subtraction the original diagonal is represented with single-register linear terms and products between \emph{different} registers only.
\item For each group \(U\) of sixteen rails of Lemma~\ref{lem:a-register} add a penalty built from the lowering operators. The operator multiplying \(t^2\) is
\begin{equation}\label{eq:a-W}
 W_1=\Phi-\Phi_{\rm in}(k)-\Md\sum_U\sum_{\substack{i<j\\ i,j\in U}}(a_i-a_j)^\dagger(a_i-a_j),
\end{equation}
where \(\Md\) is a positive integer exceeding one plus the absolute coefficient bound of \(\Phi-\Phi_{\rm in}\) in its norm-one local terms. Each squared term expands to \(n_i+n_j-\hop_{ij}\). It kills both the vacuum of its group and the uniform one-excitation vector there, hence every state of the encoded subspace used by the program.
\end{enumerate}
The initial product \(\Omega\), with mediators empty, is an eigenvector of \(W_1\) with eigenvalue zero.
In the effective operator \(\Keff\) of Lemma~\ref{lem:a-second} the return through the mediators restores \(\mathcal F\) on the invariant encoded subspace starting from \(\Omega\), up to the scalar subtraction.
The role of the negative penalty on other product states is proved in Appendix~\ref{app:score}.

\paragraph{Uniform precision.}
Equations~\eqref{eq:a-R}--\eqref{eq:a-choose} can first be used with exact rationals of polynomial bit length.
For integer weights it matters that many distinct denominators need not be cleared by a large product.
Round the real scalar multipliers of the centered ordinary columns, the analogous real marker multipliers of Appendix~\ref{app:markerrelay}, and the entries defining \(\Phi\) to a common dyadic grid, keeping zeros exact, and \emph{then} form \(\Phi_{\rm in}\) and choose \(\Md\).
Do not add a direct initial hop to correct the resulting error.
Keep the centering, the within-column ratios and the paired coefficients of each link exact.
The changes in the linear coefficients and in~\eqref{eq:a-R} are bounded by a polynomial times the mesh size, by~\eqref{eq:a-Delta} and the polynomial coefficient bounds, so both the exact initial annihilation and all exact zero conditions proved below are preserved.
Thus \(\Keff\) on the register subspace differs in norm by \(O(\kappa)\) from
\[
 \mathcal F-\Phi_{\rm in}(\mathbf1)I-\Md\sum_U\sum_{i<j\text{ in }U}(a_i-a_j)^\dagger(a_i-a_j)
\]
with the \emph{new} \(\Md\) and scalar, for a sufficiently large polynomial denominator.
Duhamel's bound against this operator applies even if the rounded evolution leaks from the encoded subspace.

Finally choose \(t\) a positive reciprocal power of two, inverse polynomially small, so that the bound of Lemma~\ref{lem:a-second} is at most \(\kappa\).
The further upper bounds on \(t\) in Appendices~\ref{app:score} and~\ref{app:scarcity} are inverse polynomial as well.
All these choices use sums of the supplied coefficients and lower bounds from the rational grids; no diagonalization of an exponentially large matrix is used.
Writing the error in vector norm and absorbing a scalar phase, we obtain
\begin{equation}\label{eq:a-physical}
 e^{-\ii(\tau/t^2)(\Hun+tV_1+t^2W_1)}\,\Omega=e^{\ii\varphi(\tau)}\Psi_{\rm hist}(\tau)+O(\kappa)\qquad(\abs\tau\le\pi/2),
\end{equation}
where \(\Psi_{\rm hist}\) is~\eqref{eq:a-binom} in the final encoding of Lemma~\ref{lem:a-register}, tensored with the marker paths and empty mediators.
Neither an effective Hamiltonian nor a product formula has replaced the physical evolution in this assertion.

\subsection{Testing the two column coincidences}\label{app:markerrelay}
We give the coefficients of each marker.
Its first role is to test a relative permutation when the original letters are retained; its second is to respond to independent changes of letters even when the mediator partition is arbitrary.

\paragraph{The columns.}
Let \((\iota,\iota_+,\iota_-)\) be the cyclic ordering of the three letters starting at the ignored letter, and index \(\iota_+,\iota_-\) by \(+,-\).
On the marker rails use the transverse directions of~\eqref{eq:frame} in this cyclic coordinate order, \(P=(2\iota-\iota_+-\iota_-)/\sqrt6\) and \(Q=(\iota_+-\iota_-)/\sqrt2\); the cyclic rotation preserves \(T\).
Form raw columns \(\mathsf z'\) vanishing on the ignored mediator column.
For \(\mathsf c=0\) put \((\mathsf r_0,\mathsf r_1)=(0,1)\) and for \(\mathsf c=1/2\) put \((\mathsf r_0,\mathsf r_1)=(1,0)\).
With \(a\) a row index and \((a,\pm)\) the label of row \(a\) in column \(\iota_+\), respectively \(\iota_-\), set
\begin{align}
 \mathsf z'_{(a,\pm),0}&=\sqrt2\,e^{\mp\ii\pi/6}(\bfe_{\mathsf r_0})_a,\notag\\
 \mathsf z'_{(a,\pm),j}&=-\frac{e^{\pm\ii\pi/6}}{\sqrt2}\,u_{aj},\qquad
 u_{\cdot j}=\frac{3D_g\mathcal F^{(g)}_{0j}}4\cdot\frac{\bfe_{\mathsf r_1}+\mathsf c\,\bfe_{\mathsf r_0}}{1-\mathsf c}\qquad(j\ne0).\label{eq:a-markercols}
\end{align}
The real scalar \(3D_g\mathcal F^{(g)}_{0j}/4\) is the quantity to round if needed.
Only the sixteen rails of the first noninitial position have nonzero \(u_{\cdot j}\).
For each column subtract its average over \emph{all} \(3r\) mediator labels to obtain the centered \(\mathsf z\) of~\eqref{eq:a-V}.
This subtraction leaves \(v,w\) unchanged under any grouping, since the three \(r_\alpha\) sum to zero on each site, and it drops out of~\eqref{eq:a-centering}; it matters on the full spin space, where the cancellation on empty mediators must be exact.

These complex coordinates require only rational physical coefficients: after the indicated rounding each real part lies in \(\sqrt{3/2}\,\mathbb Q\) and each imaginary part in \((1/\sqrt2)\mathbb Q\), and multiplication by the components of \(P\) and \(Q\) in~\eqref{eq:a-V} gives rationals.
The denominators beyond powers of two and \(r\) are fixed constants.

At the reference arrangement choose the mediator frame with the same cyclic order, so that \(r_\pm=-1/\sqrt6\pm\ii/\sqrt2\).
Direct substitution gives \(v_0=0\) and \(w_j=0\) for every \(j\ne0\), because
\[
 r_+e^{-\ii\pi/6}+r_-e^{\ii\pi/6}=0 .
\]
Combined with the centering this gives exact annihilation of the initial state.
Using different transverse coordinates for a mediator when checking another register merely changes a phase; its initial pole is the same.

\paragraph{Preserving the letters.}
Let \(\mathsf M_{ab}=1\) if the \(\iota_+\) label of row \(a\) and the \(\iota_-\) label of row \(b\) are put on one site, and \(0\) otherwise; this is a permutation matrix.
Put
\[
 C_*=\mathsf M_{01}+\mathsf M_{10},\qquad I_*=\mathsf M_{\mathsf r_0\mathsf r_0},
\]
the latter a binary indicator.
Equation~\eqref{eq:a-centering} gives
\begin{align}
 \mathsf z_0^\dagger(I-\mathsf E_q)\mathsf z_j
 &=\tfrac13\big(-2\bfe_{\mathsf r_0}^{\top}u_{\cdot j}+\bfe_{\mathsf r_0}^{\top}(\mathsf M+\mathsf M^{\top})u_{\cdot j}\big)\notag\\
 &=\frac{D_g\mathcal F^{(g)}_{0j}}{4(1-\mathsf c)}\big[C_*+2\mathsf c(I_*-1)\big].\label{eq:a-markerid}
\end{align}
Indeed the same-letter products of the two fixed amplitudes in~\eqref{eq:a-markercols}, with the first conjugated, sum to \(-1\), each crossed product is \(-1\), the diagonal of \(I-\mathsf E_q\) is \(2/3\) and its within-triple off-diagonal entries are \(-1/3\); this gives the first line, and multiplying against the two coordinate vectors gives the second.

When \(C_*=2\) the two rows are exchanged in these columns, \(I_*=0\), and \((\Ret_g)_{0j}=\mathcal F^{(g)}_{0j}\) by~\eqref{eq:a-centering}, for either value of \(\mathsf c\).
The block of \(\Ret_g\) with both indices noninitial is real, since all corresponding columns are real multiples of one complex vector, and the diagonal terms of~\eqref{eq:a-R} are real as well.
All entries are rational before and after the specified rounding, by the displayed amplitudes and the fixed-angle products, so the correction of Appendix~\ref{app:relay} is available.
At \(C_*=0\) choose the mandatory marker with \(\mathsf c=0\).
At \(C_*=1\) one necessarily has \(I_*=0\), so choose the marker with \(\mathsf c=1/2\).
In both cases all initial hops vanish exactly, and scaling a column by the rounding rule leaves these zeros unchanged.

\paragraph{Allowing all assignments of letters.}
Define the parity of a data triple as the parity of the permutation of its letters relative to the reference packing.
Choose the phases of the local basis vectors so that in the new frame the transverse \(P\) is unchanged and the transverse \(Q'\) changes sign exactly at odd triples: every orthogonal transformation of the transverse plane is a rotation followed, if its determinant is negative, by the reflection across the \(P\) axis, and the rotation can be absorbed into the local frame about the unchanged longitudinal axis.
Within a register the hop \(\hop_{ij}\) is therefore unchanged between triples of equal parity, while between opposite parities it becomes
\[
 \tfrac12(P_iP_j-Q'_iQ'_j)=a_i^\dagger a_j^\dagger+a_ia_j ,
\]
which has zero projection onto one excitation.

\begin{lemma}[Split groups]\label{lem:a-orient}
Choose the difference penalty \(\Md\) in~\eqref{eq:a-W} sufficiently large, still polynomial in \(L\). For \emph{any} packing, the effective dynamics on \(\Pi\) can be restricted further by the following rule, to vector error \(O(\kappa)\) throughout every word of at most \(n^{b_*}\) layers and total absolute scaled time at most \(\pi/2\):
in each group of sixteen triples of the same parity keep only the uniform one-excitation vector of that position; if both parities occur within the group, omit the position entirely; keep every initial rail; between cost evolutions use the restricted mixer.
In particular a marker whose \emph{first} noninitial position has both parities cannot leave its initial position in this restriction.
\end{lemma}
\begin{proof}
Within the one-excitation coordinates of a group, let \(k_{\rm even}\) of the sixteen triples have even parity.
By the preceding calculation the matrix of the positive difference sum there is, after ordering by parity,
\[
 16I-\big(\mathbf1_{k_{\rm even}}\mathbf1_{k_{\rm even}}^{\top}\oplus\mathbf1_{16-k_{\rm even}}\mathbf1_{16-k_{\rm even}}^{\top}\big).
\]
It vanishes on positions outside the group, its kernel within the group is exactly as stated (the uniform vector if \(k_{\rm even}\in\{0,16\}\), nothing otherwise), and every nonzero eigenvalue is at least one.
The matrices of different groups act on disjoint sets of positions and commute.
Let \(\mathcal D\) be their sum compressed to \(\Pi\): it is positive semidefinite, its kernel is the common kernel of the group matrices, and every nonzero eigenvalue of \(\mathcal D\) is at least one.
Let \(\Pi_*\) project onto this kernel within \(\Pi\) and put \(\Pi_*^\perp=\Pi-\Pi_*\).
The range of \(\Pi_*\) contains the initial vector, and the mixer preserves it, being diagonal in the positions with a common phase on all noninitial positions of a register.

Write the effective generator of Lemma~\ref{lem:a-second} as
\[
 \Keff=\Keff_+-\Md\,\mathcal D,\qquad \Keff_+=\Pi\big(\Phi-\Phi_{\rm in}(k)\big)\Pi+\Pi V_1\Rres{}V_1\Pi ,
\]
where \(\Keff_+\) does not involve \(\Md\).
By the absolute coefficient sums and \(\Delta_0^{-1}\), \(\norm{\Keff_+}\le B_{\mathcal K}\) for a polynomial \(B_{\mathcal K}\) independent of \(\Md\) and uniform over packings.
Put \(\Keff_*=\Pi_*\Keff\Pi_*=\Pi_*\Keff_+\Pi_*\), the generator of the restricted rule.
Since \(\mathcal D\) commutes with \(\Pi_*\), the coupling between the range of \(\Pi_*\) and its complement within \(\Pi\) is \(\Pi_*^\perp\Keff_+\Pi_*\) together with its adjoint, and on the range of \(\Pi_*^\perp\),
\[
 -\Pi_*^\perp\Keff\Pi_*^\perp=\Md\,\Pi_*^\perp\mathcal D\Pi_*^\perp-\Pi_*^\perp\Keff_+\Pi_*^\perp\ \ge\ \Md-B_{\mathcal K} .
\]
Take \(\Md>B_{\mathcal K}\), let \(\mathcal G_\perp\) be the inverse of \(\Pi_*^\perp\Keff\Pi_*^\perp\) on the range of \(\Pi_*^\perp\), so that \(\norm{\mathcal G_\perp}\le(\Md-B_{\mathcal K})^{-1}\), and define
\[
 \Upsilon_*=\Pi_*-\mathcal G_\perp\Pi_*^\perp\Keff_+\Pi_* ,\qquad \norm{\Upsilon_*-\Pi_*}\le\frac{B_{\mathcal K}}{\Md-B_{\mathcal K}} .
\]
Using \(\Keff\Pi_*=\Keff_*+\Pi_*^\perp\Keff_+\Pi_*\) and \(\Pi_*\Keff\Pi_*^\perp=\Pi_*\Keff_+\Pi_*^\perp\), a direct computation gives
\[
 \Keff\Upsilon_*-\Upsilon_*\Keff_*=-\Pi_*\Keff_+\mathcal G_\perp\Pi_*^\perp\Keff_+\Pi_*+\mathcal G_\perp\Pi_*^\perp\Keff_+\Keff_* ,
\]
whose norm is at most \(2B_{\mathcal K}^2/(\Md-B_{\mathcal K})\).
Duhamel's formula
\[
 e^{-\ii\tau\Keff}\Upsilon_*-\Upsilon_*e^{-\ii\tau\Keff_*}=-\ii\int_0^\tau e^{-\ii(\tau-s)\Keff}\big(\Keff\Upsilon_*-\Upsilon_*\Keff_*\big)e^{-\ii s\Keff_*}\,ds
\]
and the replacement of \(\Upsilon_*\) by \(\Pi_*\) at both ends give, for every \(\abs\tau\le\pi/2\),
\begin{equation}\label{eq:a-orientstep}
 \norm{\big(e^{-\ii\tau\Keff}-e^{-\ii\tau\Keff_*}\big)\Pi_*}\le\frac{2B_{\mathcal K}+2\abs\tau B_{\mathcal K}^2}{\Md-B_{\mathcal K}}\le\frac{2B_{\mathcal K}+\pi B_{\mathcal K}^2}{\Md-B_{\mathcal K}} .
\end{equation}
This is the restriction argument of Lemma~\ref{lem:a-register} with the inclusion of the range of \(\Pi_*\) in place of the isometry.

Consider a word of \(p\le n^{b_*}\) layers with scaled cost times \(\tau_1,\dots,\tau_p\), \(\sum_\ell\abs{\tau_\ell}\le\pi/2\), starting from a vector in the range of \(\Pi_*\).
Let \(\Psi^{\rm eff}_\ell\) be the state after \(\ell\) layers of the effective evolution on \(\Pi\), with cost factors \(U_\ell=e^{-\ii\tau_\ell\Keff}\), and \(\Psi^{\rm res}_\ell\) the state computed with \(U^*_\ell=e^{-\ii\tau_\ell\Keff_*}\) in place of \(U_\ell\) and the same mixer rotations \(\mathsf B_\ell\).
Every \(\Psi^{\rm res}_\ell\) lies in the range of \(\Pi_*\), because \(\Keff_*\) and the mixer preserve it.
All factors are unitary, so
\[
 \Psi^{\rm eff}_p-\Psi^{\rm res}_p=\sum_{\ell=1}^p\Big(\prod_{\ell'=\ell+1}^{p}\mathsf B_{\ell'}U_{\ell'}\Big)\mathsf B_\ell\big(U_\ell-U^*_\ell\big)\Psi^{\rm res}_{\ell-1},
\]
and therefore, by~\eqref{eq:a-orientstep},
\[
 \norm{\Psi^{\rm eff}_p-\Psi^{\rm res}_p}\le\sum_{\ell=1}^p\norm{\big(U_\ell-U^*_\ell\big)\Pi_*}\le\frac{2B_{\mathcal K}p+\pi B_{\mathcal K}^2}{\Md-B_{\mathcal K}} .
\]
Choose \(\Md\), a polynomial in \(L\), so that the right-hand side is at most \(\kappa\) for \(p=n^{b_*}\), in addition to the earlier requirements, and choose \(t\) after this increase of \(\Md\), since the bound of Lemma~\ref{lem:a-second} involves \(\norm{W_1}\).
The only terms moving a marker from its initial position are the hops~\eqref{eq:a-centering} to its first group of sixteen, so omitting that position blocks the marker.
\end{proof}

For every packing the marker systems are independent in the effective evolution: \(\Ret\) is a sum of single-register terms, no diagonal pair term of the program involves a marker, the subtraction \(\Phi_{\rm in}\) is scalar on \(\Pi\), all other terms involving a marker are internal to its register, and the projection of the lemma is a product over registers.

\subsection{The original graph and every classical cut}\label{app:score}
\paragraph{Writing the spin coefficients as nonnegative edges.}
Call the three labels of each data rail and of each mediator the core; their number is \(m=3(\rails+r)\).
The intended core signs are those of \(\Omega\), constant within each triple, and we write \(\xi_v\) for them.
The opposite choice of all signs is treated in Appendix~\ref{app:order}.

Put \(H_{\rm a}=\Hun+tV_1+t^2W_1\).
Its nonscalar part consists of fields \(f_iT_i\) and of products of Pauli matrices on distinct sites.
The products in~\eqref{eq:a-ordinary} involve \(P_iP_j\), \(Q'_iQ'_j\) and \(T_iP_j/\sqrt2\) up to rational factors; these, the marker links and the within-register hops have rational coefficients in the original Pauli coordinates.
Choose \(t\) so small that the sum of the absolute physical two-site coefficients introduced by \(tV_1+t^2W_1\) is smaller than
\[
 \tfrac12\min\{1/(192r\rails),\,1/(6\rails^2)\},
\]
the smallest magnitude of a product coefficient of \(\Hun\) between a mediator and a data rail, respectively between two data rails, by Appendix~\ref{app:frame}.
Require also \(\norm{tV_1+t^2W_1}\le1/r\), by the same type of coefficient bound.
The total absolute longitudinal field coefficient stays bounded by a constant, since the list added before multiplying by powers of \(t\) has polynomial size and magnitude.
These demands involve neither the quantum state nor any unknown sign.

Every pair of core triples now has all nine coefficients negative, except for pairs of mediators, which have no interaction.
Write each coefficient \(-\mathsf w\), \(\mathsf w>0\), of a product of two Paulis as an edge of weight \(2\mathsf w/3\); by~\eqref{eq:cost} this changes the graph Hamiltonian only by a scalar.
For a field use two extra full triples, the anchors \(A_\pm\), whose intended poles are \(T_{A_\pm}=\pm1\).
For a term \(f_iT_i\) use
\[
 -\max(0,-f_i)\,T_{A_+}T_i-\max(0,f_i)\,T_{A_-}T_i ,
\]
and add \(-m^{-1}(T_{A_+}+T_{A_-})T_i\) at every core qubit.
On the intended anchors the desired field is exact and the padding vanishes.
The positive padding ensures a simple coloring rule (Appendix~\ref{app:order}); it has bounded total weight.
There is no coupling within any triple.

The core and field edges have bounded total weight, independent of \(u\): a term \(-\mathsf w\,T_jT_{j'}\) with \(\mathsf w>0\) uses nine edges of weight \(2\mathsf w/9\), of total weight \(2\mathsf w\).
The anchors are fixed for now; Appendix~\ref{app:gw} forces them to be opposite in every improving cut and proves the required relaxation properties.

\paragraph{A product-state test of arbitrary label changes.}
For any assignment of signs \(z\) to the labels, take its product \(\psi_z\) of signed cube poles in the reference packing, in which the edge coefficients have just been specified.
Then \(\Cut(z)=\avg{H_{\lambda_0}}_{\psi_z}\), with no alignment condition within triples: each Pauli mean is the corresponding sign divided by \(\sqrt3\), and the two endpoints of an edge are on different qubits.
Consequently, with the anchors at their intended signs, the gain from these edges over the planted cut is exactly \(\avg{H_{\rm a}}_{\psi_z}\), because the reference value \(\avg{H_{\rm a}}_\Omega\) is zero by~\eqref{eq:a-h0}, \eqref{eq:a-V} and~\eqref{eq:a-W}, and the scalar shift cancels in the difference.

In a cube product all diagonal polynomials in the \(n_i\) have expectations given by independent occupations of the rails with probabilities
\begin{equation}\label{eq:a-pi}
 \pi_i=\frac12\Big(1-\frac{e_g}3\sum_{v\in i}z_v\Big)\in\{0,\tfrac13,\tfrac23,1\},
\end{equation}
with polarity \(+1\) at a mediator.
An initially empty rail with any changed label has \(\pi_i\ge1/3\); an initially occupied rail with no change has \(\pi_i=1\).

\begin{lemma}[No unverified improvement]\label{lem:a-noleak}
With opposite anchors in the stated order the core gain is at most \(\rho\).
If it is positive, there is an efficient deterministic extraction of the witness, and the cut changes more than \((1-\rho)N_{\rm c}\) original labels, including at least one label of the initially occupied rail of the main \(b\) register; moreover all mandatory markers and all but a fraction \(2\rho\) of the repeated pairs admit zero counts on their required rails.
Every nonempty change of at most \(\lfloor(1-\rho)N_{\rm c}\rfloor\) labels gives strictly negative gain.
The fully consistent score \(\rho\) is attained by reversing all labels of the initial triple of a register precisely for logical value one, with all other core signs unchanged.
\end{lemma}
\begin{proof}
If any mediator label changes, equation~\eqref{eq:a-h0} gives expectation at most \(\EE D_0-(10-1/16)/(3r)\) before the perturbation, since the changed mediator has \(\pi\ge1/3\).
The perturbation costs at most \(1/r\), leaving a strict loss relative to \(\EE D_0\).
Otherwise \(V_1\) has zero expectation, by the centering of every column against the equal mediator means.

If all noninitial data rails are also unchanged, the diagonal expectation of \(\Phi\) equals that of \(\Phi_{\rm in}(k)\), every hop of \(\Phi\) has both ends on noninitial rails, and the sixteen-rail penalties vanish; thus \(W_1\) contributes zero, even with a split triple at an initial position.

If some noninitial rail \(i\) changes, then in its group \(U\)
\[
 \avg{(a_i-a_j)^\dagger(a_i-a_j)}=\abs{\avg{a_i}-\avg{a_j}}^2+\pi_i^2+\pi_j^2 ,
\]
because the product structure gives the mixed terms and a pure single-qubit state has \(\abs{\avg{a_i}}^2=\pi_i(1-\pi_i)\).
The fifteen pairs containing \(i\) cost at least \(15/9\) in total before multiplying by \(\Md\), which by the choice of \(\Md\) dominates the absolute expectation of \(\Phi-\Phi_{\rm in}\).
Thus \(W_1\) contributes strictly negatively.
No estimate involving \(\Md\) is needed on the intended quantum subspace, where the penalty is zero.

In all cases the core gain is at most \(\EE D_0(k)\).
If this is positive, fix the Bernoulli occupations one at a time, always choosing a value in the support that does not decrease the conditional mean of the quadratic; independence and rational coefficients make this a polynomial-time computation.
By~\eqref{eq:a-repair} the resulting positive value gives the witness, and at least the stated number of main copy registers must have zero count; each such register needs a change at its initial rail, as does the main \(b\) register.
This proves extraction and the displacement requirement.

For a nonempty smaller change there is no positive count score anywhere in the support, and zero is possible only when every count is one.
If a mediator changed, the strict loss above applies.
If a noninitial rail changed and no mediator did, the strict loss from \(W_1\) applies.
Otherwise a changed initial rail has positive probability of count zero, giving strictly negative expected score.
Finally the proposed maximizing signs produce the exact counts of a full-score assignment in Lemma~\ref{lem:a-diagonal}, at no cost in \(V_1\) and \(W_1\).
\end{proof}

The construction uses two separate cancellations.
In the quantum evolution a coherent superposition is annihilated by the differences of the lowering operators, whereas in a product of signs a noninitial occupation cannot realize that cancellation.
Meanwhile the score \(D_0\) observes a change in the decoded count that never occurred in the ideal register subspace.
Together with the anchor analysis of Appendix~\ref{app:gw}, Lemma~\ref{lem:a-noleak} is part (iv) of Theorem~\ref{th:adv}: an arbitrary cut above \(C_0\), after the complement if needed, has a positive core gain, and the extraction is deterministic polynomial time.

\subsection{Forcing the Goemans--Williamson start}\label{app:gw}
We control the relaxation of~\cite{gw} in the presence of a complicated core by interactions that sum to zero on every computing spin once the auxiliary signs are set.

\paragraph{The extra edges.}
Use the objective without its additive constant, so that a term \(-a\,v_iv_j\) on signs is an edge of weight \(2a\); the same expression on unit vectors uses the dot product.
A product of averages over disjoint groups denotes the complete bipartite interaction divided by the two group sizes.
Write \(F_{\rm core}\) for all edges specified in Appendix~\ref{app:score}, fields included, and \(\mathsf a_{ij}\) for their half weights.
Choose a positive integer \(B_0\ge1\) bounding \(\sum \mathsf a_{ij}\), independent of \(u\).
For a core label \(i\) put
\[
 d_i=\sum_j\mathsf \mathsf a_{ij},\qquad w_i=\frac{d_i+B_0/m}{4B_0};
\]
these positive numbers sum to at most \(3/4\) over the core.
In this part \(s\in\{+,-\}\) is a sign index.
Let \(A_s\) be the mean of the three labels of anchor \(s\), and put
\[
 \mu_s=2-\sum_{\xi_i=s}w_i,\qquad G_s=\mu_sA_s+\sum_{\xi_i=s}w_iv_i,\qquad \Ghat_s=G_s+\varsigma\,G_{-s},\qquad \varsigma=\tfrac1{64},
\]
where the sums run over the core labels of seed sign \(s\) and \(v_i\) is a sign or a unit vector.
Every field \(\Ghat_s\) has positive coefficients on all core and anchor labels.

Introduce four disjoint groups of \(m\) additional labels each, with means \(c_+,d_+,c_-,d_-\) (the symbols \(d_\pm\) are unrelated to the incident sums \(d_i\)), without internal edges, and add
\begin{align}
 F_{\rm add}&=-K_AA_+A_--K_\times(c_+c_-+d_+d_-)-\sum_{s=\pm}\big[J_0c_sd_s+h_0\Ghat_s(c_s+d_s)\big],\label{eq:a-gadget}\\
 (K_A,K_\times,J_0,h_0)&=(128,\,1,\,32768,\,1024)\,B_0 .\notag
\end{align}
With \(\mathsf g_1,\dots,\mathsf g_4=c_+,d_+,c_-,d_-\) add also
\begin{equation}\label{eq:a-clique}
 F_{\rm four}=-B_0\sum_{i<j}\mathsf g_i\mathsf g_j ,
\end{equation}
which is at most \(2B_0\) on signs or unit vectors, since the sum of the pairwise products is half the squared norm of the sum minus half the sum of the squared norms; both equality constructions below have unit means summing to zero, so this bound is tight.
It makes the four groups four distinct independent parts, each of true copies with identical external weights.
Together \(F_{\rm add}+F_{\rm four}\) is the expression~\eqref{eq:gadget}.
All indicated edges have positive weight; repeated contributions on one edge are merged by addition.
The full graph has \(n=5m+6\) labels, its total weight is bounded by a constant before clearing denominators, and every added group has size divisible by three.

\paragraph{Classical cuts, before solving the relaxation.}
For signs, group means lie in \([-1,1]\).
Since \(\abs{c+d}\le1+cd\) on this square and \(\abs{\Ghat_s}\le2(1+\varsigma)\), each bracket in~\eqref{eq:a-gadget} contributes at most
\[
 J_0-\big(J_0-2(1+\varsigma)h_0\big)(1+c_sd_s)\le J_0 .
\]
The maximum of all added terms is attained exactly when the anchors are pure and opposite and
\begin{equation}\label{eq:a-aux}
 c_s=-d_s\in\{-1,1\},\qquad c_-=-c_+ ,
\end{equation}
and the maximal contribution is independent of the core signs.
If the anchors fail the requirement their product is at least \(-1/3\), so the loss in their edge alone, at least \(\tfrac23K_A\), exceeds the whole possible gain \(2B_0\) in \(F_{\rm core}\).

Call a cut planted if the anchors have the indicated signs, the core has its seed signs and~\eqref{eq:a-aux} holds; include the global complements.
Let \(C_0\) be their common value.
By Lemma~\ref{lem:a-noleak}, every improving cut, after complementing if needed, gives the witness in polynomial time, and the optimal gain is exactly \(\rho\): the auxiliary value cannot exceed its planted value, and all its equality conditions coexist with the maximizing core.
Since \(\rho>\rho_-\) and \(W\) is bounded, the relative gap \(c'\) of Theorem~\ref{th:adv}(i) is bounded below by a positive constant; clearing denominators multiplies gain and total weight by the same number.

For stability one must also account for a simultaneous reversal of the anchors, which only six labels would accomplish; the many required copies of the activation bit rule out this escape.

\begin{lemma}[Stability in both orientations]\label{lem:a-stability}
Each planted cut is strictly \(\lfloor cn\rfloor\)-stable for a constant \(c>0\).
\end{lemma}
\begin{proof}
If the new anchors are not pure and opposite, the strict loss has just been proved.
If they are unchanged, any nonempty small change on the core loses by Lemma~\ref{lem:a-noleak}, and the only way to change just the additional groups without losing is to change all four groups in~\eqref{eq:a-aux}, which requires \(4m\) flips.

Suppose the anchors reverse, and complement the resulting cut for comparison with the original core reference.
Every noninitial rail untouched by the original flips now has occupation one with certainty, and each data register has at least sixteen such rails.
If \(o(n)\) labels have changed, the great majority of main copy registers therefore have count at least two.
Quantitatively, to make even one such register have zero count in the support requires at least one original change there; a positive count score would require this in more than \((1-\rho)N_{\rm c}\) main copy registers, which is impossible at fewer than \((1-\rho)N_{\rm c}\) flips.
If fewer than \(N_{\rm c}\) labels have changed, at least one of these registers is completely untouched, so the count vector \(\mathbf1\) is impossible as well.
Lemma~\ref{lem:a-diagonal} therefore gives strict negativity throughout the support.
With any changed mediator the strict loss of Lemma~\ref{lem:a-noleak} against the expected count score applies, and otherwise \(W_1\) cannot increase this expectation.
Since \(n=\Theta(N_{\rm c})\), the claims hold with a single positive \(c\).
\end{proof}

\paragraph{The unique optimum of the relaxation.}
For unit-vector assignments write
\[
 \ell_s=1-\norm{A_s}^2,\qquad \ell=\ell_++\ell_-,\qquad
 \zeta=\norm{A_++A_-}^2,\qquad
 \varpi=\sum_iw_i\norm{v_i-A_{\xi_i}}^2 ,
\]
the last sum over the core: \(\varpi\) is the weighted core deviation from the anchors, \(\ell\) the anchors' length deficit and \(\zeta\) their failure to be antipodal.
Denote the collinear planted core and anchors by \(v^*\).
The gain in their objective obeys
\begin{equation}\label{eq:a-coredef}
 F_{\rm core}(v)-F_{\rm core}(v^*)\le4B_0\varpi+3B_0\ell .
\end{equation}
Indeed an edge with opposite planted signs cannot improve, and for equal signs the gain in units of \(\mathsf a_{ij}\) is \(\norm{v_i-v_j}^2/2\le\norm{v_i-A_s}^2+\norm{v_j-A_s}^2\); charge each deviation at its incident sum, at most \(4B_0w_i\) on the core and at most \(B_0\) per anchor label, and note that the three squared deviations from an anchor mean sum to \(3\ell_s\).

For each \(G_s\) a weighted variance expansion, with total weight \(\mu_s+\sum_{\xi_i=s}w_i=2\), gives
\[
 4-\norm{G_s}^2=2\mu_s\ell_s+\mu_s\sum_{\xi_i=s}w_i\norm{v_i-A_s}^2+\tfrac12\sum_{\xi_i=\xi_j=s}w_iw_j\norm{v_i-v_j}^2 ,
\]
so the two deficits sum to at least \(2\ell+\varpi\), as \(\mu_s\ge5/4\).
Also \(G_++G_-=2(A_++A_-)+\sum_iw_i(v_i-A_{\xi_i})\), whence \(\norm{G_++G_-}^2\le8\zeta+2\varpi\).
It follows that
\begin{align*}
 \sum_s\norm{\Ghat_s}^2&=(1-\varsigma)^2\sum_s\norm{G_s}^2+2\varsigma\norm{G_++G_-}^2
 \le8(1-\varsigma)^2-\tfrac34(2\ell+\varpi)+\tfrac14\zeta .
\end{align*}
This calculation tolerates positive padding towards the opposite sign class without changing the optimum.

Completing the square in \(c_s+d_s\) bounds the corresponding terms of~\eqref{eq:a-gadget} by
\[
 \frac{J_0}2\big(\norm{c_s}^2+\norm{d_s}^2\big)+\frac{h_0^2}{2J_0}\norm{\Ghat_s}^2-\frac{J_0}2\Big\lVert c_s+d_s+\frac{h_0}{J_0}\Ghat_s\Big\rVert^2\ \le\ J_0+16B_0\norm{\Ghat_s}^2 ,
\]
the expression before the inequality being an identity.
The anchor term loses \(K_A(\ell+\zeta)/2\) against its maximum, and the two cross-group terms together are at most \(2K_\times\).
Combining with~\eqref{eq:a-coredef}, the upper bound relative to its value at \(\ell=\zeta=\varpi=0\) loses at least
\[
 B_0\big(8\varpi+85\ell+60\zeta\big).
\]
The upper bound is attained: take a unit vector \(a\), \(A_+=a\), \(A_-=-a\), all core vectors \(v_i=\xi_ia\), a perpendicular unit vector \(b\), and
\[
 r_0=\frac{h_0}{J_0}(1-\varsigma),\qquad
 c_+=-r_0a+\sqrt{1-r_0^2}\,b,\qquad d_+=-r_0a-\sqrt{1-r_0^2}\,b,\qquad c_-=-c_+,\quad d_-=-d_+ ,
\]
every member of a group receiving the group's vector.
Conversely, equality forces \(\ell=\zeta=\varpi=0\), all four means to be unit vectors, the cross-group antipodes and the prescribed sums of each two vectors.
A unit mean of unit vectors makes every member identical, so the displayed construction is forced up to the choice of orthonormal frame.
Thus the optimal Gram matrix is unique and has rank exactly two.

\paragraph{Rounding and the charged polish.}
Every nondegenerate hyperplane gives the planted core and anchors up to complement, and opposite signs at the two \(c\) groups and at the two \(d\) groups.
If \(c_+\) and \(d_+\) receive different signs the result is already planted; for a uniformly random hyperplane this has probability \(\arccos(2r_0^2-1)/\pi\).
Otherwise both same-index pairs need correction.
Scan all labels of the \(c\) groups first: each label strictly prefers to oppose its fixed \(d\) group, since \(J_0>2(1+\varsigma)h_0+K_\times+3B_0\) and there are no within-group edges, so all necessary flips are made in one pass.
The result is planted, and no further single flip improves it.
The procedure pays for all its flips and applies to every nondegenerate round; in particular the raw round never exceeds \(C_0\).
With Lemma~\ref{lem:a-stability} and the uniqueness above this is part (i) of Theorem~\ref{th:adv}.

\subsection{The packing rule and exact freezing}\label{app:order}
\paragraph{Two integers identify the change.}
Number the labels from zero.
The independent parts of the underlying complete multipartite graph are
\[
 \begin{array}{ll}
 \text{first part}&\text{all \(3r\) mediator labels},\\
 \text{one part per data rail}&\text{its three labels},\\
 \text{two anchor parts}&\text{the three labels of each anchor},\\
 \text{four final parts}&c_+,\ d_+,\ c_-,\ d_- ,
 \end{array}
\]
where in the last line the letters stand for their full groups.
Equation~\eqref{eq:a-clique} includes all six connections between different groups without any internal link, each group sees every core and anchor label through~\eqref{eq:a-gadget}, the strict floors and the field padding of Appendix~\ref{app:score} give all remaining cross edges, and the mediators have no mutual edge.
In particular the graph is connected.

The coloring rule of Theorem~\ref{th:adv}(ii) tries increasing numbers of colors, labels in ascending order and candidate colors in ascending order, takes the first proper minimum coloring, processes the colors in order and splits each ascending list into triples; at zero-based position \(j\) of zero-based triple \(q\) the letter is \((X,Y,Z)_{(j+q)\bmod3}\).
It is a coloring compiler in the sense of Hadfield~\cite{hadfield}.
On these graphs its output has a direct polynomial algorithm: the minimum coloring of a complete multipartite graph is unique up to renaming, since a clique can take one label from every part, and the first valid naming assigns colors according to the first label of each part.
There is no need to execute the backtracking through impossible numbers of colors.

Put all \(3r\) mediator labels first in ascending row order, then the whole data triples in register order, then the anchors, and reserve the tail for the last four parts, keeping each consecutive block of three within a single group.
Sorting within any part thus still makes full triples with the same group sign.
Give each data triple the roles \(X,Y,Z\) in the cyclic positions above when writing the edges, and use the same convention for the mediator triples in~\eqref{eq:a-ordinary} and~\eqref{eq:a-markercols}.
The first two rows of the mediator assignment change as follows.
\begin{center}
\begin{tabular}{@{}lccc@{}}
\toprule
Packing and qubit & \(X\) label & \(Y\) label & \(Z\) label\\
\midrule
Color chunks, first mediator & 0&1&2\\
Color chunks, second mediator & 5&3&4\\
\midrule
After the exchange, first mediator & 5&1&2\\
After the exchange, second mediator & 0&3&4\\
\bottomrule
\end{tabular}
\end{center}
The terms of \(H_{\rm a}\) are written on labels using the \emph{first} two rows, the reference assignment returned by the coloring; the last two rows implement the intended change.
The entire active policy for the grouping is the exchange of labels \(0\) and \(5\).
Both triples remain independent.
Each of these six signs is initially positive, or all six are negative for the complemented plant, so the local poles, mixer, axes, sites, action domain and starting cut are held fixed.
The sets of labels on the two sites really change: a site permutation or a proper rotation within a site preserves the partition and cannot account for it.

\paragraph{Recognition.}
One may label the graph by the public input and the slot numbers directly.
For a convention using only consecutive integers, encode the public input in the ordering of the auxiliary triples: take a self-delimiting string consisting of the length in unary, a separator and the input, and for each bit list a full \(c_+\) triple and a full \(c_-\) triple in one of the two orders, then the remaining auxiliary triples in a fixed order.
There is enough space after increasing the initial choice of \(N_{\rm c}\) by a constant factor.
The tail start and the anchor positions follow from \(n=5m+6\). The two groups are told apart by carrying both assignments of \((c_+,c_-)\) through the regeneration step below and accepting an assignment only if its regenerated graph is the given one; this at most doubles the work, and if both assignments pass, the graph is invariant under exchanging them and either packing rule may be used.
On data of the specified form, recover the input and regenerate the entire graph to check membership; on arbitrary data reject malformed lengths or unequal regenerated instances.
All enumerations, time bounds, rational precisions and common scalings follow fixed deterministic rules.
The encoded string is only the public input, which may also be given to any comparison algorithm; the packing rule itself need not decode it.

\paragraph{What the inactive groups remove.}
All fields and links involving an anchor act through its longitudinal operator \(T\).
In the four extra groups all couplings to any external label are uniform within each triple, so again only \(T\) acts on that triple.
These auxiliary qubits therefore remain at their initial poles exactly under the full dynamics, mixer included.
In~\eqref{eq:a-gadget} the opposite means \(c_s=-d_s\) make every added field on the core cancel, term by term on the core labels, and this survives either grouping.
The anchor realization of the remaining fields also survives the exchange.
With the positive anchor orientation the evolution on this invariant subspace is generated, up to a scalar, by \(H_{\rm a}\) with the chosen assignment of its labels.

In the color chunks \(\Hun\) and \(W_1\) kill the initial vector \(\Omega\) exactly, the ordinary part of \(V_1\) does by~\eqref{eq:a-ordinary}, and the marker part does by the calculation following~\eqref{eq:a-markercols}.
Thus \(\Omega\) is an eigenvector of \(H_{\lambda_0}\), and it is an eigenvector of \(B\) by~\eqref{eq:input}.
By Lemma~\ref{lem:frozen} every finite word fixes the ray of \(\Omega\), including words with negative angles and arbitrarily large action, and every word decodes to the seed with margin \(1/\sqrt3\).
This is part (ii) of Theorem~\ref{th:adv}.
The prescribed exchange instead realizes the computation~\eqref{eq:a-physical}.

The incident strength \(J_\lambda\) is unchanged by the exchange.
More generally the anchor triples determine \(J_\lambda\) for every full packing once \(L\) is large: in units of half edge weights an anchor triple has incident sum at least \(2h_0(1+\varsigma)\min_s\mu_s\), while a triple of core labels has incident sum at most \(B_0+2h_0(1+\varsigma)\sum_iw_i\), which is strictly smaller since \(\mu_s\ge5/4\) and \(\sum_iw_i\le3/4\), and each triple inside one of the last four parts has incident weight \(O(B_0/m)\) by the averaging.
No full packing can combine labels of different parts.
Both the energy normalization and the action budget can therefore be held fixed, also for the counting comparison of Appendix~\ref{app:scarcity}.

\paragraph{The other orientation.}
The antiunitary spin reversal on every site, one global complex conjugation followed by the tensor product of \(\ii Y\), negates every physical Pauli.
It preserves all two-site products, interchanges the two signed inputs, conjugates the mixer to the complement's mixer and reverses both angles.
The allowed cost interval is symmetric and the mixer angle is unrestricted, so all strict sign conclusions transfer by complement, as does the eigenvector property.
At ties one must use the stated sign rule rather than simply complement a decoded label; the conclusions below use only labels kept strictly on their planted side.
The alternative simultaneous choice of the two orders in~\eqref{eq:a-aux} leaves the core dynamics identical.

\subsection{The threshold at one layer}\label{app:threshold}
Use the active packing \(\lambda_1\).
Until the final graph is rescaled in Appendix~\ref{app:cost}, set \(\gamma_*=\pi/(2t^2)\) and \(\tau=t^2\gamma\), with \(\tau\) of either sign and \(\abs\tau\le\pi/2\).
Neither this domain nor any argument below assumes a period of the full cost.

In the ideal register state a single rail has a diagonal reduced density matrix in its local frame, since changing one bit would change a conserved register count.
The three physical Pauli means of a rail are therefore all equal to
\[
 \frac{e_g}{\sqrt3}\,(1-2\pi_i),\qquad \pi_i=\Pr(\text{rail }i\text{ occupied in the ideal state}),
\]
and a mixer rotation about the local pole leaves this vector unchanged; the same holds for the ideal mediators.
Equation~\eqref{eq:a-physical} gives an additive error \(O(\kappa)\) for every mean, uniformly even after an arbitrary last mixer, because the product mixer is unitary.
Every noninitial rail has \(\pi_i\le1/16\).
For the initial rail of the main \(b\) register the occupation is exactly \(1-p_h(\tau)\), so in the orientation with \(A_+=+1\) each of its three means is
\begin{equation}\label{eq:a-bitsign}
 \frac{2p_h(\tau)-1}{\sqrt3}+O(\kappa).
\end{equation}

\begin{lemma}[Uniform onset of all profitable signs]\label{lem:a-switch}
For each prescribed constant \(B_*>0\) the construction can be made with \(\kappa=L^{-B_*}\) so that, for an absolute constant \(C\) fixed by the error choices, at every cost angle with \(\abs\gamma\le\gamma_*\), that is, at every scaled time \(\abs\tau\le\pi/2\), and for every final mixer angle the decoded signs \(z\) satisfy
\[
 p_h(\tau)<\tfrac12-C\kappa\ \Longrightarrow\ \Cut(z)\le C_0,\qquad
 p_h(\tau)>\tfrac12+C\kappa\ \Longrightarrow\ \Cut(z)=\opt(G_u).
\]
In the second case the minimum absolute margin is at least \(\min\{(2p_h(\tau)-1)/\sqrt3,\,7/(8\sqrt3)\}-O(\kappa)\).
In a fixed neighborhood of \(\sin^2\tau=\theta\) the three labels in~\eqref{eq:a-bitsign} are the only ones that can have small margins.
The exact threshold within the error band is not asserted.
\end{lemma}
\begin{proof}
In the first case all three labels of the initial \(b\) rail stay strictly at their seed values, and the anchor signs are fixed.
Lemma~\ref{lem:a-noleak} forbids any improvement, including one obtained through a tie elsewhere.

For the second case recall that \(L=\Theta(N_{\rm c})\), \(h/L=\theta\), and that the main \(b\) is the only bit still to be set within the last \(N_{\rm c}\) positions before \(h\).
Whenever \(\sin^2\tau\ge\theta-N_{\rm c}/(3L)\) the total probability of clock positions before \(h-N_{\rm c}\) is at most \(e^{-\Omega(L)}\); at smaller \(\sin^2\tau\) even the probability of reaching \(h\) is at most \(e^{-\Omega(L)}\), so the second case cannot occur there.
Every satellite of the history computation except the main \(b\) holds its desired bit with error probability \(O(\kappa)\) in this late region, and a nonzero clock position vacates the central initial rail, as required for \(b_{\rm c}=1\).
Hence all initial rails of the computation other than the main \(b\) rail have the desired decoding with absolute margin \(1/\sqrt3-O(\kappa)\).
Since \(h\ge N_{\rm c}\), the late region has \(\sin^2\tau\ge\theta/2\), so every marker initial rail has the desired decoding with margin at least \(0.98/\sqrt3-O(\kappa)\) by the choice of \(s_*\); this holds also in the indicated neighborhood.
The remaining rails, including those in groups of sixteen, have the stated bound or better.
Equation~\eqref{eq:a-bitsign} determines the last three signs in the second case, and the result is exactly the full-score assignment of Lemma~\ref{lem:a-noleak}.
The spin reversal of Appendix~\ref{app:order} transfers the claims to the other orientation.
\end{proof}

In particular the whole band \(\varepsilon\gamma_*\le\abs\gamma\le\gamma_*\) succeeds, since there \(p_h=1-e^{-\Omega(L)}\) by~\eqref{eq:a-ph} and~\eqref{eq:window}.
The factor \(7/(8\sqrt3)>0.50\) leaves room for the margin \(0.48\) of Theorem~\ref{th:adv}(iii) after the simulation error of Appendix~\ref{app:cost}.
This is a bound on an entire interval: a single cost angle drawn uniformly from \([-\gamma_*,\gamma_*]\) succeeds with probability at least \(1-\varepsilon\), with no search or training, and at the deterministic endpoint the guarantee holds with probability one for exact means.
The inactive packing never succeeds at any time, by part (ii).

\subsection{Exactly how many packings can help}\label{app:scarcity}
\paragraph{An obstruction for every allowed schedule.}
Fix any legal full packing.
A full triple cannot meet two different parts of the complete multipartite graph.
Thus every data rail, anchor triple and auxiliary group is still present, possibly with different letters and with arbitrary internal regrouping of the true copies, while the mediator labels admit an arbitrary partition into triples.
The seed and the mixer have the same local poles after matching the site names, because the signs within every part are equal in a planted cut.

The argument of Appendix~\ref{app:order} for the invariant auxiliary spins holds throughout.
Formula~\eqref{eq:a-h0} and the gap are unchanged, by the invariance noted in Appendix~\ref{app:frame}, and Appendix~\ref{app:return} gives \(\Pi V_1\Pi=0\) in every packing.
Lemma~\ref{lem:a-second} therefore applies with the same polynomial bound, using the absolute coefficient sums before the Pauli strings are grouped.
Call its effective operator for this packing \(\Keff_q\).

The mixer is diagonal in the local longitudinal coordinates, hence preserves \(\Pi\).
For any word with \(p\le n^{b_*}\) layers, scaled cost times \(\tau_1,\dots,\tau_p\) and \(\sum_\ell\abs{\tau_\ell}\le\pi/2\), let \(\Psi^{\rm phys}_\ell\) be the physical state after \(\ell\) layers and \(\Psi^{\rm eff}_\ell\) the state obtained from the same initial product when every cost factor \(e^{-\ii\tau_\ell H(t)/t^2}\) is replaced by \(e^{-\ii\tau_\ell\Keff_q}\), the mixer rotations being the same and preserving \(\Pi\).
Every \(\Psi^{\rm eff}_{\ell-1}\) lies in the range of \(\Pi\), all factors are unitary, and \(\abs{\tau_\ell}\le\pi/2\le2\), so telescoping the product of layers as in the proof of Lemma~\ref{lem:a-orient} and applying Lemma~\ref{lem:a-second} to each layer gives
\[
 \norm{\Psi^{\rm phys}_p-\Psi^{\rm eff}_p}\le\sum_{\ell=1}^p\norm{\big(e^{-\ii\tau_\ell H(t)/t^2}-e^{-\ii\tau_\ell\Keff_q}\big)\Pi}\le p\,t\,\poly(L).
\]
Choose \(t\) so small that this error is \(O(\kappa)\), still with \(1/t\) polynomial.
This single choice holds for every packing, every prefix and every admissible schedule.
In the units of Appendix~\ref{app:cost} the scaled time constraint reads \(\sum_\ell\abs{\gamma_\ell}\le\gamma_*\).

For a marker \(g\) let \(\Pi^0_g\) be the projection in \(\Hreg\) onto its distinguished position.
Every term of \(\Pi W_1\Pi\) commutes with this projection, even if data orientations are reflected: the longitudinal terms are unchanged and no transverse term uses the initial rail.
In \(\Ret\) only \(\Ret_g\) can move this position.
Consequently
\[
 \norm{(I-\Pi^0_g)\Keff_q\Pi^0_g}=\Big(\sum_{j\ne0}\abs{(\Ret_g)_{0j}}^2\Big)^{1/2}=:\mathsf h_g .
\]
Removing the two mutually adjoint blocks between this projection and its complement changes the Hermitian generator in norm by exactly \(\mathsf h_g\).
The modified word leaves this register in its initial position, since the mixer also commutes with \(\Pi^0_g\), and Duhamel's inequality on each cost step bounds the error by \(\pi \mathsf h_g/2\) in total.
In particular, for \(\mathsf h_g=0\) or \(\mathsf h_g=O(1/r)\), all three initial labels of the marker keep the planted signs with margin exceeding \(0.5\) for large \(L\).
This holds simultaneously for any number of such markers, the norm comparison being made separately for each marginal without accumulating error over the markers.

When a marker initial triple stays at its plant, the independent occupation test of Lemma~\ref{lem:a-noleak} has count at least one at that register with probability one, so the count cannot be zero anywhere in its support.
The test uses the original graph and the reference packing to score a decoded assignment regardless of the packing that produced it, and the marker's triple as a set of labels has not changed.
Thus one such mandatory marker prevents \emph{all} positive gains, and so do more than a fraction \(2\rho\) of the repeated pairs with at least one such member each.
These conclusions need no estimate on the other data labels, and the anchors stay at their prescribed signs exactly.

\paragraph{Fixed letters.}
Under a uniform draw preserving the letters, the relative permutations between the \(X\) and \(Y\) columns and between the \(X\) and \(Z\) columns are independent uniform permutations of the \(r\) rows: name each new triple by its \(X\) label, and put the two lists of other letters in arbitrary orders.
The possibilities within each auxiliary part contribute an independent factor to numerator and denominator, and no other part offers a choice.

For either permutation, if rows zero and one are not exchanged with each other, then one mandatory marker has \(\mathsf h_g=0\) by~\eqref{eq:a-markerid}.
If both permutations exchange them, all links are the desired ones up to a permutation of the mediator sites: every column in~\eqref{eq:a-ordinary} and~\eqref{eq:a-markercols} uses only the two distinguished row indicators and a uniform background, so when the two specified pairs occur the triples containing those entries are exactly the two desired triples and all remaining rows carry identical entries in each column; the extra group links cancel on the invariant sector even if individual incident sums differ.
The full success proof then applies.
The required probability is therefore exactly
\[
 \Big(\frac{(r-2)!}{r!}\Big)^2=\frac1{r^2(r-1)^2},
\]
which is~\eqref{eq:mass} with \(r=L=\Theta(n)\).
A single exchange retaining letters and legality must stay within one part, and of these only the exchange of the two distinguished \(X\) labels realizes both pairings; a switch of two \(Y\) labels, for example, does not change the relative permutation between \(X\) and \(Z\).
Sampling uniformly among nontrivial legal label exchanges that preserve the letters, the probability is
\[
 \frac1{3\binom r2+12\binom{m/3}2},
\]
where the denominator counts exchanges among true copies of the four auxiliary groups; excluding those leaves only its first term.

\paragraph{Arbitrary letters.}
Conditional on any partition of the labels into triples, uniform independent letter assignments give independent fair permutation parities on the data triples.
Even conditional on the entire mediator assignment, the first group of sixteen of a repeated pair is homogeneous with probability \(2^{-15}\).
Use just the positive member of each pair.
Except with probability \(e^{-\Omega(L)}\), at least half of the \(L\) pairs have a split group in this member, by the Bernoulli tail bound.
Lemma~\ref{lem:a-orient} blocks these members with an error small enough to keep their three initial signs strictly on the planted side.
Since \(1/2>2\rho\), no allowed schedule improves the cut on this event.
This proves the upper bound \(e^{-\Omega(n)}\) for any law of partitions and mediator assignments followed by independent fair parities on the data.

For a matching lower bound in exponential order on the fully uniform law, let a part have \(3\mathsf n\) labels.
The number of its unordered full packings with letter assignments is \((3\mathsf n)!/\mathsf n!\), and the number keeping the reference letters is \((\mathsf n!)^2\); the ratio is at least \(3^{-3\mathsf n}\) by the multinomial theorem.
Multiplying over the independent parts and using~\eqref{eq:mass}, the full fraction is at least \(3^{-n}/[r^2(r-1)^2]\).
Since \(n=\Theta(L)\), the fraction is \(\exp(-\Theta(n))\).
The arbitrary-letter successes are not counted exactly.
This proves part (v) of Theorem~\ref{th:adv}.

\paragraph{Charging searches and shots.}
The following accounting compares search strategies and is not used in the proof of Theorem~\ref{th:adv}.
For exact signs the probability of success after \(N_{\rm try}\) independent uniform fixed-letter draws, using the deterministic endpoint on each, is \(1-(1-[r(r-1)]^{-2})^{N_{\rm try}}\), and adaptive choices of angles on the sampled packings cannot do better under the stated per-word budgets.
A policy that chooses its packing from the input is a different comparison: one evaluation on the prescribed packing suffices.
A uniform restart strategy needs \(\Theta(n^4)\) independent fixed-letter packings for constant success, or exponentially many with unrestricted uniform letters, a count of trials that assumes no difficulty in checking the two permutations.
For empirical signs on the packings excluded by the proof, each designated blocked initial triple and the anchors have the correct signs except with probability \(O(ne^{-c_1N_{\rm sh}})\) for an absolute \(c_1>0\), including small simulation errors, where \(N_{\rm sh}\) is the number of preparations per letter; a union bound over \(N'_{\rm try}\) tested candidates costs a factor \(N'_{\rm try}\).
Thus with \(N_{\rm sh}\) of order \(\log(nN'_{\rm try}/\af)\) and a sufficiently large constant, the exclusion and the endpoint success transfer up to an additional failure probability \(\af\).
We do not assert that a deliberately noisy, very small shot count can never produce an accidental gain.

\subsection{Uniform implementation and resource accounting}\label{app:cost}
\paragraph{Normalization and angles.}
The construction to this point uses bounded total edge weight.
All powers introduced for accuracy are chosen by taking ceilings of polynomial bounds and rounding up to powers of two; where an accuracy exponent is specified as a real number, a larger fixed integer suffices.
Likewise a fixed integer \(C_\varepsilon\) satisfying the strict inequality~\eqref{eq:window} is chosen once and for all.
No parameter is tuned to the prime factors.

Two different issues are checked by the following list: polynomial bit length suffices for computation, while polynomial \emph{magnitude} after clearing denominators also requires control of the common grid.
\begin{enumerate}
\item In \(f\) the number of tests, the number of bits, \(N_{\rm c}\) and \(L^4\) give a fixed number of common denominators. The copy costs, the signed square and the small positive additions use also powers of \(\rails\). The choice of the reward at half a grid point introduces only a factor of two. The mediator shifts use \(16\rails\).
\item Equations~\eqref{eq:a-V} and~\eqref{eq:a-W} use the rounded dyadic grids of Appendix~\ref{app:relay}, integer penalties and the one dyadic number \(t\). In the physical Pauli coordinates the products of two transverse directions have denominators dividing six before the scalar multipliers, and \(T_iT_j\) has coefficients \(1/3\). The conversion to edge weights adds fixed factors. All longitudinal fields are applied as products with an anchor.
\item The complete bipartite terms divide by the group sizes, \(3\) or \(m\). The additions use \(B_0\), \(m\) and fixed rational constants, and are linear combinations of the incident coefficients. There is no separate normalization denominator for each vertex.
\end{enumerate}
Thus there is a common polynomial integer \(D_{\rm w}\) making the weighted graph integral.
In these units
\begin{equation}\label{eq:a-units}
 \gamma_*=\frac{\pi}{2D_{\rm w}t^2},\qquad \tau=D_{\rm w}t^2\gamma ;
\end{equation}
in the earlier units \(D_{\rm w}=1\).
The ratio \(J_\lambda/D_{\rm w}\) is bounded above by a constant, since the total weight in those units is bounded, and below by a positive constant, by the two anchor triples and their mutual interaction.
Hence \(J_{\lambda_1}\gamma_*=\Theta(t^{-2})\), which can be an extremely large polynomial.
Its degree depends on the constants \(b_*\) and \(B_*\) of Theorem~\ref{th:adv}: Lemma~\ref{lem:a-orient} takes \(\Md\) proportional to \(n^{b_*}/\kappa\) with \(\kappa=L^{-B_*}\), the bound of Lemma~\ref{lem:a-second} then makes \(t^{-1}\) a fixed polynomial in \(\Md\) and \(1/\kappa\), and the action \(\Theta(t^{-2})\) inherits this, so the degree of the polynomial grows linearly with \(b_*\) and \(B_*\).
A small-looking cost angle after multiplying the weights by a large integer carries no reduction in action.

All outputs of the prescription are obtained by rational arithmetic, polynomially accurate elementary constants and ordinary uniform circuit constructions.
The path-coupling square roots are bracketed by bisection, quantities to be rounded are bounded with slack by evaluating on a finer grid first with a fixed convention at borderline cases, and the grid and inequality checks that determine the signs of the edge coefficients are exact rational computations.
The preparatory work includes writing the graph explicitly, with \(\Theta(n^2)\) edges, and constructing or reading the packing.
A fixed polynomial factor in this work can be large before any quantum gate is run.

\paragraph{Gates and estimates.}
A concrete success policy uses \((\beta,\gamma)=(0,\gamma_*)\), with no failed restarts and no training samples.
Either packing may be padded with any number of zero layers; the same one-layer domain and query budget apply to both.
There is no need to implement the sign function coherently.

Here are loose resource bounds for one preparation with final state-vector error at most \(\epsilon_{\rm sim}\), up to phase.
Ignore the scalar of \(H_\lambda\) and put \(L_H=3W/2\) in the actual units.
For exact elementary rotations, \(R_*\) equal steps of a first-order product formula for the cost have operator error at most
\[
 \frac{\gamma^2}{2R_*}\sum_{e<e'}\norm{[H_e,H_{e'}]}\le\frac{\gamma^2L_H^2}{2R_*},
\]
where \(H_e\) is a single nonscalar edge term; this is the argument of~\eqref{eq:product}.
Taking \(R_*=\lceil1+\gamma^2L_H^2/\epsilon_{\rm sim}\rceil\) suffices for half the error budget.
Each factor is a Pauli rotation using a constant number of one- and two-qubit gates with all-to-all connectivity, the mixer is a product of rotations and the input a product of single-qubit states, so
\[
 N_{\rm gates}=O(n+|E|R_*)
\]
continuous elementary gates suffice per preparation, on the \(n/3\) physical qubits.
This counts no parallelism.
The conservative bound uses \(\abs\gamma L_H=O(t^{-2})\), and no claim is made that a one-layer computation has constant elementary depth.

Telescoping allows an operator error \(O(\epsilon_{\rm sim}/N_{\rm gates})\) per gate with a sufficiently small constant.
This includes the specification of the elementary angles and permits efficient finite-set gate synthesis by the Solovay--Kitaev theorem~\cite[Thm.~4.3]{mw}, as in Section~\ref{sec:resources}.
An error \(\delta_\gamma\) in the cost time alone costs at most \(L_H\abs{\delta_\gamma}\) in norm, analog errors in a sum of interaction coefficients cost at most \(\abs\gamma\) times their absolute sum, and mixer time errors cost at most \((n/3)\abs{\delta_\beta}\); the mixer is periodic up to phase with period \(\pi\).
All these tolerances can be inverse polynomial.
The statement assumes coherent evolution with the indicated accuracy and gives no fixed physical noise threshold.

A vector-norm error \(\epsilon_{\rm sim}\) changes each Pauli mean by at most \(2\epsilon_{\rm sim}\).
By Lemma~\ref{lem:a-switch} the exact means on the band have margin at least \(7/(8\sqrt3)-O(\kappa)>0.50\).
With \(\epsilon_{\rm sim}\le0.01\) each mean moves by at most \(0.02\), so the simulated means have margin at least \(0.48\), the value claimed in Theorem~\ref{th:adv}(iii).
The shot count uses the smaller margin \(0.46\), which leaves room for the \(O(\kappa)\) terms:
\[
 N_{\rm sh}\ge\Big\lceil\frac2{0.46^2}\log\frac n\af\Big\rceil
\]
independent repetitions per letter suffice, by the one-sided Hoeffding inequality for outcomes in \([-1,1]\) applied to the event that an empirical mean deviates from its expectation by at least \(0.46\) towards the wrong sign, including a possible tie, and a union bound over the \(n\) labels; the success probability is at least \(1-\af\).
Use \(3N_{\rm sh}\) preparations in all.
Scoring the resulting string costs one pass through the original edges and gives an exact check of the gain, with retention of \(\xi\) if desired; if the raw cut fails, the retained gain is still nonnegative.
For the inactive packing the same calculation returns the original cut with high probability, from exact means of margin \(1/\sqrt3\); rare readout errors are not part of the exact freezing claim.
Together with Lemma~\ref{lem:a-switch} and~\eqref{eq:a-units} this is part (iii), and the proof of Theorem~\ref{th:adv} is complete.

\paragraph{A more general statement.}
The proof uses nothing specific to factorization.
Replace it by a total relation with a unique polynomial-length witness, a deterministic polynomial-time check and a uniform polynomial-time quantum finder.
Appendices~\ref{app:logic}--\ref{app:cost} give the same transformations, with the hardness conclusion of Corollary~\ref{cor:adv} conditional on the classical difficulty of the chosen search problem.
For a promise relation the conclusion applies on its promised inputs, recognition of the promise being a separate issue.

\pdfbookmark[1]{References}{refsec}
\small
\bibliographystyle{abbrv}
\bibliography{references}
\end{document}